\documentclass[superscriptaddress,aps,preprintnumbers,amsmath,amssymb,prd,nofootinbib,preprint,longbibliography]{revtex4-1}
\pdfoutput=1
\makeatletter
\def\l@subsubsection#1#2{}
\makeatother
\usepackage[normalem]{ulem}
\usepackage{slashed}
\usepackage{cancel}
\usepackage{graphicx,array}
\usepackage{color}
\usepackage{latexsym}
\usepackage{amsthm}
\usepackage{amsmath}
\usepackage{amssymb}
\usepackage{hyperref} 
\usepackage{bbold}
\usepackage{mathtools}
\usepackage{enumitem}
\usepackage{makecell}
\usepackage[table]{xcolor}
\usepackage{multirow}
\usepackage{booktabs}
\usepackage{setspace}
\usepackage{stackengine}
\usepackage{comment}
\usepackage{tikz}
\usepackage{upgreek}
\usetikzlibrary{arrows.meta,calc}

\usepackage{tikz-feynman}
\tikzfeynmanset{compat=1.1.0, warn luatex=false}
\makeatletter
\def\tikzfeynman@luatex@required@path{} 
\makeatother

\newcommand{\circled}[1]{%
  \tikz[baseline=(char.base)]{
    \node[shape=circle, draw, inner sep=1.5pt] (char) {#1};
  }%
}
\numberwithin{equation}{section}

\makeatletter
\renewcommand{\p@subsection}{}
\renewcommand{\p@subsubsection}{}
\makeatother
\def\simgt{\mathrel{\lower2.5pt\vbox{\lineskip=0pt\baselineskip=0pt
           \hbox{$>$}\hbox{$\sim$}}}}
\def\simlt{\mathrel{\lower2.5pt\vbox{\lineskip=0pt\baselineskip=0pt
           \hbox{$<$}\hbox{$\sim$}}}}

\newcommand{\be}{\begin{equation}}
\newcommand{\ee}{\end{equation}}
\newcommand{\bea}{\begin{eqnarray}}
\newcommand{\eea}{\end{eqnarray}}

\newcommand{\vev}[1]{\langle #1 \rangle}

\newcommand{\gsim}{\lower.7ex\hbox{$\;\stackrel{\textstyle>}{\sim}\;$}}
\newcommand{\lsim}{\lower.7ex\hbox{$\;\stackrel{\textstyle<}{\sim}\;$}}

\newcommand{\MPl}{M_{\rm pl}}

\definecolor{nicered}{rgb}{0.7,0.1,0.1}
\definecolor{nicegreen}{rgb}{0.1,0.5,0.1}
\definecolor{PatColor}{rgb}{0,.8,0}
\hypersetup{colorlinks,citecolor= blue,linkcolor= black}

\begin{document}

\title{
Cosmic perturbations and baryon asymmetry from a rotating field
}

\author{Raymond T. Co}
\affiliation{Physics Department, Indiana University, Bloomington, IN 47405, USA}
\author{Keisuke Harigaya}
\affiliation{Department of Physics, Enrico Fermi Institute, Leinweber Institute for Theoretical Physics, and Kavli Institute for Cosmological Physics, University of Chicago, Chicago, IL 60637, USA}
\affiliation{Kavli Institute for the Physics and Mathematics of the Universe (WPI),\\
        The University of Tokyo Institutes for Advanced Study,\\
        The University of Tokyo, Kashiwa, Chiba 277-8583, Japan}
\author{Taegyu Lee}
\affiliation{Physics Department, Indiana University, Bloomington, IN 47405, USA}
\author{Aaron Pierce}
\affiliation{Leinweber Institute for Theoretical Physics, Department of Physics, University of Michigan, Ann Arbor, MI 48109, USA}

\begin{abstract}
We propose a curvaton scenario in which the rotation of a complex scalar field, induced by the Affleck-Dine mechanism, generates both the cosmic perturbations and the baryon asymmetry. The angular mode of the field acts as the curvaton. The field has vanishing baryon minus lepton number $(B-L)$, but can be responsible for the observed baryon asymmetry through the freeze-in of $B-L$ by a source of ($B-L$)-breaking, which could be related to the origin of neutrino masses or a novel ingredient like $R$-parity violation. The rotating field is charged under approximate symmetries, and its charge is washed out by symmetry-violating interactions, creating the entropy of the Universe. Since the entropy and baryon asymmetry come from a single source, baryon isocurvature perturbations can be naturally suppressed, unlike in scenarios where the radial mode dominates and the field carries $B-L$. As an example, we analyze the rotating dynamics of a flat direction in the minimal supersymmetric standard model, developing the formalism to compute washout rates, the baryon asymmetry, and isocurvature perturbations. This scenario leads to local non-Gaussianity with $f_{\rm NL} ={\cal O}(1)$ and can accommodate the observed spectral index through a negative Hubble-induced mass during inflation. Superpartner masses in the range of $1\text{--}100$~TeV are consistent with this scenario. Baryon isocurvature perturbations may be within reach of observations at the Simons Observatory. We also discuss viable dark matter candidates.
\end{abstract}

\preprint{CETUP2026-016, LITP-26-25}

\maketitle

\vspace{1cm}

\begingroup
\renewcommand{\baselinestretch}{1.15}\normalsize
\tableofcontents
\renewcommand{\baselinestretch}{2}\normalsize
\endgroup

\newpage

%%%%%%%%%%%%%%%%%%%%%%%%%%%%
\section{Introduction}
\label{sec:intro}
In this work, we demonstrate that dynamics associated with the rotation of a complex scalar field, which can arise in theories that possess an approximate global symmetry, can be responsible for both the generation of the baryon asymmetry and the observed spectrum of cosmic perturbations.  This idea implements the curvaton scenario \cite{Mollerach:1989hu,Linde:1996gt,Enqvist:2001zp,Lyth:2001nq,Moroi:2001ct}.   The field responsible for inflation is not simultaneously responsible for the generation of the curvature perturbations, so the requirements on the inflaton potential are relaxed~\cite{Dimopoulos:2002kt,Elgamal:2025aol}. In particular, the so-called $\eta$-parameter of the inflaton potential need only be ${\mathcal  O}(0.1-1)$; in the minimal inflationary scenario, it must be an order of magnitude smaller to explain the observed nearly scale-invariant spectrum of perturbations. Unlike the generic curvaton scenario, here the curvaton dynamics is closely linked to the generation of the matter/antimatter asymmetry via a mechanism similar to Affleck-Dine baryogenesis~\cite{Affleck:1984fy,Dine:1995kz}, where the baryon asymmetry is generated via the rotation of a flat direction.

It can be challenging to generate both the baryon asymmetry and the primordial curvature perturbations from a flat direction. Flat directions contain both a radial and an angular mode, and generically the energy of radiation comes from both modes, while the baryon asymmetry comes from the motion of the angular field alone. This mismatch typically results in baryon isocurvature perturbations~\cite{Enqvist:2002rf,Kasuya:2003va,Hamaguchi:2003dc,McDonald:2003jk,Riotto:2008gs}. Such dangerous isocurvature perturbations have been suppressed by engineering a cancellation between the baryon isocurvature perturbations and the dark-matter (DM) isocurvature perturbations~\cite{Kawasaki:2026zck}. Ref.~\cite{Harigaya:2019uhf} proposes a scenario in which the cancellation is automatically achieved by Q-ball formation.

This isocurvature problem can be more naturally avoided if the radiation, the baryon asymmetry, and the curvature perturbations all originate from a single degree of freedom. Fluctuations in the baryon number are then aligned with those in the radiation and are thus adiabatic. In our scenario, this single degree of freedom will be the angular mode, i.e., the rotational degree of freedom, of a complex scalar field that dominates the energy density of the Universe~\cite{Co:2022qpr}. The dominance of the angular mode also ensures that the non-Gaussianities in the curvature perturbations are sufficiently small~\cite{Lyth:2002my}. The angular degree of freedom comes to dominate the energy density if it has a sufficiently long lifetime, which can be ensured if the flat direction is charged under an approximate $U(1)$ symmetry. The approximately conserved charge in the rotation is eventually washed out by the small violations of the symmetry.  This approach contrasts with existing work that uses the radial direction as a curvaton, where it is not clear if the curvaton can be long-lived~\cite{Mukaida:2014yia}. 

Unlike the original Affleck-Dine proposal, we consider a flat direction that is not charged under baryon number minus lepton number $B-L$. This ensures the baryon asymmetry is not overproduced even if the energy of the rotation dominates the Universe. The charge in the flat-direction field-space angular momentum can be partially transferred to $B-L$ prior to its washout via a ($B-L$)-violating interaction that is not in thermal equilibrium (i.e., via freeze-in). This approach shares features with axiogenesis~\cite{Co:2019wyp}, where the Peccei-Quinn (PQ)-charge associated with the motion of the axion field, which is not $(B-L)$-charged, can be transferred to $B-L$ by the mechanism associated with neutrino mass~\cite{Co:2020jtv,Kawamura:2021xpu,Barnes:2022ren, Barnes:2024jap} or additional sources of baryon number violation beyond the Standard Model such as $R$-parity violation \cite{Co:2021qgl}. See Refs.~\cite{Chiba:2003vp, Takahashi:2003db,Harigaya:2021txz,Chakraborty:2021fkp} for setups where $B-L$ is produced via a $(B-L)$-violating interaction that is in thermal equilibrium, i.e., via freeze-out, and ~\cite{Campbell:1992jd,Fukugita:2002hu,Domcke:2020quw} for the conversion of non-($B-L$) charges in the thermal bath (rather than a rotating field) to $B-L$ charges. 

Complex scalar fields with the properties that we assume arise naturally in supersymmetric theories, whose scalar potentials contain many flat directions~\cite{Gherghetta:1995dv}. Flat directions can take on large field values during inflation~\cite{Dine:1995uk,Dine:1995kz} and are charged under approximate global symmetries broken only by small couplings, so the ingredients for a long-lived rotation are present. Supersymmetry is also independently motivated by precise gauge coupling unification~\cite{Dimopoulos:1981yj,Dimopoulos:1981zb,Sakai:1981gr,Ibanez:1981yh,Einhorn:1981sx,Marciano:1981un}, dark matter~\cite{Witten:1981nf,Pagels:1981ke,Goldberg:1983nd}, and the hierarchy between the electroweak and Planck scales~\cite{Maiani:1979cx,Veltman:1980mj,Witten:1981nf,Dimopoulos:1981zb,Kaul:1981wp}. The observed Higgs boson mass and the absence of superpartners at the LHC suggest that, if realized, supersymmetry is broken above the $\mathcal{O}$(TeV) scale~\cite{Okada:1990gg,Okada:1990vk,Ellis:1990nz,Haber:1990aw,CMS:2019ybf,ATLAS:2020syg}.  Because the supersymmetry-breaking scale may be large, cosmological probes may be especially important for exploring these theories. These considerations motivate our focus on a flat direction of the minimal supersymmetric standard model (MSSM).

In realistic setups (like the MSSM flat direction considered here), flat directions are generically charged under multiple approximate symmetries, and so washout requires the violation of all symmetries. The symmetry that is violated with the smallest rate effectively acts as a bottleneck, and the associated rate of violation determines the total washout rate. The identity of the bottleneck process and its rate may non-trivially depend on the temperature and the field value of the flat direction, and so it can change throughout the cosmological history. Furthermore, the chemical potentials of the particles in the theory, which can source $B-L$, can depend on the identity of the bottleneck process and which processes are in thermal equilibrium.
Although we formulate the computation taking into account these complications for a flat direction in the MSSM, the methods developed here can be applied to other cases.

In the next section, we outline the cosmological history of the setup. This will also serve as a roadmap for the remainder of the paper.  It will be important to track the motion in the field space of both the radial and angular modes.  In Sec.~\ref{sec:InitAndTherm}, we discuss the initiation of motion in field space and the subsequent thermalization of the radial mode. In Sec.~\ref{sec:Washout}, we discuss how the charge in the angular mode is washed out.  It is the angular mode that acts as the curvaton; the washout process imprints perturbations carried in the angular mode onto the Standard Model degrees of freedom.  In Sec.~\ref{sec:perturbations}, we characterize these perturbations, noting the possibility of the generation of non-Gaussianities. In Sec.~\ref{sec:Baryons}, we discuss the details of baryon number generation, with a focus on two methods of transferring charge to $B-L$.  In the first, we rely on a small amount of $R$-parity violation, and in the second, we rely on dynamics associated with neutrino mass generation.  The generation of the baryon number must take place before the washout completes.  We pay particular attention to the possibility that baryon isocurvature modes can be generated.  An output of this analysis is information on the scale of supersymmetry breaking. Finally, because our discussion takes place in the context of a supersymmetric theory, there are relics that can have important cosmological implications. In Sec.~\ref{sec:DarkMatter}, we discuss scenarios that realize consistent cosmological histories for the dark matter and evade pitfalls such as the gravitino problem.

%%%%%%%%%%%%%%%%%%%%%%%
\section{Outline of cosmological history}
\label{sec:Outline}
%%%%%%%%%%%%%%%%%%%%%

Here, we outline the setup proposed in Ref.~\cite{Co:2022qpr}. We describe both the origin of cosmic perturbations and the basic idea of the baryogenesis mechanism. We consider a flat direction parameterized by a complex scalar $\phi$ that is charged under an approximate $U(1)$ symmetry. In the example we study in the following sections,  it is a linear combination of MSSM scalar fields~\cite{Gherghetta:1995dv} and is charged under approximate $U(1)$ symmetries of the MSSM.

During inflation, $\phi$ takes on a non-zero field value due to the interplay of a Hubble-induced mass  and the higher-dimensional operator responsible for lifting the flat direction~\cite{Dine:1995uk}. On account of the approximate $U(1)$ symmetry, the angular direction of $\phi$ does not have a Hubble-induced mass and remains nearly massless, so it obtains quantum fluctuations~\cite{Bunch:1978yq} during inflation.  This is crucial for its ability to function as the curvaton.

After inflation, $\phi$ retains its large field value. Once the soft mass of $\phi$ overcomes Hubble friction,  $\phi$ begins its motion in field space.  The presence of a higher-dimensional $U(1)$-breaking term in the potential can provide a kick to $\phi$ in the angular direction.  In general, the subsequent motion in field space is elliptical, and there are energy densities associated with both the radial and angular directions. They are generically initially of comparable size, with the relative size depending on the degree of ellipticity of the motion.

\begin{figure*}[t]
\centering
\resizebox{\textwidth}{!}{
\begin{tikzpicture}[
  line cap=round,
  line join=round,
  >={Stealth[length=15pt,width=15pt]},
  radiation/.style={
    draw={rgb,255:red,200;green,45;blue,30},
    line width=1pt
  },
  angular/.style={
    draw={rgb,255:red,53;green,122;blue,255},
    line width=1.05pt
  },
  radial/.style={
    draw={rgb,255:red,53;green,122;blue,255},
    line width=1.55pt,
    dash pattern=on 0pt off 3.2pt
  },
  highlight/.style={
    draw={rgb,255:red,113;green,245;blue,73},
    line width=1.45pt,
    preaction={
      draw=black!22,
      opacity=.28,
      line width=3.2pt
    }
  },
  green arrow/.style={
    highlight,
    -{Stealth[length=9pt,width=5pt]}
  },
  green text/.style={
    text={rgb,255:red,69;green,155;blue,44},
    anchor=west,
    inner sep=0pt,
    font=\fontsize{14}{17}\selectfont
         \fontfamily{phv}\bfseries\selectfont
  }
]

\begin{scope}[
  shift={(0bp,308bp)},
  x={(.5bp,0bp)},
  y={(0bp,-.5bp)}
]

\draw[
  draw=black!62,
  line width=.55pt,
  -{Stealth[length=9pt,width=5pt]}
] (20,599) -- (903,599);

\draw[
  draw=black!62,
  line width=.55pt,
  -{Stealth[length=9pt,width=5pt]}
] (20,599) -- (20,51);

\node[
  anchor=north west,
  inner sep=0pt,
  scale=1.35
] at (0,0) {
  \fontsize{24.88}{24.88}\selectfont $\rho$
};

\node[
  anchor=north west,
  inner sep=0pt,
  scale=1.25
] at (914,575) {
  \fontsize{24.88}{24.88}\selectfont $a$
};

\draw[radiation]
  (44,59)
  -- (280,254)
  -- (296,265)
  -- (313,222)
  -- (338,240)
  -- (560,423)
  -- (610,468)
  -- (730,423)
  -- (834,508);

\draw[angular]
  (38,228)
  -- (730,423)
  -- (769,599);

\draw[radial]
  (39,153)
  -- (315,222)
  -- (327,354);

\node[
  text={rgb,255:red,200;green,45;blue,30},
  rotate=-35,
  anchor=west,
  inner sep=0pt,
  font=\fontsize{14}{17}\selectfont\sffamily
] at (43,87) {Radiation};

\node[
  text={rgb,255:red,200;green,45;blue,30},
  rotate=-35,
  anchor=west,
  inner sep=0pt,
  font=\fontsize{14}{17}\selectfont\sffamily
] at (55,50) {$\rho_R$};

\node[
  text={rgb,255:red,53;green,122;blue,255},
  anchor=west,
  inner sep=0pt,
  rotate=-14,
  font=\fontsize{14.4}{17}\selectfont\sffamily\itshape
] at (43,172) {Radial};

\node[
  text={rgb,255:red,53;green,122;blue,255},
  anchor=west,
  inner sep=0pt,
  rotate=-14,
  font=\fontsize{14.4}{17}\selectfont\sffamily\itshape
] at (55,142) {$\rho_r$};

\node[
  text={rgb,255:red,53;green,122;blue,255},
  anchor=west,
  inner sep=0pt,
  rotate=-14,
  font=\fontsize{14.4}{17}\selectfont\sffamily\itshape
] at (43,250) {Angular};

\node[
  text={rgb,255:red,53;green,122;blue,255},
  anchor=west,
  inner sep=0pt,
  rotate=-14,
  font=\fontsize{14.4}{17}\selectfont\sffamily\itshape
] at (55,220) {$\rho_\theta$};

\draw[highlight]
  (206.37,190.80) circle[radius=25.07];

\draw[highlight]
  (299.43,237.85) circle[radius=40.02];

\draw[highlight]
  (471.35,348.50) circle[radius=25.05];

\draw[highlight]
  (664.30,438.22) circle[radius=80.01];

\draw[green arrow]
  (206,166)
  .. controls (190,78) and (276,59) ..
  (414,59);

\node[green text] at (441,64) {
  $T_{\mathrm{dom1}}$:
  Beginning of the radial mode domination
};

\draw[green arrow]
  (327,212)
  .. controls (375,133) and (465,135) ..
  (590,140);

\node[green text] at (615,136) {
  $T_{\mathrm{th}}$:
  Thermalization of the radial mode
};

\draw[green arrow]
  (471,323)
  .. controls (468,229) and (486,208) ..
  (539,207);

\node[green text] at (568,214) {
  $T_{\mathrm{dom2}}$:
  Beginning of the angular mode domination
};

\draw[green arrow]
  (700,367)
  .. controls (766,300) and (850,286) ..
  (941,286);

\node[green text] at (958,279) {
  $T_{\mathrm{WO}}$: Washout
};

\draw[
  radiation,
  line width=1.5pt,
  preaction={
    draw=black!18,
    line width=3.2pt
  }
] (46,524) -- (85,524);

\node[
  anchor=west,
  inner sep=0pt,
  text={rgb,255:red,200;green,45;blue,30},
  font=\fontsize{14}{17}\selectfont\sffamily
] at (110,524) {Radiation};

\draw[
  draw={rgb,255:red,53;green,122;blue,255},
  line width=1.5pt,
  preaction={
    draw=black!18,
    line width=3.2pt
  }
] (46,560) -- (85,560);

\node[
  text={rgb,255:red,53;green,122;blue,255},
  anchor=west,
  inner sep=0pt,
  font=\fontsize{14}{17}\selectfont\sffamily
] at (110,560) {AD field};

\end{scope}

\pgfresetboundingbox
\path[use as bounding box]
  (0bp,0bp) rectangle (619bp,308bp);

\end{tikzpicture}
}
\caption{Schematic overview of the cosmological history.  Shown are energy densities $\rho$ of components of the flat direction (blue) and the thermal bath (red) as a function of the scale factor $a$.  At early times (not shown), a complex scalar field associated with an MSSM flat direction gets a kick and energy density $\rho$ is stored in both the radial (blue dotted) and angular (blue solid) modes.  Eventually the energy density of the radial mode may come to dominate at a temperature $T_{\rm dom1}$.  Interactions with the thermal bath thermalize this radial mode at temperature $T_{\rm th}$.  The angular mode should come to dominate the energy density at a temperature we denote $T_{\rm dom2}$.  Eventually, the angular mode is washed out at temperature $T_{\rm WO}$ via $U(1)$-breaking interactions with the bath, imprinting its perturbations and realizing the curvaton scenario.  Prior to the completion of washout, charge associated with the motion of the angular mode is transferred to baryon number in the thermal bath, providing a baryogenesis mechanism.}
\label{fig:radial-angular-evolution}
\end{figure*}
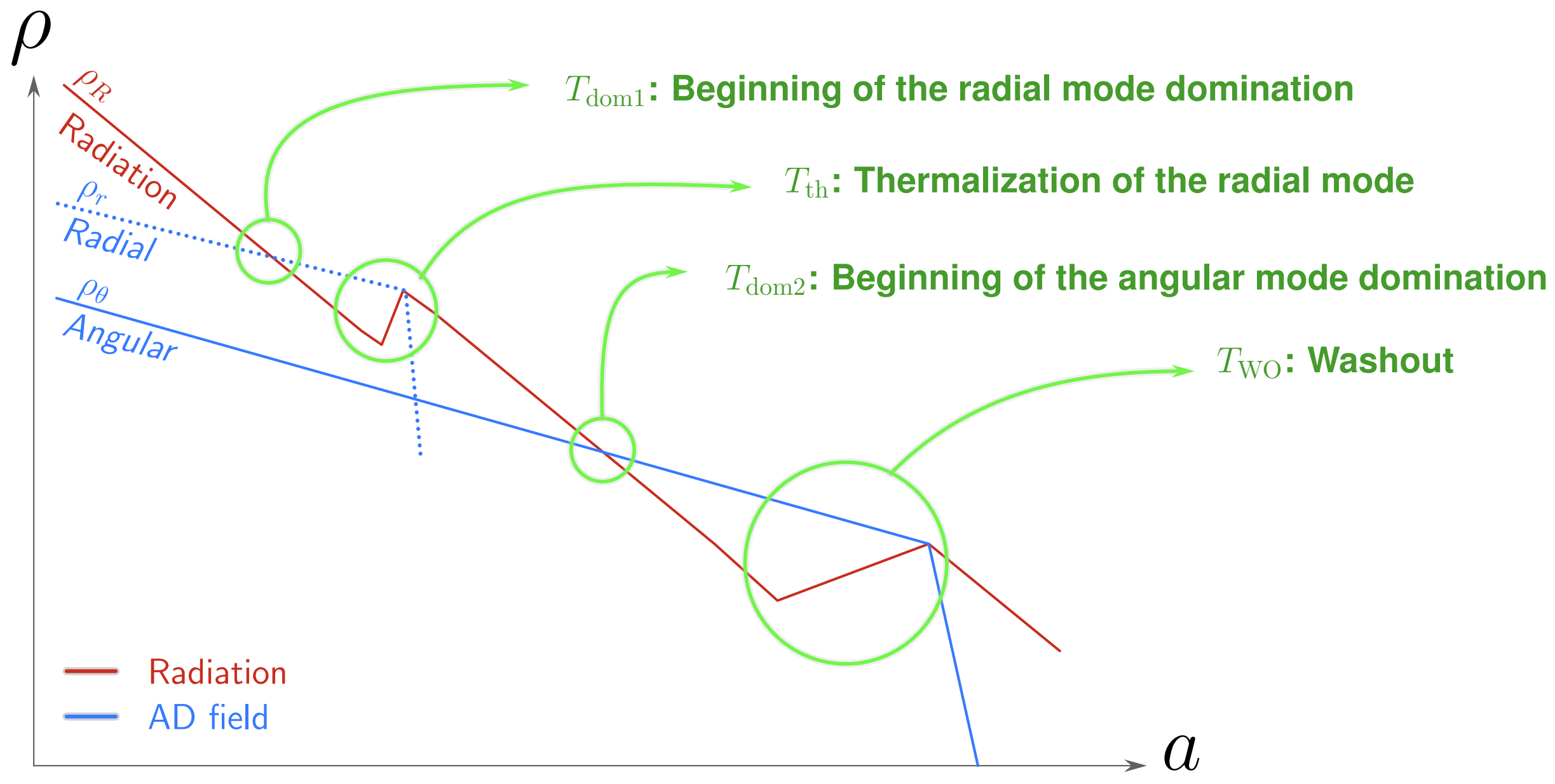

The radial mode is subsequently thermalized by the couplings of $\phi$ to particles in the thermal bath. Because of approximate $U(1)$-charge conservation, the angular motion remains intact as long as $n_\phi \gtrsim m_\phi T^2$, equivalently $\phi \gtrsim T$~\cite{Laine:1998rg,Co:2019wyp}, and its energy density eventually comes to dominate that of the Universe. However, the angular mode is eventually washed out by the small explicit breaking of the $U(1)$ symmetry.  This creates the entropy of the Universe.  In Fig.~\ref{fig:radial-angular-evolution}, we show a schematic representation of the energy densities of the angular mode, the radial mode, and the thermal bath as a function of the cosmological scale factor $a$. This provides an overview of the cosmological history in this scenario.  Following an inflationary epoch and reheating, the radiation density of the thermal bath (red) dominates.   The energy density of the radial mode (blue dotted curve) can come to dominate at $T_{\rm dom1}$, and is thermalized by the bath at $T_{\rm th}$. The angular mode (blue solid curve) should come to dominate at a temperature we denote $T_{\rm dom 2}$ before being washed out.

In this cosmological scenario, cosmic perturbations can be created from the inflationary fluctuations of $\phi$. Because of the spatial fluctuations in the angular field value, the strength of the kick is modulated, and hence the $U(1)$-charge density (which is related to the angular momentum in field space) has spatial fluctuations. Fluctuations in the $U(1)$-charge density induce fluctuations in the energy density of the angular mode.  These are imprinted on the Standard Model during its washout, and in this way cosmic perturbations are produced.

The above story describes how perturbations are produced, i.e., how the angular mode acts as a curvaton.  We now discuss baryon number  production. As discussed above, the complex field is charged under an approximately conserved $U(1)$ symmetry of the MSSM.  This could be, e.g., $B+L$, but the flat direction should not have a $B-L$ charge.  The charge ensures that the field can be long-lived (due to approximate charge conservation).   But the absence of the exactly conserved $B-L$ charge allows it to be eventually washed out by MSSM interactions. The absence of $B-L$ charge distinguishes the setup from traditional Affleck-Dine baryogenesis.  And although the $U(1)$ charge is eventually washed out by the MSSM interactions, a part of it is transferred into $B-L$ by small $(B-L)$-violating interactions (beyond the MSSM) before washout completes. This $(B-L)$-violation could correspond to dimension-5 Majorana neutrino mass operators \cite{Co:2020jtv,Barnes:2022ren}, Higgs boson decays into right-handed neutrinos $N$ if $m_N$ is small \cite{Barnes:2024jap}, or $R$-parity violation \cite{Co:2021qgl}. We find that the first option proves difficult, but we will discuss the latter two in some detail.

We can recap the chronological picture as follows:  the flat direction takes on a large field value, and it begins to rotate in an elliptical orbit in field space.  Next, the radial mode thermalizes via interactions with the bath, and the orbit becomes circular. Next, as the angular mode comes to dominate the energy density of the Universe, the baryon asymmetry is generated by the transfer of the charge contained in the motion of this angular mode in field space to baryon number. Finally, the angular mode is washed out; this generates the entropy of the Universe and imprints the observed adiabatic perturbations.

This setup naturally avoids too-large baryon isocurvature perturbations. Because of the approximate $U(1)$ symmetry, the angular mode can be long-lived enough to dominate the energy density of the Universe, and then both the baryon number density, $n_B$, and the entropy density, $s$, dominantly come from the angular mode. Therefore, $n_B/s$ can be almost constant across the Universe and the baryon isocurvature perturbations are suppressed. (The domination of the angular mode also guarantees that the $f_{\rm NL}$ associated with the non-Gaussianity of the curvature perturbations is ${\mathcal O}(1)$.)  This is in contrast to the case where the radial mode is responsible for the majority of the entropy of the Universe, in which case $n_B/s$ generically has spatial fluctuations. This point is sometimes missed in other models in the literature; see Appendix~\ref{app:radial curvaton} for a detailed discussion. While the common origin of perturbations and baryon asymmetry in our setup, i.e., from the angular mode, mitigates  isocurvature concerns,%
\footnote{
When the radial mode dominates $(T_{\rm th}<T<T_{\rm dom1})$, the curvature perturbations from the fluctuation of the energy of the radial mode are not negligible, but once the angular mode dominates, the curvature perturbations are given by the fluctuation of the $U(1)$ charge density. 
}
we will see in Sec.~\ref{sec:Baryons} that avoiding too-large isocurvature will place constraints on the details of the washout of the angular field. 

\section{Initiation and thermalization of rotation}
\label{sec:InitAndTherm}
The rotation of $\phi$ is initiated by the Affleck-Dine mechanism~\cite{Affleck:1984fy}, which we review below. However, as discussed above, our interest is not in fields charged under $B-L$. So, we could, for example, consider  $\phi \sim QQQL$  or $\phi \sim U^{c}U^{c}D^{c}E^{c}$  (see Ref.~\cite{Gherghetta:1995dv} for the list of MSSM flat directions).   We  concentrate on the latter example because the $QQQL$ direction leaves a $U(1)$ gauge symmetry unbroken, which can lead to a baryon asymmetry generated via a chiral plasma instability (CPI)~\cite{Co:2022kul}. We discuss more details of the CPI in Sec.~\ref{sec:CPI}.   In this section, we will discuss the dynamics of $\phi$, including the initiation of its rotation and the thermalization of the radial mode.  

\subsection{Initiation of rotation and field evolution}
\label{subsec:int_rot}

We consider the case where the $\phi$ flat direction is lifted by a higher-dimensional term in the superpotential $W \propto \phi^n$. The minimum of the potential is set by the interplay of the higher-dimensional operator and the negative Hubble-induced mass \cite{Dine:1995uk}. This minimum evolves with the expansion of the Universe.  We will be interested in the case where $\phi$ adiabatically tracks this minimum, which happens for $n>6$~\cite{Dine:1995kz}. For concreteness, we  consider a dimension-8 superpotential operator,
\begin{equation}
    W = \frac{1}{8M^5} \phi^8.
\end{equation}
Here, $M$ is the effective cutoff scale.  This may exceed $M_{\rm pl}$ if the superpotential coefficient is suppressed by a flavor symmetry. 

At zero temperature, the potential for the radial direction is given by
\begin{equation}
\label{eq:potentialZeroTemp}
    V(\phi) = \frac{|\phi|^{14}}{M^{10}} + m_{\phi}^2 |\phi|^2- H^2 |\phi|^2 + \left(\frac{A}{M^5} \phi^8 + {\rm h.c.}\right).
\end{equation}
Here $m_{\phi}$ is a supersymmetry-breaking soft mass, and $A$ is a supersymmetry- and $R$-symmetry-breaking scalar term. In principle, finite-temperature corrections to this potential could play an important role~\cite{Anisimov:2000wx,Allahverdi:2000zd}. Considering  $m_{\phi}$ to be temperature-dependent will capture many of the  corrections.  In this section, when we wish to refer explicitly to the zero-temperature mass, we write $m_{\phi,0}$.

Following inflation, $\phi$ initially follows the attractor solution $|\phi|\sim (H M^5)^{1/6}$. The oscillation of the radial mode begins when its mass is comparable to the Hubble expansion rate. Taking into account the minimum of the potential (from $\partial V/\partial \phi =0$) and the mass around it ($\partial V / \partial |\phi|^2$), we find that the field value at the start of oscillations is given by 
%%%%
\begin{eqnarray}
\label{eqn:phiOsc}
   \phi_{\rm osc} &=& \frac{(m_{\rm osc} M^5)^{1/6}}{63^{1/12}} \simeq 1.2 \times 10^{18}  \, {\rm GeV}  \, \left( \frac{m_{\rm osc}}{10 \, \rm{TeV}} \right)^{1/6} \left( \frac{M}{500\;M_{\rm pl}}\right)^{5/6},
\end{eqnarray}
%%%
where we identify $m_{\rm osc}$ as the mass at the onset of the oscillation.  This can correspond to either the zero-temperature or the finite-temperature-corrected mass evaluated at the oscillation temperature $T_{\rm osc}$. From the radiation-dominated expression for the Hubble expansion rate, $H = T^{2}/(cM_{\rm pl})$, where $c = \sqrt{90/(\pi^2g_*)}$ and $g_*$ counts the relativistic degrees of freedom, oscillation begins when $3H = m_{\rm osc}$ at temperature $T_{\rm osc} = \sqrt{ c m_{\rm osc} M_{\rm pl}/3}$.  For $m_{\rm osc} \sim 10$ TeV, this corresponds to an oscillation temperature of roughly 10$^{11}$ GeV. 

When the zero-temperature mass of the radial mode dominates over the finite-temperature mass, the energy density in the radial mode redshifts as matter, which redshifts more slowly than radiation. This makes it possible for the radial mode to eventually dominate the energy density of the Universe. In contrast, when the finite-temperature mass dominates, the radial mode energy density redshifts identically to radiation. We are interested in finding the temperature $T_{\rm dom1}$ at which the radial mode might come to dominate, should it not be thermalized prior to this temperature. We use the subscript ``dom1" to indicate the instant when the radial mode comes to dominate, anticipating that there will be a time when the angular mode will come to dominate the energy density; we denote this instant with a subscript ``dom2."  We find $T_{\rm dom1}$ by using conservation of the $\phi$ number $n_{\phi} \sim m_{\phi} \phi^2$ along with the condition that the radial mode comes to dominate.  These lead to the equations:
\begin{eqnarray}
    \frac{m_{\rm osc}\phi^2_{\rm osc}}{T^3_{\rm osc}}  &=& \frac{m_{\phi,0}\phi^2_{\rm dom1}}{T^3_{\rm dom1}}, \qquad (\rm \phi \; number \; conservation) \\
    m^2_{\phi,0} \phi^2_{\rm dom1} &=& \frac{3}{c^2}T^4_{\rm dom1}, \qquad (\rm Energy \; density \;  when \; \phi \; dominates).
    \label{eq:phidom}
\end{eqnarray}
The zero-temperature mass of $\phi$ must dominate over the finite-temperature one for at least some of the evolution prior to $T_{\rm dom1}$ for $\phi$ to come to dominate. Thus, the mass of $\phi$ should be dominated by  $m_{\phi,0}$ at $T_{\rm dom1}$, i.e., $m_{\phi}=m_{\phi,0}$ in  Eq.~(\ref{eq:phidom}). These two equations lead to
\begin{eqnarray}
    T_{\rm dom1} &\approx& 3.5\times10^{10} \;{\rm GeV}
    \left(\frac{m_{\phi,0}}{10\;{\rm TeV}}\right)^{5/6}
    \left(\frac{M}{500\;{M_{\rm pl}}}\right)^{5/3}
    \min
    \left(
    \left(
    \frac{m_{\phi,0}}{m_{\rm osc}}\right)^{1/6}, \; 1 \right), 
    \label{eq:Tdom1}
\\
    \phi_{\rm dom1} &\approx& 8.1\times10^{17}\;{\rm GeV}\left(\frac{m_{\phi,0}}{10\;{\rm TeV}}\right)^{2/3}\left(\frac{M}{500\;{M_{\rm pl}}}\right)^{10/3}
    \min
    \left(
    \left(
    \frac{m_{\phi,0}}{m_{\rm osc}}\right)^{1/3}, \; 1 \right),
\end{eqnarray}
where, in $T_{\rm dom1} \propto 1/g_*^{1/4}$, we use $g_* = 131.25$ after excluding the degrees of freedom that obtain masses from the large field value of $\phi$, i.e., the $SU(3)_C$ and $U(1)_Y$ vector multiplets along with the chiral multiplets corresponding to the would-be Goldstone modes, as well as the chiral multiplets with Dirac masses $m_1$ and $m_2$. The final factor in the above equations allows for the possibility that the mass at the time of oscillation may be dominated by the thermal one rather than the zero-temperature mass. For a field whose mass is dominated by a thermal one, the field value scales as radiation, $\phi \propto T$, rather than matter. Even though the field amplitude redshifts more slowly when the finite-temperature mass dominates, $T_{\rm dom1}$ is lowered with respect to the zero-temperature case since the temperature-dependent mass causes the field to start its oscillation earlier.

Understanding whether the thermal mass is actually important for the evolution requires computing the thermal effective potential. Details of the effective potential computation for a flat direction $\phi\sim U_{i}^{c} U_{j}^c D_{k}^c E_l^c$ are given in Appendix \ref{sec:ThermalPot}. To determine the effective potential,  it is important to determine which fields get a mass from a large $\phi$ field value. This also impacts which fields are present in the bath to provide for thermalization channels and to wash out the angular mode, see Sec.~\ref{sec:Therm} and Sec.~\ref{sec:Washout}. In the basis where the Yukawa couplings are diagonal,  the large field values for the $U^{c}$ components of the flat direction marry together (a linear combination of colors and generations of) $Q$ and $H_{u}$ to give a Dirac mass of size $m_1=\sqrt{y_{u_i}^2+y_{u_j}^2}\phi/2 \equiv y_1\phi/2$.  Similarly, the $D^{c}$ and $E^{c}$ field values act to marry $H_{d}$ to a linear combination of (another color/generation of) $Q$ and $L$ with mass $m_2=\sqrt{y_{d_k}^2+y_{e_l}^2}\phi/2 \equiv y_2\phi/2$. In what follows, for concreteness, we take $\tan\beta =5$ and
\begin{equation}
\label{eq:choiceOfPhi}
    \phi \sim U_{3}^c U_{2}^c D_{2}^c E_2^c.
\end{equation}
The choice of $\tan\beta$ quantitatively affects the parameter space, but the precise value does not change the qualitative picture.  This value is chosen as one that could conceivably realize the observed Higgs mass for the wide range of supersymmetry-breaking masses considered here ($\mathcal{O}(1)$ TeV -- $\mathcal{O}$(100) TeV). The presence of $U_{3}^{c}$ in the flat direction ensures a positive radiative correction to the mass of the flat direction from the large Yukawa coupling. This prevents the generation of $Q$-balls~\cite{Coleman:1985ki,Kusenko:1997zq,Kusenko:1997si,Kasuya:1999wu} for gaugino masses not much larger than the scalar masses~\cite{Enqvist:2000gq,Co:2022qpr}. This choice of flat direction means  $m_1 \sim \phi$ (owing to the large top Yukawa coupling), but $m_{2}\ll \phi$ due to the relatively small strange and muon Yukawa couplings.   Gauge fields with symmetries broken by the large $\phi$-field value will also obtain large masses  $m_g = g_i \phi/2$.  For the flat direction of choice, both $SU(3)_C$ and $U(1)_Y$ are broken.

We find that for the parameter space of interest, for $M>10\; M_{\rm pl}$ the zero-temperature mass dominates at the time of oscillation.  For details, see Appendix \ref{sec:ThermalPot}, especially Fig.~\ref{fig:thermalOverzeroTemp}. We also find that, for $M < 10 \;M_{\rm pl}$, because some of the MSSM particles that couple to $\phi$ become light during the evolution, there can exist several points in time at which the Hubble scale coincides with $m_\phi$, and the beginning of the oscillation becomes highly dependent on the  reheating model. To avoid this complication, we will consider  $M > 10 \;M_{\rm pl}$ and assume that the reheating completes by the beginning of the oscillation.

We now comment on the angular direction. We first work under the assumption that the thermalization of the radial mode occurs after it comes to dominate ($T_{\rm dom1} > T_{\rm th}$). If the initial rotation occurred with ellipticity, the charge density that is stored in the angular direction at the time of radial mode thermalization is given as $2\epsilon m_{\phi} \phi^2_{\rm th} / (1+\sqrt{1-\epsilon^2})$ where the subscript ``th" indicates the time when the radial mode thermalizes. The parameter $\epsilon$ is defined to be the ratio of the energy density stored in the angular direction to the total energy stored in the complex scalar field; this parameterizes how circular the motion is ($\epsilon \rightarrow 1$ corresponds to circular motion). We will discuss the determination of this temperature in some detail in the next section. The conservation of the angular charge and the condition that the energy density in the angular mode is equal to that of the bath (i.e., the angular mode comes to dominate) lead to the following equations,
\begin{eqnarray}
    \frac{2\epsilon}{1+\sqrt{1-\epsilon^2}}\frac{m_{\phi}\phi^2_{\rm th}}{T^3_{\rm th}}  &=& \frac{m_{\phi}\phi^2_{\rm dom2}}{T^3_{\rm dom2}} \qquad (\rm angular \; charge), \label{eq:Tdom2}\\
    m^2_\phi \phi^2_{\rm dom2} &=& \frac{3}{c^2}T^4_{\rm dom2} \qquad (\rm energy \; density \; when \; angular \; mode \; dominates). \nonumber
\end{eqnarray}
The subscript ``dom2" denotes when the angular mode dominates the total energy density. 

\subsection{Thermalization of the radial mode}
\label{sec:Therm}

Thermalization of the radial mode can proceed either via gauge or Yukawa interactions.  For concreteness we continue to consider the $U^{c}_3U^{c}_2D^{c}_2E^{c}_2$ direction. This section is concerned with the computation of the thermalization rate $\Gamma_{\rm th}$.  This will allow a determination of the thermalization temperature, and ultimately, an estimate of $T_{\rm dom2}$.

\subsubsection{Via gauge fields}
\label{sec:Thermgauge}

Which gauge fields are relevant for the thermalization process? The $SU(3)_C$ and $U(1)_Y$ gauge bosons are made heavy by the Higgs mechanism associated with the large field value of $\phi$.  Processes involving these gauge fields as external states are therefore exponentially suppressed for temperatures $T \lsim \phi$. Moreover, diagrams that include these heavy gauge fields as internal degrees of freedom vanish when mediating couplings between $\phi$ and its excitations. So, instead we consider $SU(2)_{L}$ gauge bosons in the external state. These gauge fields remain light in the presence of the large $\phi$ field value.  

Integrating out $SU(2)_L$-charged matter that receives a large mass (see the discussion above Eq.~(\ref{eq:choiceOfPhi})) induces an effective interaction between $\phi$ and the $SU(2)$ gauge bosons (see also the discussion in Appendix \ref{sec:ThermalPot}). The effective potential takes the form:
%%%%
\begin{equation}
\label{eqn:EffInt}
    \mathcal{L}_{\rm gauge} \supset \frac{\alpha_2}{4\pi} W_{\mu \nu} W^{\mu \nu} \log{\left(\frac{\phi\phi^{\dagger}}{M_*^2}\right)}. 
\end{equation}
%%%%
The associated dissipation rate is given by~\cite{Bodeker:2006ij,Laine:2010cq,Mukaida:2012qn}
\begin{equation}
\label{eqn:lightgaugeTherm}
    \Gamma^{\rm light \; gauge} = \left(\frac{1}{8\pi^2}\right)^2\frac{(12\pi \alpha_2)^2}{\log(\alpha_2^{-1})}\frac{T^3}{\phi^2}.
\end{equation}
Because $\phi$ undergoes elliptical motion, the value of $\phi$ changes during a cycle. The dissipation rate is enhanced at smaller field values. We discuss details of the elliptical motion and its impact on thermalization in Appendix \ref{sec:appOrbital}.   Here, we quote the relevant results.  Accounting for this elliptical motion, we find an effective thermalization rate corresponding to Eq.~(\ref{eqn:lightgaugeTherm}), 
\begin{equation}
    \Gamma^{\rm light \; gauge}_{\rm eff} = \frac{1+\sqrt{1-\epsilon^2}}{\epsilon}\left(\frac{1}{8\pi^2}\right)^2\frac{(12\pi \alpha_2)^2}{\log(\alpha_2^{-1})}\frac{T^3}{r_0^2}.
\end{equation}
Here, $\epsilon$ parameterizes the ellipticity of the motion, and $r_{0}$ is the major axis of the motion.  The rate can be enhanced at small $\epsilon$. If $\epsilon$ is sufficiently small, over the course of the elliptical motion, the sampled values of $\phi$ may be sufficiently small that the degrees of freedom integrated out to give Eq.~(\ref{eqn:EffInt}) could become light. While not relevant for the parameter space we consider, if all such fields were to become light,  the dissipation rate in Eq.~(\ref{eqn:lightgaugeTherm}) should no longer be used.  Thermalization via Yukawa interactions, discussed in the next section, would apply instead.

\subsubsection{Via Yukawa couplings}
The radial mode could be thermalized by Yukawa interactions with fields in the bath.  If the fields interacting with the condensate have their full thermal abundance $\propto T^3$, the thermalization rate is given parametrically by
\begin{equation}
\Gamma_{\phi,\;\rm Light} = \alpha_2y_i^2T,
\end{equation}
with $y_i$ the relevant coupling between the field and the condensate, which can be either $y_1$ or $y_2$. However, even if the abundance of the field in question is exponentially suppressed, it could still be relevant for thermalization, but with an exponentially suppressed rate,
\begin{equation}
\Gamma_{\phi,\;\rm Heavy} = \frac{\alpha_2  y_i T^{2}}{\phi} e^{-\frac{m_i}{T}},
\end{equation}
where $m_i$ is the mass of the external heavy field.%
\footnote{
Here we compute the rate based on the simple scattering picture $\phi + (\text{heavy particle}) \rightarrow (\text{heavy particle}) + W$ in the vacuum. Including finite-temperature effects~\cite{Tanin:2017bzm,Banerjee:2025nvs,Banerjee:2025qyg} can change the prefactor of the rate. However, because $\Gamma_{\phi,{\rm Heavy}}$ is exponentially sensitive to $\phi/T$, a more precise rate would change the timing of thermalization only by an $\mathcal{O}(1)$ factor.
}
Again, the elliptical motion can affect the thermalization rates. The effective rate for $\epsilon < 1$ can be found in Appendix~\ref{sec:appOrbital}.

\begin{figure}
    \includegraphics[width=0.495\textwidth]{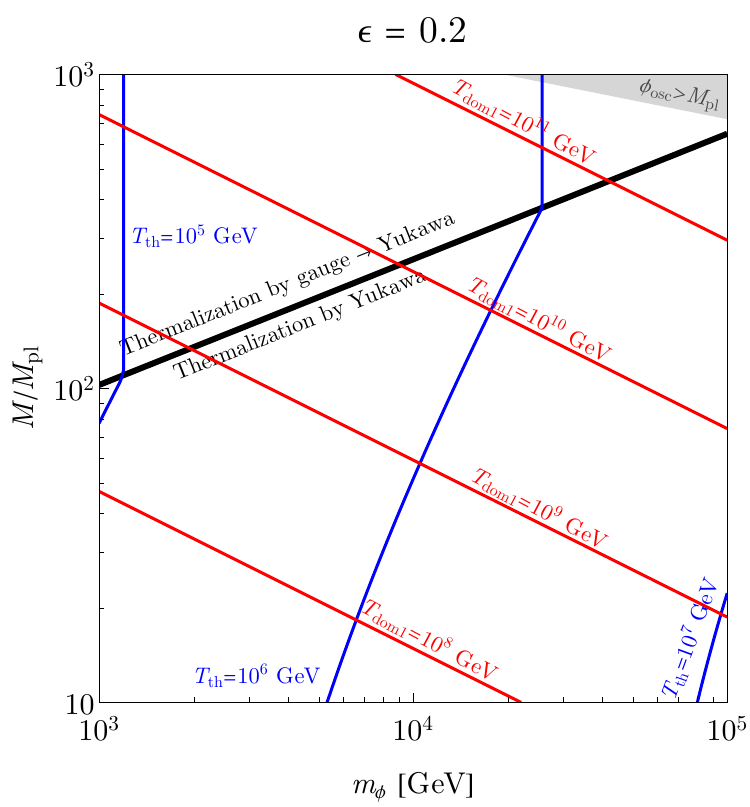}
    \includegraphics[width=0.495\textwidth]{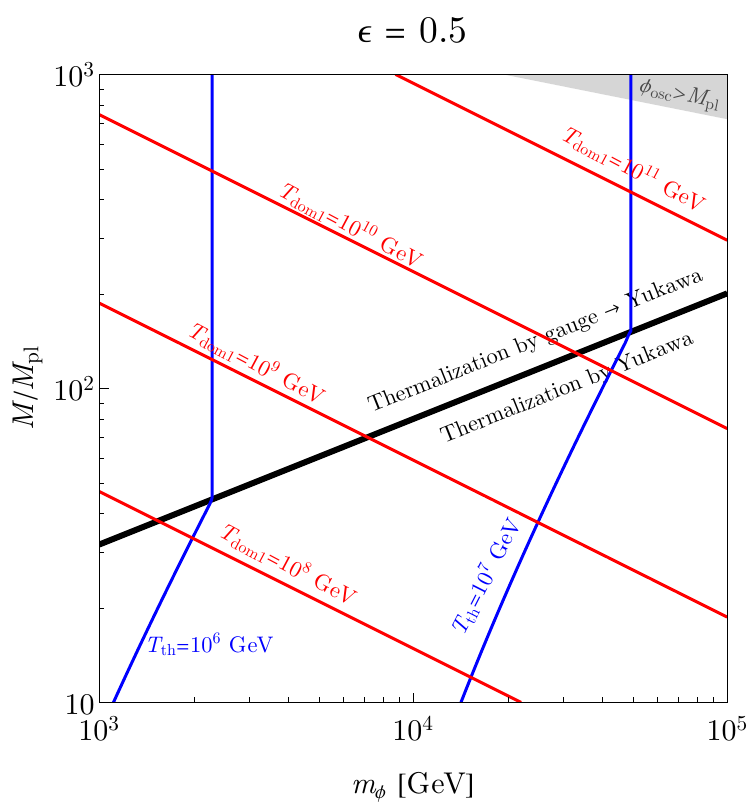}
    \caption{ Temperatures relevant for the thermal history in the $m_{\phi}$ vs. $M/M_{\rm pl}$ plane. Blue contours show the thermalization temperature $T_{\rm th}$, which for 
     $\epsilon=0.5$ coincides with the temperature of angular mode domination $T_{\rm dom2}$. Red contours show $T_{\rm dom1}$, the temperature at which the energy density in the radial field begins to dominate the bath.  Everywhere in the plane, $T_{\rm dom1} > T_{\rm th}$, i.e., the energy density in $\phi$ comes to dominate the thermal bath prior to thermalization. Below the black line, the thermalization process is due to Yukawa interactions.  Above the black line, thermalization is initiated by gauge interactions but is completed by Yukawa interactions. In the gray-shaded region, $\phi_{\rm osc} > M_{\rm pl}$, and higher-dimensional terms in the potential are not negligible.}
\label{fig:Thermalization}
\end{figure}

\subsubsection{Thermalization results}
\label{sec:thermResults}

Armed with the thermalization rates of the previous sections, we are in a position to determine the temperature $T_{\rm th}$ when thermalization of the radial mode completes.  

Thermalization is said to begin when entropy is efficiently produced, namely, when the radiation generated by thermalization dominates the pre-existing radiation.  This  corresponds to the condition \(\rho_r \Gamma_{\rm th} \simeq \rho_R H\).  Thermalization completes when the energy density of $\phi$ is depleted. These two events can result from different thermalization processes as discussed  in detail in Appendix~\ref{sec:appOrbital}. 
In principle, the thermalization history can be divided into three cases: 1) the thermalization is initiated and completed by the scattering via light gauge field, 2) the thermalization is initiated and completed by the Yukawa interaction, and 3) a hybrid case where the thermalization is initiated by the scattering via light gauge field but is completed by the Yukawa interaction (see App.~\ref{sec:appOrbital} for a detailed explanation).\footnote{A fourth case, where thermalization is initiated by a Yukawa interaction and then completed by gauge interactions, does not apply for our choice of flat direction.  This is because the Yukawa thermalization process depends exponentially on temperature.  So, if it is initially relevant for  thermalization, it will also cause it to  rapidly complete as the temperature begins to increase, so case 2) applies.} 

In Fig.~\ref{fig:Thermalization}, we summarize some of the relevant temperatures for thermalization for $\epsilon=0.2$ (left) and $\epsilon=0.5$ (right). Because $m_{\phi}$ and the suppression scale $M$ of the higher-dimensional operator are relevant for the onset of $\phi$ dynamics, see  Sec.~\ref{sec:InitAndTherm}, we show these temperatures in the $m_{\phi}$ vs.~$M/M_{\rm pl}$ plane.   Blue contours show the thermalization temperature $T_{\rm th}$, which for $\epsilon=0.5$  coincides with $T_{\rm dom 2}$, the temperature where the energy density of the  angular mode dominates. Throughout the parameter space, we find that thermalization is always completed by the Yukawa interaction, which corresponds to case 2 or 3. The Yukawa interaction involving $m_{2}$ is the relevant one, simply because it has a reduced exponential suppression. Below the black line, thermalization is initiated and completed by the exponentially suppressed Yukawa interaction (case 2).  In the remainder of the plane, the thermalization is initiated by the gauge interaction but is completed by the Yukawa interaction (case 3). Red contours indicate $T_{\rm dom1}$, the temperature at which the radial mode comes to dominate the energy density.  This temperature exceeds the temperature of thermalization throughout the plane, indicating that the radial mode does indeed dominate prior to thermalization. Consequently, entropy is released upon completion of this thermalization process. When $\phi_{\rm osc}$ exceeds $M_{\rm pl}$, higher-dimensional terms of $\phi$ are not negligible. To avoid too-large non-Gaussianity, we will require  $T_{\rm dom2} > T_{\rm WO}$, so that the angular mode comes to dominate before it is washed out.  This washout is the subject of the following section.

For a wide range of initial angular displacement $\theta_i$ and $A$-terms in Eq.~\eqref{eq:potentialZeroTemp}, we find that $\epsilon \sim 0.2$ is easily obtained whereas $\epsilon = 0.5$ would require some fine-tuning of $\theta_i$ and the $A$-term (see App.~\ref{app:radial fluctuations} and Fig.~\ref{fig:radialfluctuation}). Therefore, we take $\epsilon=0.2$ as our benchmark value throughout the remaining discussions in this paper. For concreteness, we choose $M=500\;M_{\rm pl}$ for the remainder of our analysis. To the left of the black line in Fig.~\ref{fig:Thermalization}, the thermalization proceeds via case 3). In this case, we find that the temperature after thermalization completes is independent of $M$. So, in this region, our results also hold for all $M\geq 500\;M_{\rm pl}$ outside the gray region in Fig.~\ref{fig:Thermalization}.

\section{Washout}
\label{sec:Washout}

The washout process leads to the reheating of the Universe and the imprinting of perturbations.  We discuss the details of the perturbations in the next section. The focus of this section will be the determination of the washout rate. The washout must take place after the energy density of the Universe is sufficiently dominated by that stored in the Affleck-Dine field.  In this way,  non-Gaussianity is suppressed. Also, in this regime, the Universe is described by a single degree of freedom, which suppresses baryon isocurvature perturbations, see Sec.~\ref{sec:baryoniso}.   Near the end of washout, there is the potential for the generation of a CPI, which is undesirable in the present context.  In this section, we will also discuss how this CPI can be avoided.  

\subsection{Identification of flat-direction symmetries}
\label{sec:WashoutRates}

To determine the washout rate, we  identify the symmetries that are respected by the flat direction, and then identify the interactions needed to wash out the relevant charges.  The washout rate will be determined by the slowest of these interactions. 

Because electroweak (EW) sphaleron processes are rapid at the temperatures of interest, when searching for symmetries (and the associated interactions)  relevant for the determination of the washout rate, we can restrict our discussion to those charges that correspond to symmetries that are non-anomalous under $SU(2)_{L}$.  In the next subsection, we discuss in detail the processes by which the corresponding charges can be washed out.

For a flat direction of the form $U_{i}^{c} U_{j}^c D_{k}^c E_l^c$, there are {\bf chiral symmetries} (and an associated charge) associated with  the individual quarks and leptons appearing in the flat direction, e.g., a $U(1)_{u^c_i}$, under which the relevant field has charge $+1$ and the remaining (super)fields are uncharged.  These symmetries are broken by Yukawa couplings.\footnote{Such symmetries are also anomalous under $SU(3)_{C}$ in the quark case, so $SU(3)_C$ sphalerons could in principle play a role in breaking them, though the large breaking of $SU(3)_C$ by $\phi$ tends to suppress the associated rate.}  
 
The flat direction is also charged under an {\bf $R$ symmetry}.  This symmetry can be broken by gaugino masses. The $SU(2)$ vector multiplets are light, so the $R$-symmetry breaking by the wino mass is always effective.

It is also charged under {\bf generation-dependent baryon/lepton numbers}. Consider $B_{i}$ under which $[Q_{i}]=+1$ and $[U^{c}_{i}]=[D^{c}_{i}]=-1$. Such a symmetry is non-anomalous under $SU(3)_C$ and is unbroken by diagonal Yukawa couplings.  However, it has an $SU(2)_L$ anomaly. To avoid this anomaly, we can instead consider $B_{i}-B_{j}$. Depending on the generations of the quarks in the flat direction, the flat direction can be charged under such a symmetry.  For example, for $U_{3}^c U_2^c D_2^c E_{2}^c$, the flat direction is charged under $B_{3} - B_{2}$. These symmetries are broken by squark mixing or by  Cabibbo–Kobayashi–Maskawa (CKM) mixing. Similarly, a non-anomalous symmetry can be formed from $L_{i}-L_{j}$ leaving all quark fields uncharged.  If either $i$ or $j$ corresponds to the generation of the $E^{c}$ that appears in the flat direction, the flat direction is charged under the symmetry.  Although this symmetry is unbroken by leptonic Yukawa couplings, it can be broken by new flavor mixings in the slepton sector. While Pontecorvo–Maki–Nakagawa–Sakata mixing could, in principle, play a role in breaking these symmetries, these interactions would be suppressed by neutrino masses.  

There is also a {\bf Peccei-Quinn (PQ) symmetry} under which, say, $[H_{u}]=[H_{d}]=+1$ and the right-handed up and down-type quarks, and right-handed lepton fields have charge $-1$.  This particular charge assignment has an anomaly with respect to $SU(2)_L$, and so EW-sphaleron interactions spoil this symmetry. However, a non-anomalous $\rm PQ^{\prime}$ symmetry can be formed by taking a linear combination of the above PQ symmetry and lepton number, ${\rm PQ}^{\prime}= {\rm PQ} -\frac{2}{3} L$. This $\rm PQ^{\prime}$ symmetry is unbroken by Yukawa couplings and $SU(2)_L$ sphalerons.  This is broken by the $\mu$ or $B \mu$ term.%
\footnote{The symmetry as defined above is broken by $SU(3)_C$ sphalerons (an $SU(3)_C$-anomaly is maintained, even when taking a linear combination with lepton number as described above).
However, the sphalerons leave a linear combination of this symmetry and the right-handed up-quark chiral symmetry unbroken, and  washout would require up-quark Yukawa interactions.
} 

\subsection{Washout rates in the effective field theory}
\label{WO:EFT}

The goal of this section is to identify the suite of processes relevant for washout.  This allows us to find the bottleneck process at any given time, and hence the effective washout rate $\Gamma_{\rm WO}$. Washout proceeds in an era where  the temperature is lower than the flat-direction field value, $T < \phi$. This motivates working in an effective field theory (EFT) where states with masses of order $\phi$ have been integrated out.  Heavy fields would have Boltzmann-suppressed abundance and cannot carry an appreciable charge.  So, we keep only the light degrees of freedom and determine which symmetries must be broken to wash out the charge. 

Without loss of generality, we can choose the flat direction to be parameterized as $(U_3^c)^R(U_2^c)^B(D_2^c)^G E_2^c$ where the superscripts (R,G,B) correspond to colors. For this choice of flat direction, the heavy fields not only include the gauge bosons of $SU(3)_C$ and $U(1)_Y$ (which get masses $\sim g_{i} \phi$), but also those states with mass $y_{1} \phi$, since $y_{1}\sim y_{t}$.  For our choice of flat direction, $y_{2} \sim y_{\mu,s}$; see discussion above Eq.~(\ref{eq:choiceOfPhi}).  So, $y_{2} \ll y_{1}$, and we keep those states with mass $m_{2} \sim y_{2}\phi/2 $ in our EFT. Working within this EFT, we can discuss how to break symmetries and wash out the charge contained in the flat direction $\phi$.

The fields inhabiting the effective theory are:
\begin{eqnarray}
\label{eqn:LightFields1}
H_{d},\;\phi,\;L_1,\;L_2,\;L_3,\;Q_1^R,\;Q_1^G,\;Q_1^B,\;Q_2^R,\;Q_{2}^{G}, \;Q_3^G,\;Q_3^B, \; \xi \sim (y_cQ_3^R-y_tQ_2^B),\\
(U_1^c)^{R}, \;  (U_1^c)^{G},\; (U_1^c)^{B}, \; (D_1^c)^{R}, \;  (D_1^c)^{G}, \; (D_1^c)^{B}, \; (D_3^c)^{R}, \;  (D_3^c)^{G}, \; (D_3^c)^{B}, \; E_1^{c},  \; E_3^c. 
\label{eqn:LightFields2}
\end{eqnarray}
%%%%%%%%%
Note that the other $U^{c}_{i}$ and $D^{c}_{i}$ that do not appear in the flat direction are absent from this list since they act as would-be Goldstones and are eaten by heavy gluons since $SU(3)_C$ is broken by  the non-zero $\phi$.

We can systematically determine whether washout occurs by first assigning a charge to each of the fields above.  We denote the chemical potential associated with a field $\Phi$ as $[\Phi]$.  If a process is in equilibrium, it equates those chemical potentials participating in the process via a detailed balance relation \cite{Harvey:1990qw}.  Washout is achieved when a series of processes forces the chemical potential of the flat direction to satisfy $[\phi]=0$.  We refer to the slowest of these processes as the bottleneck process.  The bottleneck process rate sets the washout rate.

Conserved charges associated with unbroken $U(1)$ symmetries impose relations among those chemical potentials. These unbroken symmetries can be identified as a linear combination of $U(1)$ symmetries (here $Y$ and relevant global symmetries such as $B-L$, $B_{3}-(B_{2}+B_{1})/2$, etc., if not explicitly broken) and the generators of the Cartan subalgebra of spontaneously broken non-Abelian symmetries (here, $T_{3}$ and $T_{8}$ of $SU(3)_C$). Conservation law(s) correspond to the linear combination(s) under which $\phi$ is uncharged. However, precisely because the conserved charges are those left unbroken by the non-zero value of $\phi$, imposing the relevant conservation laws will have no bearing on whether $[\phi]=0$.  So, we do not have to include the relation imposed by the conservation laws to determine \emph{whether} washout occurs. However, if we wish to determine the particular value of the chemical potential of each field prior to the washout, it is necessary to take into account these conservation laws. This will prove relevant in Sections~\ref{sec:CPI} and \ref{sec:Baryons}.

We now discuss the  processes that are relevant for imposing detailed balance equations.   $R$-symmetry is readily broken by scattering processes involving the wino mass. This means charges need not be assigned separately for different particles in a  supermultiplet.  We also work under the assumption that lepton flavor violation is rapid owing to large slepton mixing, as perhaps motivated by the observation of neutrino mixing angles. This sets
\begin{equation}
\label{eq:LeptonmixingCharge}
[L_1] =[L_2]=[L_3] \equiv [L].
\end{equation}
The rapid EW sphaleron rate ensures
\begin{equation}
\label{eq:WSCharges}
    -[\phi] + [H_{d}]+[\xi]+[Q_3^G]+[Q_3^B]+[Q_2^R]+[Q_2^G]+[Q_1^R]+[Q_1^G]+[Q_1^B]+3[L]=0.
\end{equation}
The contribution of $[\phi]$ to this equation can be thought of as arising from the effective interaction $(\ln\phi) W \tilde{W}$ that arises from integrating out the heavy doublet with mass $m_1$. Note that Eq.~(\ref{eq:WSCharges}) is consistent with the analogous relation among the chemical potentials when $H_u$ and $Q_3^R$ are light, and the interaction by $y_1$ is effective, $[\phi] + [H_{u}]+[Q_3^R]=0$. 

As we will discuss in detail below, we can verify that the following  additional processes must be in equilibrium to complete the washout: (1) color exchange (via heavy gluons), 
(2) second-generation down-type and charged lepton chiral symmetry-violating interactions,  
(3) $Q_1-Q_2$ mixing and 
(4) PQ-symmetry-violating interactions. 
When all these reactions are in equilibrium, no global symmetry remains to protect the charge contained in $[\phi]$. 

\begin{enumerate}
\item{The \emph{color-exchange process} (see Fig.~\ref{fig:rates1}~(1)) occurs by exchanging off-shell $SU(3)_C$ gauge fields. It enforces the following independent relationships among the charges of quarks of different colors:
\begin{eqnarray}
\label{eq:colorCharge1}
(R\bar{G} \;\rm{gluon \; exchange}):[\xi]-[Q_3^G]=[Q_2^R]-[Q_2^G]=  [Q_1^R]-[Q_1^G]\\
\label{eq:ColorCharge2}
(R\bar{B} \;\rm{gluon \; exchange}):[\xi]-[Q_3^B]=[Q_2^R]-[\xi]=  [Q_1^R]-[Q_1^B]
\end{eqnarray}
The analogous relations arising from $G\bar{B}$ gluon exchange are redundant.  The washout rate associated with these processes is
\begin{equation}
\label{eqn:colorRate}
    \Gamma_{\rm color} = \frac{1}{8\pi}\frac{T^7}{\phi^6}.
\end{equation}
The rate above is suppressed by a factor of $T^2/\phi^2$ in comparison with the scattering rate $\sim T^5/\phi^4$. This is because the asymmetry stored in particles in the bath $\sim m_\phi T^2$ is smaller than that in the rotation $\sim m_\phi \phi^2$ by a factor of $T^2/\phi^2$~\cite{Co:2019wyp}.
%%%%%%%
%%%%%%%%
\begin{figure}[tbp]
\centering

\tikzset{
  wino/.style={
    /tikzfeynman/fermion,
    postaction={draw, decorate,
      decoration={snake, amplitude=1.2pt, segment length=6pt}
    }
  },
  antiwino/.style={
    /tikzfeynman/anti fermion,
    postaction={draw, decorate,
      decoration={snake, amplitude=1.2pt, segment length=6pt}
    }
  }
}

\begin{minipage}{0.48\textwidth}
\centering
\resizebox{0.8\linewidth}{!}{
\begin{tikzpicture}
\begin{feynman}
\vertex (a-i1) at (-2,  1.2) {$Q^R_i$};
\vertex (a-i2) at (-2, -1.2) {$Q^G_j$};
\vertex (a-v1) at (0,  1.0);
\vertex (a-v2) at (0, -1.0);
\vertex (a-f1) at (2,  1.2) {$Q^G_i$};
\vertex (a-f2) at (2, -1.2) {$Q^R_j$};

\diagram*{
  (a-i1) -- [fermion] (a-v1) -- [fermion] (a-f1),
  (a-i2) -- [fermion] (a-v2) -- [fermion] (a-f2),
  (a-v1) -- [gluon, edge label=$g$] (a-v2),
};
\end{feynman}
\end{tikzpicture}
}

\vspace{0.2cm}
\textbf{(1)}
\end{minipage}
\hfill
\begin{minipage}{0.48\textwidth}
\centering
\resizebox{\linewidth}{!}{
\begin{tikzpicture}
\begin{feynman}
\vertex (b-phi) at (-2,  1.2) {$\phi$};
\vertex (b-q2)  at (-2, -1.2) {$Q_2^G$};
\vertex (b-v1) at (0,0);
\vertex (b-v2) at (2,0);
\vertex (b-w)  at (4,  1.2) {$W$};
\vertex (b-hd) at (4, -1.2) {$\widetilde{H}_d$};

\diagram*{
  (b-phi) -- [charged scalar] (b-v1),
  (b-q2)  -- [fermion] (b-v1),
  (b-v1)  -- [anti fermion, edge label=$\widetilde{H}_d$] (b-v2),
  (b-v2)  -- [boson] (b-w),
  (b-v2)  -- [anti fermion] (b-hd),
};
\end{feynman}
\end{tikzpicture}
}

\vspace{0.2cm}
\textbf{(2)}
\end{minipage}

\vspace{0.8cm}

\begin{minipage}{0.48\textwidth}
\centering
\resizebox{\linewidth}{!}{
\begin{tikzpicture}
\begin{feynman}
\vertex (c-qi) at (-2,  1.2) {$Q_1$};
\vertex (c-win) at (-2, -1.2) {$\widetilde{W}$};
\vertex (c-v1) at (0,0);
\vertex (c-mi) at (1.6,0);
\vertex (c-v2) at (3.2,0);
\vertex (c-qj) at (5.2,  1.2) {$Q_2$};
\vertex (c-wout) at (5.2, -1.2) {$\widetilde{W}$};

\diagram*{
  (c-qi) -- [fermion] (c-v1),
  (c-win) -- [wino] (c-v1),

  (c-v1) -- [charged scalar, edge label=$\widetilde{Q}_1$] (c-mi),
  (c-mi) -- [charged scalar, edge label=$\widetilde{Q}_2$] (c-v2),

  (c-v2) -- [fermion] (c-qj),
  (c-v2) -- [wino] (c-wout),
};

\node at (c-mi) {$\times$};
\node at (1.6,-0.45) {$m_0^2\delta_{12}^Q$};
\end{feynman}
\end{tikzpicture}
}

\vspace{0.2cm}
\textbf{(3a)}
\end{minipage}
\hfill
\begin{minipage}{0.48\textwidth}
\centering
\resizebox{\linewidth}{!}{
\begin{tikzpicture}
\begin{feynman}
\vertex (d-phi)   at (-2,  1.0) {$\phi$};
\vertex (d-hd)    at (-2, -1.0) {$\widetilde{H}_d$};
\vertex (d-v1)    at (0,0);
\vertex (d-eff)   at (2.3,0);
\vertex (d-wino)  at (4.3, 1.0) {$\widetilde{W}$};
\vertex (d-sqj)   at (4.8,-1.0) {$\widetilde{Q}_1^G$};

\diagram*{
  (d-phi)  -- [charged scalar] (d-v1),
  (d-hd)   -- [fermion] (d-v1),
  (d-v1)   -- [anti fermion, edge label=$Q_1^G$] (d-eff),
  (d-eff)  -- [wino] (d-wino),
  (d-eff)  -- [anti charged scalar] (d-sqj),
};

\filldraw[black] (d-v1) circle (3.5pt);

% label only delta_{2j}
\node at (0,-0.55) {$\delta_{12}^Q$};

\end{feynman}
\end{tikzpicture}
}
\vspace{0.2cm}
\textbf{(3b)}
\end{minipage}

\caption{Some processes relevant for washout of the angular direction: (1) A color exchange process mediated by a heavy gluon. (2) An example of a chiral-symmetry-breaking process. In (3a) and (3b) we show processes that can break generation-dependent symmetries.  The process shown in (3a) contains a scalar mass-insertion on the internal line. In (3b) we have effective flavor violation at the Yukawa vertex, which arises when going to the basis where scalar masses are diagonal.}
\label{fig:rates1}

\end{figure}
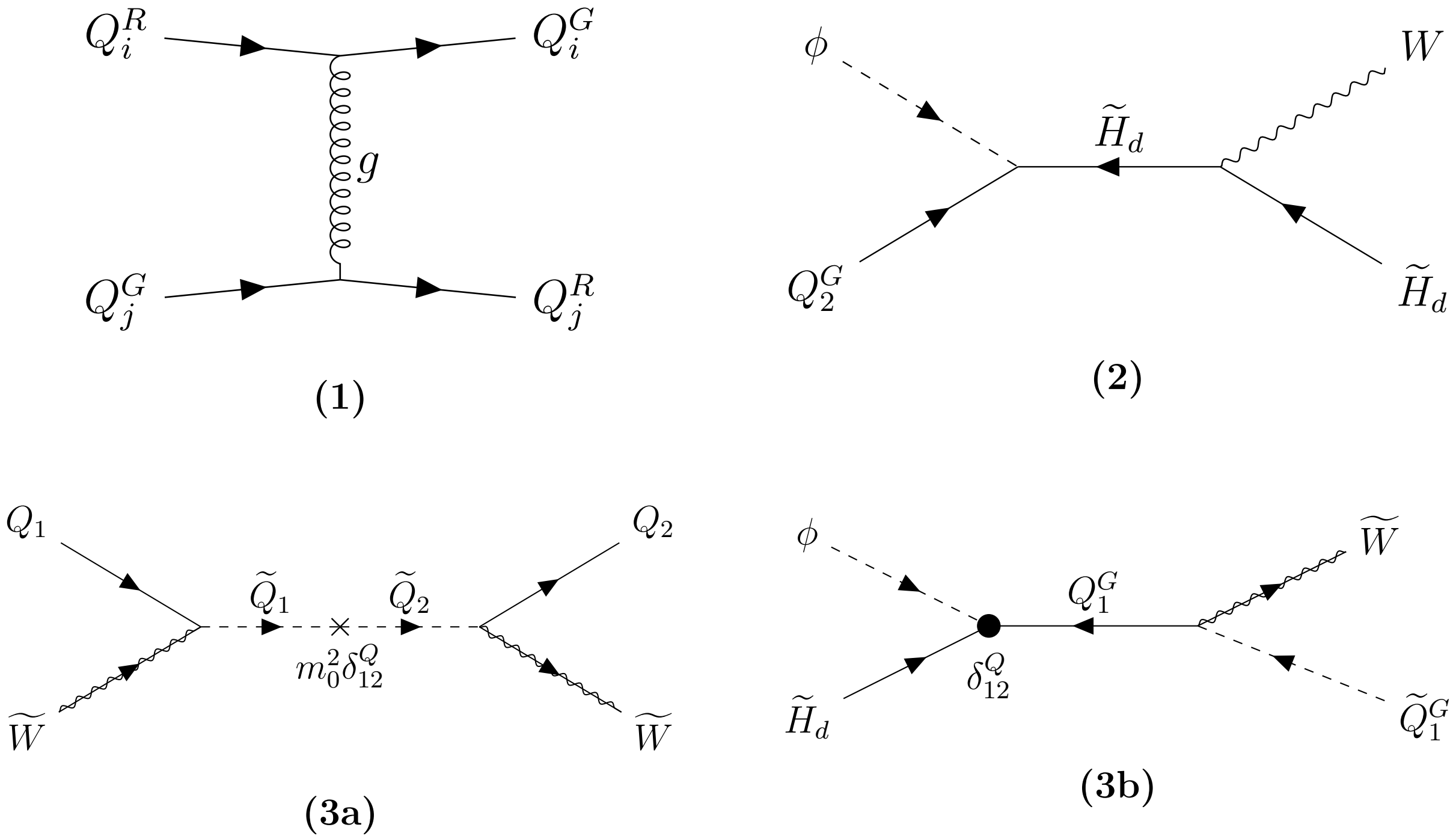

\item{
The \emph{chiral symmetries} associated with the down-type sector of the second generation can be broken by the Yukawa interactions that involve $y_2 \sim y_{\mu,s}$. 
We consider scattering of $\phi$ with $L_2/Q_2$ into $H_d$ and $W$, see Fig.~\ref{fig:rates1}~(2). The rate of this  process is
\begin{equation}
\label{eqn:Yukawarate}
    \Gamma_{\rm Yuk} = \frac{1}{8\pi} g_2^2 y_2^2 T.
\end{equation}
Since this scattering involves $\phi$ itself, the rate is not suppressed by $T^2/\phi^2$. It enforces%
\footnote{
One could alternately take a linear combination of $L_2$ and $Q_2^G$, call it $\chi$, that couples to $\phi$ and $H_d$, while the orthogonal linear combination $\eta$ would not. In this basis, the Yukawa interaction would only yield a single equation for $[\chi]$ rather than  the two given here. In this basis, an additional color exchange interaction appears.  The relation given in the middle of Eq.~\eqref{eq:colorCharge1} that involves $Q_{2}^{G}$ would be replaced by a pair, one involving $[\chi]$ and another involving $[\eta]$. As a result, in both bases, we obtain the same relations for $[L_2]=[Q_2^G]$ and $[\chi]=[\eta]$. 
}
\begin{equation}
\label{eqn:DownYukawaCharges}
[\phi] + [Q_{2}^G] + [H_{d}]=0, \qquad [\phi] + [L_2]+ [H_{d}]=0.
\end{equation}
 We find that this is never the bottleneck process.
}
%%%%%%%%%%%%%%%%%%
\item{
The violation of \emph{generation-dependent symmetries} can be calculated in either the Yukawa basis (where Yukawa couplings are diagonalized) or the scalar mass basis (where scalar masses are diagonal), see Ref.~\cite{Co:2021qgl} for related discussion.   The symmetry-violation rate is determined by the smaller of the two calculated rates~\cite{Davidson:1996cc,Davidson:1997mc}. Effectively, the more rapid rate determines the basis. 

Our focus is on 1-2 mixing in the $Q$ sector. We consider mixing via the scalar mixing of $SU(2)_L$ quark doublets, since the interaction rate of singlets is suppressed due to the heavy $SU(3)_C\times U(1)_Y$ gauge bosons.

In the Yukawa basis, the rate is determined by attaching the $SU(2)$ gauge field after an off-diagonal mass insertion in the squark propagator, see Fig.~\ref{fig:rates1}~(3a). This rate is
\begin{equation}
    \Gamma_{\rm mix\text{-}Yukawa,EFT}=\frac{g_2^4}{8\pi} \frac{(\delta_{12}^{Q})^2m_0^4}{T^3}\left(\frac{T}{\phi}\right)^2.
\label{eqn:mixSfermionYukawabasis}
\end{equation}
Here, $\delta^{Q}_{12}$ denotes the squark mixing parameter between the $1^{\rm st}$ and $2^{\rm nd}$ generations. 

In the scalar mass basis, one may describe flavor violation by a flavor-changing Yukawa interaction at the vertex. In this sense, even a chiral-symmetry-breaking diagram can induce mixing between generations, since the mixing converts a flavor-diagonal interaction into an effectively flavor-violating process.  We display a process with this off-diagonal flavor-violating vertex in  Fig.~\ref{fig:rates1}~(3b). The corresponding rate is
\begin{equation}
    \Gamma_{\rm mix\text{-}scalar,EFT} = \Gamma_{\rm Yuk}\times (\delta^{Q}_{12})^2,
\label{eqn:mixSfermionScalarbasis}
\end{equation}
where $\Gamma_{\rm Yuk}$ is given by Eq.~\eqref{eqn:Yukawarate}. The flavor-violating rate is determined by the minimum of  Eqs.~(\ref{eqn:mixSfermionYukawabasis}) and (\ref{eqn:mixSfermionScalarbasis}),
\begin{equation}
    \Gamma_{\rm mix,EFT} = \min\left[
\Gamma_{\rm mix\text{-}Yukawa,EFT}, \Gamma_{\rm mix\text{-}scalar,EFT}\right].
\label{eqn:mixSfermion}
\end{equation}
%%%
The lepton mixing rates, which we assume to be large enough, are obtained by replacing $Q$ with $L$ in the expressions above.

The generation-dependent symmetry in the quark sector can also be broken by processes involving CKM mixing. Because color is broken, it is subtle to analyze the mixing.  We note that $\phi$ gives large masses $\sim y_1 \phi$ via the up-type Yukawa couplings, so it is convenient to first diagonalize the up-type Yukawa couplings for the $R$- and $B$-colored doublets and integrate out the heavy state with a mass $\sim y_1 \phi$. In this basis, the down-type Yukawa couplings containing $R$- and $B$-colored quarks violate flavor symmetry. In particular, $\bar{d}_2^{R,B}$ and $H_d$ interact with both second- and first-generation quark doublets $Q_{1,2}^{R,B}$ with couplings  $y_s \theta_{12}^{\rm CKM}$ and $y_s$, leading to a rate
\begin{equation}
    \Gamma_{\rm mix,CKM,down} = \frac{1}{8\pi}\frac{g_2^2y_s^2 \left(\theta_{12}^{\rm CKM}\right)^2T^2}{m_2+T} \left(\frac{T}{\phi}\right)^2 e^{-m_2/T}.
    \label{eqn:mixCKMdown}
\end{equation}
Mixing induced by the coupling of $\bar{d}_3$ to $Q_{1,2}$ is subdominant since $y_b \theta_{13}^{\rm CKM} < y_s \theta_{12}^{\rm CKM}$.

%%%%%%%
Another source of CKM mixing arises from the interactions of the $G$-colored quarks.  The mixing induced from these interactions is again found by considering two choices of basis, with the effective rate  determined by whichever basis yields the minimum rate. In the basis where the up-type Yukawa coupling is diagonal for $G$-colored quarks but flavor violation remains in the down sector, the down-sector Yukawa coupling between the $G$-colored $Q$, the Affleck-Dine field, and $H_d$ leads to the mixing rate
%%%%%%%
\begin{equation}
    \Gamma_{\rm mix,CKM,AD} = \frac{1}{8\pi}\frac{g_2^2y_s^2 \left(\theta_{12}^{\rm CKM}\right)^2T^2}{m_2+T} e^{-m_2/T}.  
\label{eqn:mixCKMAD}
\end{equation}
Alternately, we can consider the basis that diagonalizes the down-sector Yukawa coupling containing $G$-colored quarks. Then, the difference in the rotations on  the $(R,B)$-quarks used to diagonalize the up-sector and this $G$ rotation results in flavor-violating interactions for gluons. The resulting mixing rate is:
\begin{equation}
    \Gamma_{\rm mix,CKM,gluon}= \Gamma_{\rm color}\times \left(\theta_{13}^{\rm CKM}\right)^2.
\label{eqn:mixCKMgluon}
\end{equation}
Note the rate is suppressed by $\theta_{13}^{\rm CKM}$.  This is because the symmetry violation arises from the Yukawa coupling of $Q_3$.  Mixing with the first- and second-generations is suppressed by $\theta_{13}^{\rm CKM}$ and $\theta_{23}^{\rm CKM}$, respectively, and the smaller of the two determines the effective (1--2) mixing rate.%
\footnote{
Here $Q_3^{R,G}$ couples to $Q_{1}^R$ and $Q_2^R$ with strength proportional to $\theta_{13}^{\rm CKM}$ and $\theta_{23}^{\rm CKM}$, respectively.  It might appear possible to remove a coupling (and hence flavor violation) by doing a $Q_{1}^{R}$- $Q_{2}^{R}$ rotation.   However, this would re-introduce flavor violation between, e.g., $Q_{2}^{G}$ and $Q_{1}^{R}$ at an even larger rate $\propto \theta_{13}^{\rm CKM}/\theta_{23}^{\rm CKM}$.  To minimize flavor-violation, we should not do such a rotation; the irreducible size of the flavor violation from gluon exchange is indeed $\propto \theta_{13}^{\rm CKM}$.}
The total quark flavor-violation rate via CKM mixing is
\begin{eqnarray}
\label{eq:totalMix}
    \Gamma_{\rm mix,CKM} = \max(\Gamma_{\rm mix,CKM,down}, \min(\Gamma_{\rm mix,CKM,AD}, \Gamma_{\rm mix,CKM,gluon})).
\end{eqnarray}

The total quark flavor-violation rate is the maximum of the CKM-induced mixing and mixing induced by the squark sector: 
\begin{equation}
    \Gamma_{\rm mix} = \max( \Gamma_{\rm mix,EFT},\Gamma_{\rm mix,CKM}).
\end{equation}
When this effective mixing rate is faster than the Hubble expansion rate, it leads to the following transport equation,
\begin{equation}
\label{eq:mixingCharge}
[Q_2^R] =[Q_1^R],\; [Q_2^G]=[Q_{1}^G], \;[Q_{1}^B]=[\xi].
\end{equation}

\item{
Finally, we consider \emph{PQ-symmetry breaking} processes. These include processes with Higgs fields as either external or intermediate states.  If the up-type Higgs field is external, the large mass it receives from the $\phi$-field value causes the process to be strongly Boltzmann-suppressed.  Even if the Higgs fields are present only as internal states, one might expect one of the external states in the thermalization process to be heavy, because the fields participating in the Yukawa interaction with the Higgs fields and $\phi$ receive large Dirac masses.  We first discuss these Boltzmann-suppressed interactions, and then discuss PQ-breaking processes with exclusively light fields.  

\begin{figure}[!t]
\centering

\tikzset{
  wino/.style={
    /tikzfeynman/fermion,
    postaction={draw, decorate,
      decoration={snake, amplitude=1.2pt, segment length=6pt}
    }
  },
  antiwino/.style={
    /tikzfeynman/anti fermion,
    postaction={draw, decorate,
      decoration={snake, amplitude=1.2pt, segment length=6pt}
    }
  }
}

\begin{minipage}{0.48\textwidth}
\centering
\resizebox{0.8\linewidth}{!}{
\begin{tikzpicture}
\begin{feynman}

\vertex (a-phi) at (-2,  1) {$\phi$};
\vertex (a-q)   at (-2, -1) {$Q$};

\vertex (a-v1) at (0,  0.8);
\vertex (a-v2) at (0, -0.8);

\vertex (a-mu) at (1.3, 0.8);

\vertex (a-hd) at (2.6,  1) {$\widetilde{H}_d$};
\vertex (a-w)  at (2.6, -1) {$W$};

\diagram*{
  (a-phi) -- [charged scalar] (a-v1),
  (a-q)   -- [fermion] (a-v2),
  (a-v2)  -- [fermion, edge label'=$Q$] (a-v1),
  (a-v1)  -- [anti fermion, edge label=$\widetilde{H}_u$] (a-mu),
  (a-mu)  -- [fermion] (a-hd),
  (a-v2)  -- [boson] (a-w),
};

\node at (a-mu) {$\times$};
\node at (1.4,1.25) {$\mu^\ast$};

\end{feynman}
\end{tikzpicture}
}

\vspace{0.2cm}
\textbf{(a)}
\end{minipage}
\hfill
\begin{minipage}{0.48\textwidth}
\centering
\resizebox{0.8\linewidth}{!}{%
\begin{tikzpicture}
\begin{feynman}
\vertex (a-phi) at (-2.0,  1.0)
  {$\phi$};
\vertex (a-hin) at (-2.0, -1.0)
  {$H_d$};
\vertex [dot] (a-v1) at (-0.7, 0);
\vertex [dot] (a-v2) at ( 1.0, 0);

\vertex (a-b) at (2.6,  1.0)
  {${(d_3^{c})^R}$};
\vertex (a-hout) at (2.6, -1.0)
  {$\widetilde H_d$};
\diagram*{
  (a-phi) -- [charged scalar] (a-v1),
  (a-hin) -- [anti charged scalar] (a-v1),
  (a-v1) -- [
    anti charged scalar,
    edge label=$\widetilde Q_3^{\,*}$
  ] (a-v2),
  (a-v2) -- [fermion] (a-b),
  (a-v2) -- [fermion] (a-hout),
};
\node at (-0.7,-0.48) {$y_t\mu^\ast$};
\node at ( 1.0,-0.48) {$y_b^\ast$};

\end{feynman}
\end{tikzpicture}
}

\vspace{0.2cm}
\textbf{(b)}
\end{minipage}

\vspace{0.8cm}

\begin{minipage}{0.48\textwidth}
\centering
\resizebox{0.95\linewidth}{!}{
\begin{tikzpicture}
\begin{feynman}

\vertex (b-phi1) at (-2,  1) {$\phi$};
\vertex (b-q1)   at (-2, -1) {$Q_2^R$};

\vertex (b-v1) at (0,0);
\vertex (b-x)  at (1.5,0);
\vertex (b-v2) at (3,0);

\vertex (b-phi2) at (5,  1) {$\phi$};
\vertex (b-q2)   at (5, -1) {$Q_3^G$};

\diagram*{
  (b-phi1) -- [charged scalar] (b-v1),
  (b-q1)   -- [charged scalar] (b-v1),
  (b-v1)   -- [anti charged scalar, edge label=$H_u$] (b-x),
  (b-x)    -- [charged scalar, edge label=$H_d$] (b-v2),
  (b-v2)   -- [anti charged scalar] (b-phi2),
  (b-v2)   -- [anti charged scalar] (b-q2),
};

\node at (b-x) {$\times$};
\node at (1.5,0.45) {$B \mu^\ast$};

\node at (0.2,-0.45) {$y_1 A_{23}$};
\node at (2.8,-0.35) {$y_b A$};

\end{feynman}
\end{tikzpicture}
}

\vspace{0.2cm}
\textbf{(c)}
\end{minipage}
\hfill
\begin{minipage}{0.48\textwidth}
\centering
\resizebox{0.95\linewidth}{!}{
\begin{tikzpicture}
\begin{feynman}

\vertex (c-phi1) at (-2,  1) {$\phi$};
\vertex (c-q1)   at (-2, -1) {$Q_2^R$};

\vertex (c-v1) at (0,0);
\vertex (c-x)  at (1.5,0);
\vertex (c-v2) at (3,0);

\vertex (c-wino)  at (5,  1) {$\widetilde{W}$};
\vertex (c-hdino) at (5, -1) {$\widetilde{H}_d$};

\diagram*{
  (c-phi1) -- [charged scalar] (c-v1),
  (c-q1)   -- [charged scalar] (c-v1),
  (c-v1)   -- [anti charged scalar, edge label=$H_u$] (c-x),
  (c-x)    -- [charged scalar, edge label=$H_d$] (c-v2),
  (c-v2)   -- [wino] (c-wino),
  (c-v2)   -- [fermion] (c-hdino),
};

\node at (c-x) {$\times$};
\node at (1.5,0.45) {$B\mu^\ast$};

\node at (0.5,-0.45) {$y_1 A_{23}$};

\end{feynman}
\end{tikzpicture}
}

\vspace{0.2cm}
\textbf{(d)}
\end{minipage}

\caption{Processes that contribute to washout via PQ-breaking.  (a)  PQ-breaking occurs via a Boltzmann-suppressed process with a Higgs field in an external state, see Eq.~(\ref{eq:PQHeavy}); (b) the tree-level PQ-violating process without Boltzmann suppression given in Eq.~\eqref{eq:PQtree}; (c) and (d) rely on flavor off-diagonal trilinear scalar terms, see Eqs.~(\ref{eqn:FVAtermRate1}) and ~(\ref{eqn:FVAtermRate2}).  These $A$-terms connect the flat direction $\phi$ to a $Q$ field from the third/second generation. We assume the off-diagonal $A$-term is suppressed by a CKM factor $\theta_{23}^{\rm CKM}$ expected to be of order $V_{ts}$. }
\label{fig:ratePQ}

\end{figure}
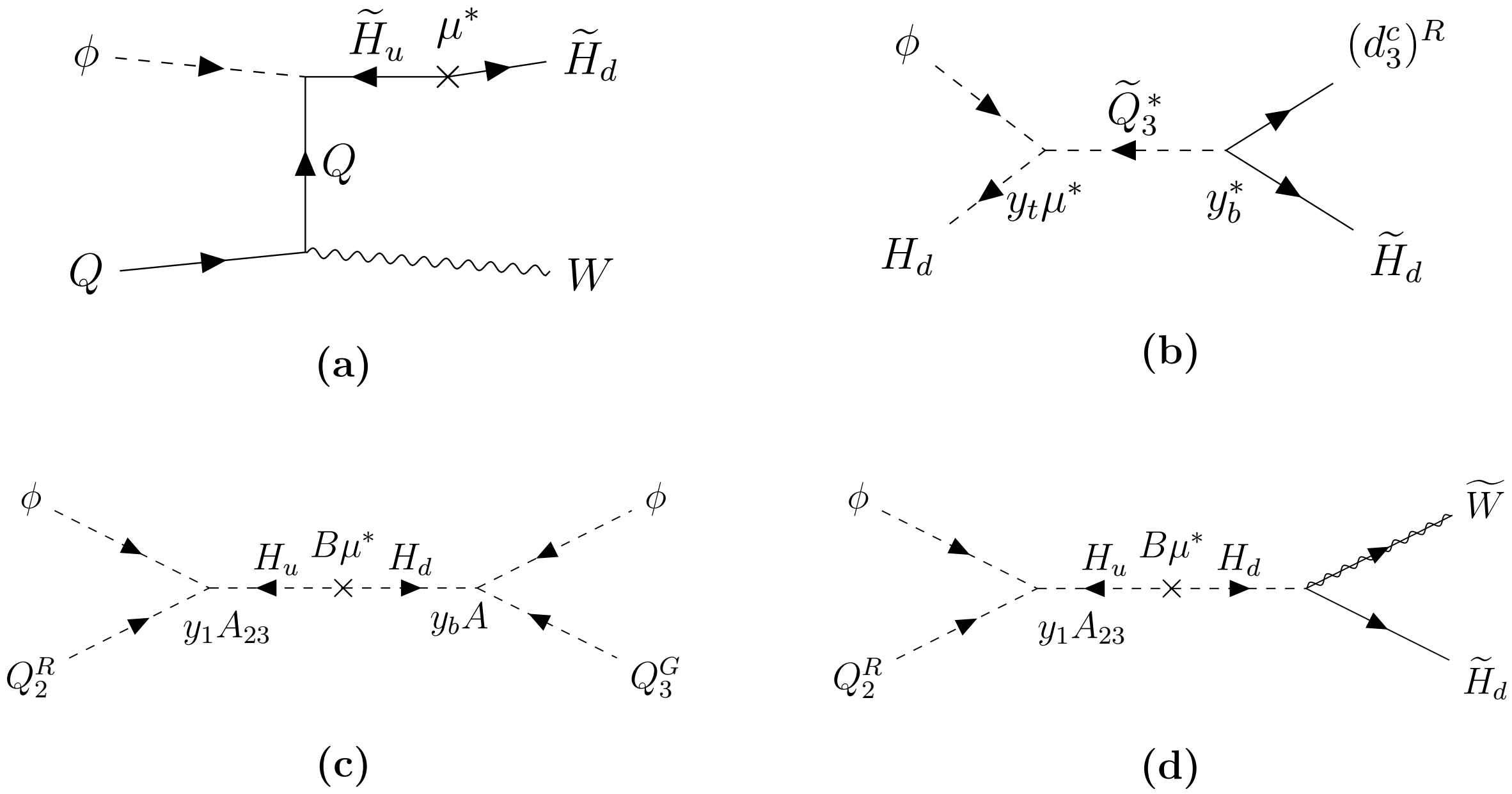

One Boltzmann-suppressed possibility results from taking the down-type squark component of the flat direction $\phi$ and studying the scattering 
$\phi + Q_3^{R} \rightarrow \tilde H_{d} +W$,
see Fig.~\ref{fig:ratePQ}~(a). This leads to the rate
\begin{equation}
\label{eq:PQHeavy}
    \Gamma_{\rm \cancel{\rm PQ}, Heavy} = \frac{1}{8\pi}\left(\frac{y_2g_2\mu^*}{m_1^2}\right)^2\sqrt{\frac{T}{m_1}}(m_1T)^{3/2}e^{-m_1/T}. 
\end{equation}
Because this process involves a heavy field ($Q_3^R$) that is not present in the EFT, it might not be immediately obvious how to map the PQ-breaking from this process onto a condition involving the charges of fields in the EFT.  The solution is to consider a potential decay of the heavy state into the bath degrees of freedom that reside in the EFT. (If this decay were to involve PQ-breaking, net PQ-breaking could be absent, but such decay modes are kinematically forbidden.) For example, we can consider the interaction of $Q_{3}^{R} $ via an off-shell $R\bar{G}$ gluon.  The resulting condition from the combined PQ-breaking scattering and $Q_{3}^{R}$ decay is
\begin{equation}
\label{eq:chargesOffShell}
[\phi]-[H_{d}] = -[Q_{3}^G] - [Q_{1}^R] + [Q_{1}^G]. 
\end{equation}

Combining Eqs.~(\ref{eq:LeptonmixingCharge}),
(\ref{eq:WSCharges}),
(\ref{eq:colorCharge1}),
(\ref{eq:ColorCharge2}),
(\ref{eqn:DownYukawaCharges}),
(\ref{eq:mixingCharge}), and (\ref{eq:chargesOffShell}) results in a vanishing $[\phi]$.  Thus, washout occurs when all these processes are effective.

Next, we consider a PQ-violating process involving only light fields (with mass $\leq m_{2}$) in the external state that arises from integrating out heavy (mass = $m_{1}$) states. This process avoids the strong $e^{-{m_1/T}}$ Boltzmann suppression, but it has a substantial power suppression by the heavy mass scale, $m_1$. The corresponding diagram is shown in Fig.~\ref{fig:ratePQ}(b), where the trilinear scalar interaction is proportional to the $\mu$-term. The effective K\"ahler potential operator is given by
\begin{equation}
    K \ni \frac{y_1 y_b^*}{m_1^4} U^c (D^c)^\dagger H_d^\dagger (D^\dagger)^2 H_d^{\dagger},
\end{equation}
with $D^{\dag}$ the supercovariant derivative. The rate of this PQ-violating process is
\begin{equation}
    \Gamma_{\cancel{\rm PQ},\rm tree} = \frac{1}{8\pi}\left(\frac{y_1y_b^*\mu^*}{m_1^4}\right)^2T^7.
\label{eq:PQtree}
\end{equation}
The resulting equilibrium condition is 
\begin{equation}
    [\phi]-[H_{d}] = [H_d]+[D_3^R]. 
\end{equation}
Since effective chiral symmetry breaking already requires the second-generation down-type Yukawa interaction to be in equilibrium, we can assume that the third-generation Yukawa interaction is also in equilibrium. This leads to the equilibrium condition
\begin{equation}
    [H_d]+[D_3^R] + [\xi] = 0.
    \label{eq:thirdgenYuk}
\end{equation}
Using Eqs.~\eqref{eq:colorCharge1} (color) and \eqref{eq:thirdgenYuk}, the equilibrium equation for the PQ-breaking rate given above, Eq.~\eqref{eq:PQtree}, is equivalent to the equilibrium equation for the rate in Eq.~\eqref{eq:PQHeavy} which leads to vanishing $[\phi]$.

A second way to avoid Boltzmann suppression of the rate is to consider a loop-induced process that includes the exchange of a (heavy) gluon.  The color-reconnection provided by the loop allows for all light fields in the final state (since only one color of $Q$ has a mass of size $m_{1}$). The relevant effective interaction appearing at one loop after integrating out the heavy Higgs fields is 
\begin{equation}
{\mathcal L} \supset \frac{\alpha_s}{4 \pi} \frac{\mu^{\ast} y_u y_d}{(g_{3} \phi)^2 m_1^2} \Box Q_{\ell} Q_{\ell} \tilde{U^c} \tilde{D^{c}},
\label{PQ-loop}
\end{equation}
where we have added  $\ell$ subscripts to emphasize that all these fields can be light and thus present in the EFT. The washout rate for this process is 
\begin{equation}
\label{eq:PQLoop}
    \Gamma_{\rm loop}=\frac{1}{8\pi}\left(\frac{g_3^2}{16\pi^2}\frac{y_1y_2\mu^*}{m_g^2 m_1^2}\frac{y_c}{y_1}\frac{y_\mu}{y_2}\right)^2 \phi^2 T^5,
\end{equation}
where $m_g = g_3\phi/2$. Note the above rate is suppressed by the sixth power of $\phi$. This substantial suppression, when combined with the loop suppression,  typically makes it subdominant to Boltzmann-suppressed processes in the regime of interest. 

What other PQ-breaking processes might avoid Boltzmann suppression? The addition of supersymmetry breaking to a PQ-breaking process typically leads to rates with Boltzmann suppression, with further suppression by additional powers of $m_{\phi}/T$.   However, there is an important case where supersymmetry breaking can lead to a non-Boltzmann-suppressed process. Consider the flavor off-diagonal $A$-term: 
\begin{equation}
    \mathcal L \ni A \theta_{23}^{\rm CKM} \tilde{u}^{c}_3 \tilde{q}_{2} h_{u},
\end{equation}
where we have included a $\theta_{23}^{\rm CKM}$ suppression expected to be of order $V_{ts} \sim 0.04$.
This term leads to the scattering  $\tilde{u}^c_3(\phi) +  \tilde{q}_2^R \rightarrow \tilde{d}^c_2(\phi) + \tilde{Q}_3^G$, where a $B\mu$ insertion appears on the internal Higgs propagator, see Fig.~\ref{fig:ratePQ}(c). The initial state $\tilde{q_2}$ can be light because of the off-diagonal nature of the $A$-term.  
For $T<m_2$, the corresponding rate is
\begin{equation}
\label{eqn:FVAtermRate1}
    \Gamma_{\cancel{\mathrm{PQ}},A\text{-term},1} = \frac{1}{8\pi}\frac{y_1^2 y_b^2 (B\mu)^2A^4\left(\theta_{23}^{\rm CKM}\right)^2}{m_1^4m_2^4}\frac{\phi^2}{T^2}T. 
\end{equation}
This results in the relationship between the charges
\begin{equation}
    \label{eq:FVAtermcharge1}
    [\phi] + [Q_2^R] =-[\phi] -[Q_3^G].
\end{equation}
When $m_2 <T$, we consider the scattering of $U^c_3$ with $Q_2$ into $H_d$ and $W$,  see Fig.~\ref{fig:ratePQ}(d), which leads to the rate given by
\begin{equation}
\label{eqn:FVAtermRate2}
    \Gamma_{\cancel{\mathrm{PQ}},A\text{-term},2} = \frac{1}{8\pi}\frac{g_2^2y_1^2(B\mu)^2A^2\left(\theta_{23}^{\rm CKM}\right)^2}{m_1^4}\frac{1}{T}.
\end{equation}
This process would result in the following relationship between the charges
\begin{equation}
  \label{eq:FVAtermcharge2}
[\phi] + [Q_2^R] =[H_{d}] .
\end{equation}
To see the equivalence of Eqs.~(\ref{eq:FVAtermcharge1}) and (\ref{eq:FVAtermcharge2}), one also needs to equate $[H_{d}] = -[\phi] - [Q_3^G]$. The process equating these fields is very rapid for $m_2<T$. The PQ-breaking rate that involves the $A$-term is given as
\begin{equation}
\Gamma_{\cancel{\rm PQ},\,A\text{-term}}
=
\begin{cases}
\Gamma_{\cancel{\rm PQ},\,A\text{-term},1}, & m_2 > T, \\[4pt]
\Gamma_{\cancel{\rm PQ},\,A\text{-term},2}, & m_2 < T.
\end{cases}
\label{eqn:FVAterm}
\end{equation}

For the cases that involve the $A$-term that connects fields of the 2$^{\rm nd}$ and 3$^{\rm rd}$ generations, the relationships in Eqs.~(\ref{eq:FVAtermcharge1}) and (\ref{eq:FVAtermcharge2}) are not immediately equivalent to Eq.~(\ref{eq:chargesOffShell}).
To show the equivalence of Eq.~(\ref{eq:FVAtermcharge2}), one must also equate $[\phi] + [Q_{2}^G] + [H_{d}]=0$ and $[Q_2^R] =[Q_1^R],\; [Q_2^G]=[Q_{1}^G]$ which can be obtained from Eqs.~(\ref{eqn:DownYukawaCharges}) and (\ref{eq:mixingCharge}). If the processes equating these fields are more rapid than the others considered, the flavor-violating $A$-term can provide the PQ-breaking necessary for washout. The effective PQ-breaking rate is the maximum of the rates in Eqs.~(\ref{eq:PQHeavy}), (\ref{eq:PQLoop}), and \eqref{eqn:FVAterm}.
}
}
}
\end{enumerate}

As mentioned above, solving the relations among the chemical potentials, i.e., Eqs.~(\ref{eq:LeptonmixingCharge}), (\ref{eq:WSCharges}), (\ref{eq:colorCharge1}),
(\ref{eq:ColorCharge2}),
(\ref{eqn:DownYukawaCharges}), (\ref{eq:mixingCharge}) and (\ref{eq:chargesOffShell}), yields  $[\phi]=0$. This signals  washout of the charge when all these processes are active.

As an aside, we note that these relations do not involve the fields in Eq.~\eqref{eqn:LightFields2}.  This can be understood as follows. 
The charges of these fields are communicated to those of the fields in Eq.~\eqref{eqn:LightFields1} only via Yukawa interactions, but these Yukawa interactions do not violate the symmetry under which the flat direction is charged. Technically, for each field in Eq.~\eqref{eqn:LightFields2}, if the corresponding Yukawa interaction is ineffective, the chemical potential of the field is zero. If, on the other hand,  the Yukawa interaction is effective, there is an additional detailed balance equation, but that equation determines the chemical potential of the new field, and it does not affect whether $[\phi]=0$.
The equation can, however, change the chemical potentials of the fields before the completion of washout.  So, while it does not impact whether washout occurs, it  can affect the efficiency of $B-L$ production, which depends on the precise value of the chemical potential for particular fields, see Sec.~\ref{sec:Baryons}.

Armed with expressions for the rates for color-exchange, chiral-symmetry violation, generation-dependent mixing, and PQ-breaking, we are ready to discuss the charge washout. We will see the identity of the bottleneck process changes over the course of the washout.

\begin{figure}[t!]
    \includegraphics[width=1\textwidth]{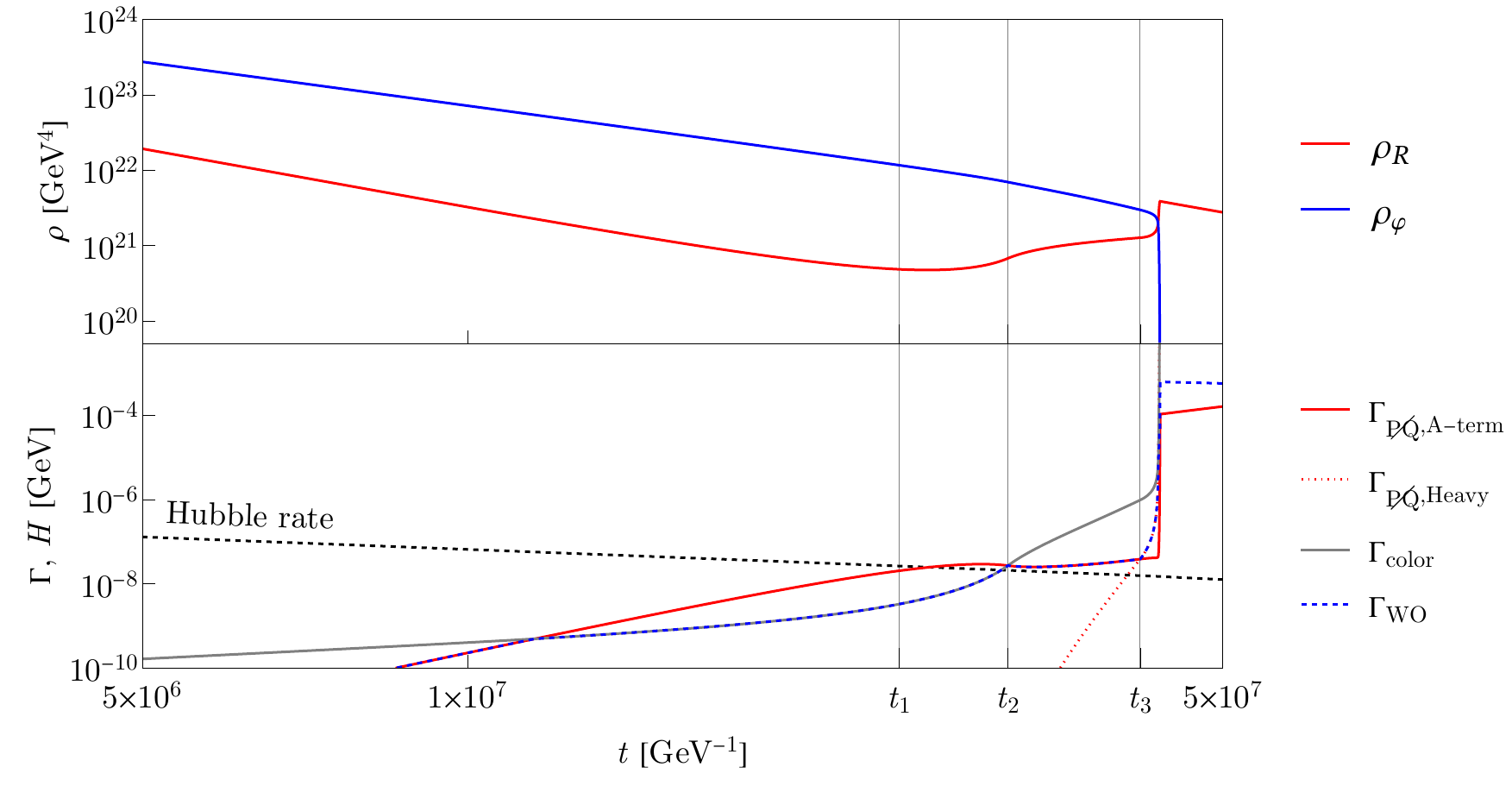}
    \includegraphics[width=1\textwidth]{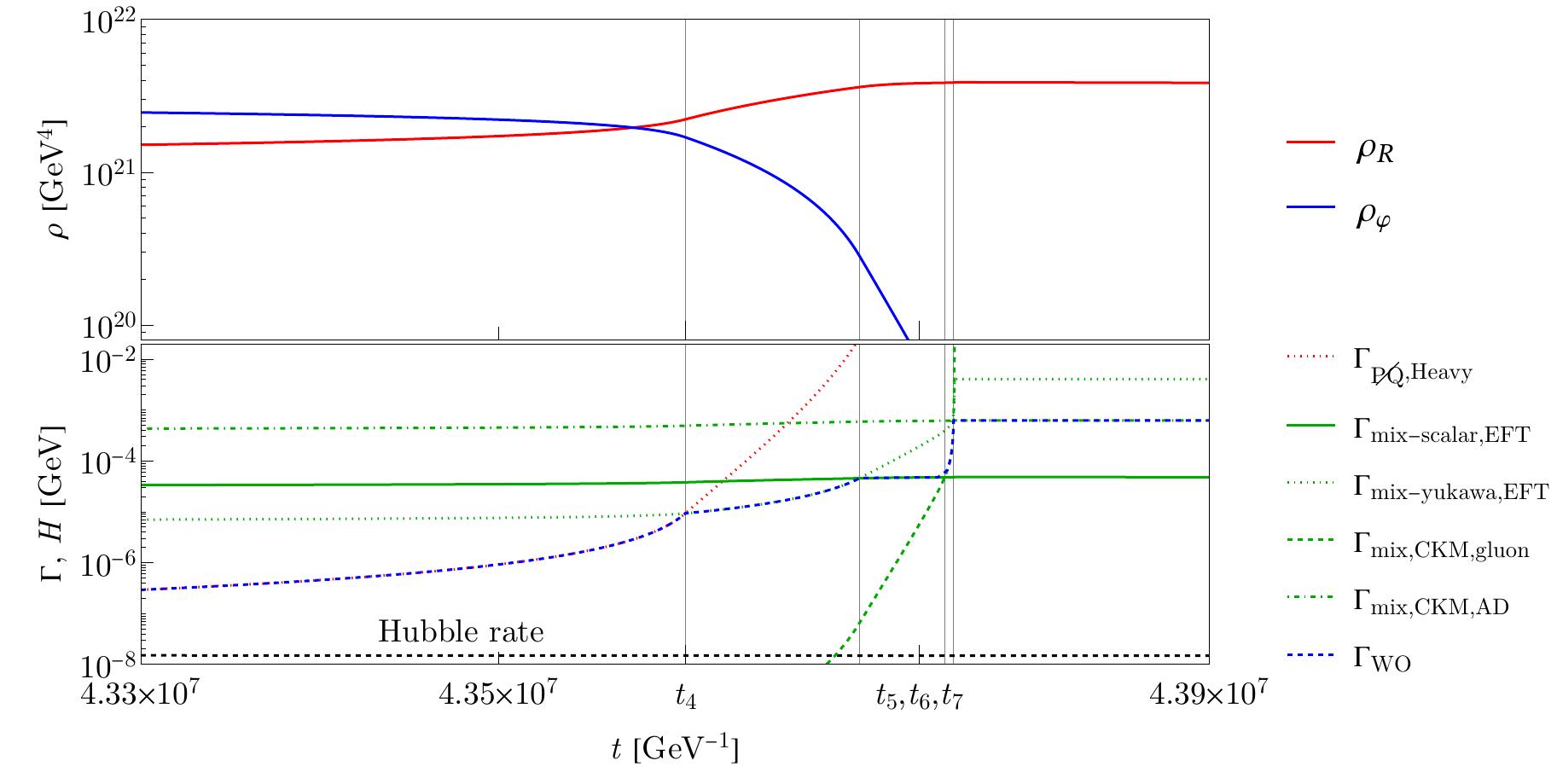}
    \caption{
    Energy densities (upper half of each panel) and washout rates (lower half of each panel) as functions of physical time for $m_{\phi}=10^{4.3}$ GeV and $\delta_{12}^Q=10^{-1.2}$. The upper panel displays a larger time range and omits mixing rates that are difficult to distinguish at this scale. Vertical lines mark times of interest: $t_1$ is the beginning of the washout, $\rho_{\phi}\Gamma_{\rm WO}=3H\rho_R$ with $\rho_R$ the radiation energy density; other $t_{i}$ mark transitions between bottleneck processes, $\Gamma_{\rm color} \xrightarrow{\,t_2\,} \Gamma_{\cancel{\mathrm{PQ}},A\text{-term}}\xrightarrow{\,t_3\,}\Gamma_{\rm \cancel{\rm PQ},Heavy}$. The lower panel zooms in on the final washout stage, showing only rates that are relevant within the time window. The bottleneck process shifts as $\Gamma_{\rm \cancel{\rm PQ},Heavy} \xrightarrow{\,t_4\,} \Gamma_{\rm mix\text{-}Yukawa,EFT}\xrightarrow{\,t_5\,}\Gamma_{\rm mix\text{-}scalar,EFT}\xrightarrow{\,t_6\,}\Gamma_{\rm mix,CKM,gluon}\xrightarrow{\,t_7\,}\Gamma_{\rm mix,CKM,AD}$.
    \vspace{1cm}
    }
      \label{fig:washoutRates}
\end{figure}

In the lower half of the top panel in Fig.~\ref{fig:washoutRates}, we show the washout rates as a function of time for $m_{\phi} = 10^{4.3}$ GeV and squark mixing parameter $\delta_{12}^Q = 10^{-1.2}$. We take the Higgsino mass parameter $\mu$ as well as all supersymmetry-breaking terms that appear in washout rates ($B$, $A$, and $m_0$) to be equal to $m_{\phi}$.  
The PQ-breaking rates are shown as red curves.  At early times, the dominant source of PQ-breaking is proportional to the $A$-term (solid red curve), while at late times, the Boltzmann-suppressed rate of Eq.~(\ref{eq:PQHeavy}) (dotted-red) dominates PQ-breaking.
  The effective washout rate at a given time is the minimum of the PQ-breaking, color exchange, and mixing rates.  This envelope is shown as a dashed blue line. The mixing rates are not shown in the upper panel, since they become the bottleneck only during a very brief final stage ($t \gtrsim t_4$); this stage is shown in the lower panel. In the top half of the upper panel,
 the evolution of the energy densities of radiation $\rho_R$ (solid red) and the flat direction $\rho_{\phi}$ (solid blue) are shown for these same parameters.
 At a time $t_1=2.52\times 10^7 \;{\rm GeV}^{-1}$ when $\rho_{\phi} \Gamma_{\rm WO} = 3 H \rho_{R}$, washout begins, and a departure of $\rho_{R}$ from its purely redshifting solution is visible. 
As the energy density is converted to radiation, the cosmic perturbations are imprinted on the bath.  We will discuss the details of these perturbations in  Sec.~\ref{sec:perturbations}. 

At $t_1$, the bottleneck process is determined by $\Gamma_{\rm color}$, Eq.~(\ref{eqn:colorRate}). Later in the washout, the bottleneck switches from $\Gamma_{\rm color}$, Eq.~(\ref{eqn:colorRate}), to $\Gamma_{\cancel{\mathrm{PQ}},A\text{-term}}$, Eq.~(\ref{eqn:FVAterm}), at $t_2$ and then to $\Gamma_{\rm \cancel{\rm PQ},Heavy}$, Eq.~(\ref{eq:PQHeavy}), at $t_3$. In the lower panel, we have zoomed in to display dynamics relevant for the end of the washout process. Rates for the violation of generation-dependent symmetries 
are shown in green as labeled.  The washout bottleneck switches from $\Gamma_{\rm \cancel{\rm PQ},Heavy}$, Eq.~(\ref{eq:PQHeavy}), to $\Gamma_{\rm mix\text{-}Yukawa,EFT}$, Eq.~(\ref{eqn:mixSfermionYukawabasis}), at $t_4$, and then to $\Gamma_{\rm mix\text{-}scalar,EFT}$, Eq.~(\ref{eqn:mixSfermionScalarbasis}), at $t_5$, and then to $\Gamma_{\rm mix,CKM,gluon}$, Eq.~(\ref{eqn:mixCKMgluon}) at $t_6$, and then to $\Gamma_{\rm mix,CKM,AD}$, Eq.~(\ref{eqn:mixCKMAD}), at $t_7$. As we will see, the size of the baryon isocurvature perturbation is sensitive to which process acts as a bottleneck during the dominant baryon number production. We discuss this in the context of different mechanisms for the generation of the baryon asymmetry in Sec.~\ref{sec:Baryons}.

\subsection{Avoiding a chiral plasma instability}
\label{sec:CPI}
Before moving to a detailed discussion of the perturbations, we discuss a potential subtlety. The angular velocity of the Affleck-Dine field along with the SM transport equations describing the Yukawa and sphaleron interactions can induce a chiral chemical potential, which in principle can generate a CPI.  This instability could transfer fermion asymmetries to helical hypercharge magnetic fields~\cite{Joyce:1997uy}. If effective, this could lead to the generation of a baryon asymmetry  via  decaying helical magnetic fields~\cite{Giovannini:1997eg,Giovannini:1997gp,Fujita:2016igl,Kamada:2016eeb,Kamada:2016cnb,Co:2022kul}. This would be undesirable in the present context: it could overproduce the baryon asymmetry.%
\footnote{
Once the CPI becomes effective, the helical magnetic field grows exponentially in time.  While it might be possible to tune the parameters of the theory so the washout completes precisely when the right amount of helical magnetic field is produced, we do not pursue this possibility further. Note that because of the exponential sensitivity, baryon isocurvature can be enhanced in comparison with $\delta (n_\phi/s)/(n_\phi/s)$; see Sec.~\ref{sec:baryoniso} for a discussion of a similar situation.} 
In this section, we discuss how this danger is avoided.

The effective transfer of a charge to magnetic fields requires at least the existence of a $U(1)$ gauge field whose mass is below $\alpha \dot\theta/\pi$. When and whether such a gauge field exists depends on the identity of the flat direction and the evolution of $\phi$. For $\phi \sim QQQL$, a linear combination of $U(1)_Y$ and one of the generators of $SU(3)_C$ is unbroken even in the presence of a large $\phi$ expectation value. This motivates the choice of the $\phi \sim U^{c}U^{c}D^{c}E^{c}$ direction to which we have specialized.  In this case, all $U(1)$ fields are massive for large $\phi$.  The question remains as to what will happen once washout begins, the charge decreases, the condensate of $\phi$ disappears for $\phi \lesssim T$~\cite{Co:2019wyp}, and a $U(1)$ gauge field becomes massless. This is the epoch where we must analyze whether there is a CPI and whether it poses a danger.  
 
To evaluate whether the CPI is effective, following Ref.~\cite{Co:2022kul}, we quantify the rate for the production of helical magnetic fields. The angular $\phi$ motion can induce a chemical potential associated with the helical hypermagnetic field,
\begin{equation}
\label{eq:mu5}
    \mu_{Y,5} = \sum_i  g_i Y_i^2 \mu_i \equiv c_5 \dot{\theta}.
\end{equation}
Here we treat all fields as left-handed. $g_i$ denotes the multiplicity and $Y_i$  the hypercharge of MSSM particle $i$. The coefficient $c_5$ parameterizes the relation between the angular velocity $\dot{\theta}$ and the induced chemical potential $\mu_{Y,5}$; we will discuss its computation below. Helical magnetic fields source a baryon asymmetry via
\begin{equation}
    \partial_{\mu} j^{\mu}_B \propto F_{\mu \nu}\tilde{F}^{\mu \nu},
\end{equation}
with $F^{\mu \nu}$ the field strength for the $U(1)_Y$.   
As the EW sphalerons (which generically wash out $B+L$) become inefficient, this source can leave behind a baryon asymmetry.  This is baryogenesis from decaying helical magnetic fields \cite{Kamada:2016eeb,Co:2022kul}.%%
\footnote{
The efficiency of baryon production from helical hypercharge magnetic fields is under debate.
We use the efficiency estimated in~\cite{Kamada:2016cnb,Jimenez:2017cdr}, and find the baryon asymmetry overproduced if the CPI becomes effective. Refs.~\cite{Hamada:2025cwu,Hamada:2025ooy} pointed out that the helicity density may be (partially) erased by unwinding via the Higgs field. This would suppress the efficiency. While this effect has not yet been quantified, including it would make the current setup safer.  
}
The production rate of the helical magnetic field is 
\begin{equation}
\label{eq:CPIRate}
    \Gamma_{\rm CPI} \simeq 10^{-3}\alpha_Y^2\frac{c_5^2\dot\theta^2}{T},
\end{equation}
where $\alpha_Y \simeq 0.01$ is the hypercharge fine structure constant~\cite{Co:2022kul}. 
We must determine whether this rate is effective and could provide a dangerous contribution to the baryon asymmetry.

First, as noted above, the CPI rate can become efficient when there is a massless $U(1)$, i.e., when $\phi < T$. In the scenario we consider, this is satisfied only after the washout has begun; washout acts to decrease $\phi$ and increase $T$. Therefore, to check whether the growth of the CPI is efficient, we should compare the growth rate of the CPI to the inverse of the timescale at the time when $\phi < T$, i.e., $\Gamma_{\rm WO}$. 
The relevant condition for avoiding too-large helical magnetic fields is (see above Eq.~(3.3) in Ref.~\cite{Co:2022kul}):
\begin{equation}
\label{eq:CPICondition}
\Gamma_{\rm CPI} < 10 \, \Gamma_{\rm WO}.
\end{equation}
Because this condition will be imposed at times when the $U(1)$ field is massless, 
the relevant washout rate is the one where $\phi$ is suppressed, and all fields are present in the bath.  So, the analysis of Sec.~\ref{WO:EFT} does not apply.  In this regime, the limiting washout process is due to quark mixing.  The mixing will be dominated either by CKM-induced mixing or squark mixing, depending on the value of the squark mixing parameter $\delta_{12}^Q$.  In the relevant $\phi < T$ regime,  the effective rate is then given by 
\begin{equation}
\label{eq:lateWO}
\Gamma_{\rm WO}^{\rm late}=\frac{g_2^2y_{s}^2 T \, \max(
(\delta_{12}^Q)^2,(\theta_{12}^{\rm CKM})^2)
}{8 \pi}.
\end{equation}
To determine whether Eq.~(\ref{eq:CPICondition}) holds, it remains to determine the CPI rate, Eq.~(\ref{eq:CPIRate}). This requires the calculation of the $c_5$ coefficient. In principle, this entails solving the Boltzmann equations for all relevant particle species and extracting the corresponding chemical potentials $\mu_i$ to use in Eq.~(\ref{eq:mu5}). A complete analysis would track the interactions among the MSSM particles including the detailed interaction strengths. We adopt a simplified treatment in which one interaction is assumed to be the bottleneck of the interacting system, and all other faster processes are taken to remain in chemical equilibrium. In this approximation, chemical potentials can be related through equilibrium conditions.  This allows the estimation of $c_5$ without solving the complete set of Boltzmann equations. 

We have identified $Q_1-Q_2$ mixing as the bottleneck. Throughout the calculation, we assume $Q_2-Q_3$ to be in equilibrium. However, this assumption does not affect the final result. We assume that different colors in the quark superfields carry the same chemical potential, as is appropriate once the gluon is light.
The transport equations impose the relations among the chemical potentials.  
First, there are two relations arising from the weak and strong sphaleron processes:
\begin{eqnarray}
\textrm{strong sphaleron}\qquad && \sum_i(2\mu_{q_i}+\mu_{\bar u_i}+\mu_{\bar d_i})=0,\\
\textrm{weak sphaleron}\qquad && \sum_i (3\mu_{q_i}+\mu_{l_i}) +\mu_{H_u}
+\mu_{H_d}=0.
\end{eqnarray}
The presence of the $\mu$ term imposes:
\begin{eqnarray}\mu~\textrm{term} \qquad && \mu_{H_u}+\mu_{H_d}=0.
\end{eqnarray}
Next, we enumerate the conditions arising from Yukawa interactions.
{\allowdisplaybreaks
\begin{eqnarray}
\textrm{Top Yukawa} \qquad && \mu_{\bar u_3} + \mu_{q_3} + \mu_{H_u} =0,\\
\textrm{Charm Yukawa} \qquad && \mu_{\bar u_2} + \mu_{q_2} + \mu_{H_u} =0,\\
\textrm{Bottom Yukawa} \qquad && \mu_{\bar d_3} + \mu_{q_3} + \mu_{H_d} =0,\\
\textrm{Strange Yukawa} \qquad && \mu_{\bar d_2} + \mu_{q_2} + \mu_{H_d} =0,\\
\textrm{Tau Yukawa} \qquad && \mu_{\bar e_3} + \mu_{l_3} + \mu_{H_d} =0, \\
\textrm{Muon Yukawa} \qquad && \mu_{\bar e_2} + \mu_{l_2} + \mu_{H_d} =0.
\end{eqnarray}}
Finally, there is a condition arising from assuming lepton mixing is effective, which we assume originates from mixing in the slepton sector:
\begin{eqnarray}
\textrm{lepton mixing} \qquad &&
\mu_{l_1}=\mu_{l_2}=\mu_{l_3},
\label{eq:leptonmixingCPI}
\end{eqnarray}
These equilibrium conditions must be supplemented 
by four conservation equations associated with the flat direction,
\begin{eqnarray}
B-L=0,\;\;u_1-d_1=0,\;\;B_3-\frac{B_1+B_2}{2}=0,\;\;B_2-\frac{B_1+B_3}{2}=a,
\label{eq:baryonMixingCPI}
\end{eqnarray}
where $a$ denotes the value of $B_2-(B_1+B_3)/2$ at the time of oscillation. 
This combined set of equilibrium and conservation equations yields $c_5=0$.  This would seem to indicate that CPI is trivially not an issue.  However, the conclusion that  $c_{5}$ vanished was contingent on our approximation that there was a single bottleneck process.  So, while the CPI rate is  suppressed,  we expect there to be a residual $c_{5}^{\rm eff}$ associated with the ``next-to-bottleneck process" (NBP) 
with
\begin{equation}
\label{eq:c5eff}
c_5^{\rm eff} \approx c_{5}^{\rm NBP} \, \frac{\Gamma_{\rm WO}}{\Gamma_{\rm NBP}}.
\end{equation}
Here, $c_{5}^{\rm NBP}$ is the $c_{5}$ computed using the formalism above, but now operating under the assumption that the NBP (with rate $\Gamma_{\rm NBP}$) were actually the bottleneck process.  The NBP in our case is typically associated with lepton mixing with a rate given by
\begin{equation}
\label{eq:lateleptonmixing}
\Gamma_{\rm NBP} = \frac{g_{2}^2y_2^2 \delta_{\ell}^2 T}{8 \pi},
\end{equation}
where $\delta_{\ell}$ is the slepton mixing angle. We can estimate $c_5^{\rm NBP}$ by replacing one of Eq.~(\ref{eq:leptonmixingCPI}), $\mu_{l_1}=\mu_{l_3}$, with the new conservation law,
\begin{equation}
    L_3 - \frac{L_1+L_2}{2}=0.
\end{equation}
This would correspond to the case where $L_1-L_3$ mixing is not in equilibrium but  $L_1-L_2$ mixing is in equilibrium.  The result is 
\begin{equation}
c_5^{\rm NBP}= \frac{114}{1789}.
\end{equation}
Using this result along with Eq.~(\ref{eq:c5eff}) and Eq.~(\ref{eq:lateWO}), in Eq.~(\ref{eq:CPICondition}), we find that CPI is not dangerous as long as 
\begin{equation}
\label{eq:finalCPI}
    \delta_\ell \gtrsim 0.12\times \textrm{max}\left(\left(\delta_{12}^Q\right)^{1/2},\left(\theta_{12}^{\rm CKM }\right)^{1/2}\right)
\end{equation}
which can be consistent with bounds on lepton flavor violation. 
A similar result would apply if instead we assumed that $L_1-L_2$ were the NBP. In summary, CPI and its potentially dangerous contribution to baryon-isocurvature are not an issue for the choice of flat direction $\phi \sim U^c_3 U^c_2 D^c_2 E^c_2$.

\section{Non-Gaussianities and spectral index}
\label{sec:perturbations}
In this section, we characterize the perturbations produced from the washout of the flat direction.  We will be interested in quantifying potential non-Gaussianities, and also the value of the spectral index $n_{s}$. 

\subsection{Non-Gaussianity}
\label{sec:fNL}

We utilize the $\delta N$ formalism \cite{Sasaki:1995aw,Wands:2000dp,Lyth:2004gb} to compute the non-Gaussianity of the adiabatic perturbations.
In the $\delta N$ formalism, we start from an initial spatially-flat slice. This coincides with a slice of uniform radiation energy density before washout begins. We then evolve neighboring solutions that have slightly different initial $n_\phi$. After evolution, we evaluate each solution on a final uniform-radiation-density slice that is specified by a common final temperature, which we denote $T_{f}$. We choose the final temperature when the energy density stored in the Affleck-Dine field becomes negligible. This choice ensures that this slice is a uniform density slice.  

The number of $e$-foldings between the two slices is
\begin{equation}
\label{eq:Nnphi}
    N (n_\phi) = \int_{t_i}^{t_f(n_\phi)} {\rm d}t H (n_\phi),
\end{equation}
%%%
which we numerically compute as a function of $n_\phi$ at the initial slice.
$n_\phi$ depends on the phase $\theta_{i}$ of $\phi$ before the rotation is initiated.
The local non-Gaussianity parameter is then given by
\begin{equation}
    f_{\rm NL} = \frac{5}{6} \left( \frac{{\rm d}^2 n_\phi}{{\rm d} \theta_{i}^2} \frac{{\rm d} N}{{\rm d} n_\phi}  + \left( \frac{{\rm d} n_\phi}{{\rm d} \theta_{i}} \right)^2 \frac{{\rm d}^2 N}{{\rm d} n_\phi^2}  \right) \left( \frac{{\rm d} n_\phi}{{\rm d} \theta_{i}} \frac{{\rm d} N}{{\rm d} n_\phi} \right)^{-2}.
\end{equation}
In our calculation, we take the first/second derivatives of $N$ with respect to $n_\phi$ using the two/three neighboring solutions that differ in $\delta n_\phi/n_{\phi} = 0.2\%$.
In the limit where the kick is weak, $n_\phi \propto \sin(8 \theta_{i})$.
For small $\theta_{i}$, we find that $f_{\rm NL}$ remains stable at a value of order unity, $f_{\rm NL} \sim -2.5$, consistent with the analytical result obtained in Ref.~\cite{Co:2022qpr}. For $8 \theta_{i}$ close to $\pi/2$ or $3\pi/2$, $|f_{\rm NL}|$ in the weak-kick limit is too large.
For a strong kick, the determination of $f_{\rm NL}$ requires numerical evaluation, see Ref.~\cite{Co:2022qpr}.  There, it was found that while
$f_{\rm NL}$ can deviate from $-2.5$, it can still satisfy the observational constraint~\cite{Planck:2019kim} for a wide range of the parameter space (corresponding to the choices of $\theta_{i}$ and the magnitude of the $A$-term in Eq.~(\ref{eq:potentialZeroTemp})).

\subsection{Spectral index}

We now discuss how
the observed spectral index $n_s = 0.9649 \pm 0.0042$~\cite{Planck:2018jri} can be explained in our setup.

During inflation, $\phi$ may have a negative Hubble-induced mass,
\begin{align}
    V_H = - c_H H^2 |\phi|^2.
\end{align}
In this case, the radial field value increases during inflation,
\begin{align}
    r \propto \exp \left( \frac{c_H}{3} H t\right),
\end{align}
where we assume $c_H \ll 1$. The fluctuation  of the (effectively massless) angular direction $\delta \theta$ is proportional to $H/(2\pi r)$ and $\zeta \propto \delta \theta$, so
\begin{eqnarray}
    P_\zeta(k) \propto \frac{1}{r^2(k)},
\end{eqnarray}
where $r(k)$ is the radial field value when the mode $k$ exits the horizon during inflation. The spectral index is given by
\begin{equation}
    n_s - 1 = \frac{{\rm dln P_\zeta (k)}}{{\rm dln}k} = - 2 \frac{{\rm dln r}}{{\rm d} Ht} = - \frac{2}{3} c_H
\end{equation}
The observed spectral index  $n_s = 0.9649 \pm 0.0042$ can  be explained with $c_H \simeq 0.05$.

The small $c_H$ can be dynamically explained in this setup~\cite{Stewart:1996ey,Elgamal:2025aol}. Even if the Hubble-induced mass of $\phi$ is $\mathcal{O}(H^2)$ at tree level, the running of the Hubble-induced mass, in analogy with that of the soft mass, makes it logarithmically depend on the field value,
\begin{align}
    V_H = c_{0} H^2 |\phi|^2 + \frac{c_1}{8 \pi^2} H^2 |\phi|^2 \ln\frac{|\phi|}{M} \equiv \frac{c_1}{8 \pi^2} H^2 |\phi|^2 \left( \ln\frac{|\phi|}{\phi_0} - \frac{1}{2} \right) ,
\end{align}
where $c_{0} = {\mathcal O}(1)$, and $c_1$ is  proportional to the square of the coupling constant responsible for the running. $M$ is the high energy scale at which the tree-level Hubble-induced mass is set, and in the second equality the potential is rewritten in terms of $\phi_0$ defined by
\begin{equation}
    \phi_0 \equiv M \exp \left( - \frac{1}{2} - \frac{8 \pi^2 c_0}{c_1}\right).
\end{equation}
For $c_1>0$, which applies when the Hubble-induced mass of $\phi$ receives corrections from positive Hubble-induced masses of scalar fields that couple to $\phi$ via a Yukawa interaction, $\phi_0$ is the minimum of the potential.
For $\phi \sim  U_{3}^c U_{2}^c D_{2}^c E_2^c$, it  is the sum of the Hubble-induced masses of $Q_{3}$ and $H_{u}$ that must be positive to contribute to a positive $c_{1}$ for $\phi$ via the top Yukawa coupling.
If $\phi$ initially is trapped at the symmetry-enhanced point $\phi =0$, it rolls toward the minimum $\phi_0$, around which the mass squared of $\phi$ is suppressed by the loop factor, dynamically explaining the smallness of $c_H \sim c_1 / (8 \pi^2)$.

After inflation, the Hubble-induced mass generically changes~\cite{Fujita:2016vfj}. We assume that the Hubble-induced mass following inflation is negative and ${\mathcal O}(H^2)$ so that $\phi$ is driven to the minimum of Eq.~\eqref{eq:potentialZeroTemp}.  The (mass)$^2$ around the minimum is ${\mathcal O}(H^2)$.  So, while the radial direction may be light during inflation and hence obtain fluctuations, after inflation,  fluctuations for the radial field value are damped and will not make contributions to curvature perturbations or baryon isocurvature perturbations.  The isocurvature perturbations will be determined by the interplay between the radiation and the angular mode as we describe in the next section. 
(The fluctuations of the angular field value can also modulate the energy density in the radial mode through the $U(1)$-breaking term in Eq.~\eqref{eq:potentialZeroTemp}. However, we find that such an effect is negligible in most of the parameter space; see Appendix~\ref{app:radial fluctuations}.)

\section{$B-L$ production and isocurvature perturbations}
\label{sec:Baryons}

The charge contained in the rotating field can be transferred to baryon number prior to washout by $(B-L)$-violating interactions.%
\footnote{$B+L$ violation by the electroweak sphaleron process can in principle produce a non-zero baryon asymmetry (even without a $B+L$ charge in $\phi$)~\cite{Co:2019wyp,Co:2020xlh,Domcke:2020kcp,Co:2026rga}. However, avoiding the washout by the electroweak sphaleron process requires that rotation continue until the electroweak phase transition. Rotations of MSSM flat directions are typically washed out much earlier, at $T_{\rm WO} = \mathcal{O}$(1–10) $m_\phi$.}
In this section, we describe mechanisms for this transfer.  We concentrate on two options.  In the first, we allow for a small $R$-parity-violating coupling, a possibility used in a related context in Ref.~\cite{Co:2021qgl}.  In the second, we take advantage of the dynamics of neutrino mass generation, including the possible presence of right-handed neutrinos $N$, following Ref.~\cite{Barnes:2024jap}.

Before discussing each mechanism, we note a potential pitfall.  Depending on the details of the washout of the rotation and of the production of baryon asymmetry, it is possible that baryon isocurvature perturbations are generated, which are constrained by the Cosmic Microwave Background (CMB). 

These isocurvature perturbations can arise for multiple reasons.  As an example, suppose the baryon asymmetry were created by scattering involving the thermal bath. If this were to occur at a time when the dominant component of the radiation was produced from the inflaton or the radial mode rather than from the washout of the rotation, the baryon asymmetry would inherit perturbations of the inflaton rather than those aligned with those of the rotating field.  Even if the radiation is dominated by that produced from the washout of the rotation, depending on the details of the washout, the perturbations imprinted in that radiation energy may not be perfectly aligned with those of the rotating field, and can again source baryon isocurvature perturbations. Furthermore, even if the baryon asymmetry is produced by the decay of the rotation (so that the production rate is independent of the radiation energy), the misaligned perturbations of the radiation lead to a misaligned expansion rate of the Universe; this, too, can source baryon isocurvature perturbations.  Below we will discuss scenarios where all these sources of baryon isocurvature perturbations can be small enough.

\subsection{$R$-parity violation}

Suppose the superpotential contains an $R$-parity-violating term of the form
\begin{equation}
\label{eq:WRPV}
    W_{\textrm{RPV}, \not{B}} = \lambda_{ijk} U^{c}_i D^{c}_j D^{c}_k.
\end{equation}
If one of the $D$ fields in the relevant coupling is present in the flat direction, then we  can identify the above superpotential term as\footnote{If two fields participating in the flat direction were present in the coupling, it would provide a potential for $\phi$ that could modify the dynamics discussed in Sec.~\ref{sec:InitAndTherm}.} 
\begin{equation}
W = \lambda \phi U^{c} D^{c}.    
\end{equation}
 This coupling will mediate baryon-number-violating decays of the form $\phi \rightarrow u^c d^{c}$.
If  $B-L$-violating decays of $\phi$ create $B-L$ during an epoch where the energy density of the Universe is determined by a function of $n_\phi$, then baryon isocurvature perturbations are suppressed:  $\phi$ is the unique source of the baryon asymmetry, entropy, and perturbations.
The decay rate induced by this superpotential can be estimated as
\begin{equation}
   \Gamma_{\not{B}\textrm{-decay}}=\frac{\lambda^{2}}{8\pi} {m_\phi}.
\end{equation}
At early times, this coupling will freeze in a baryon asymmetry.

In the presence of the RPV coupling, $B-L$ is produced from $\phi$ decay. While in principle, there can be other contributions to the baryon asymmetry from this coupling, e.g., from scattering, they make a subdominant contribution. The scattering rate with the thermal bath that involves gauge interactions is strongly suppressed since $SU(3)_C$ and $U(1)_Y$ are broken for our choice of flat direction.
If the $U^c$ and $D^c$ fields that do not participate in the flat direction belong to the first generation,  Yukawa scatterings are  suppressed for two reasons. First, the rate is suppressed while $H_u$ and $H_d$ are heavy. Second, even after $H_d$ becomes light during the evolution, the scattering rate remains suppressed due to the smallness of the first-generation Yukawa couplings.

To determine the produced baryon asymmetry, we numerically solve
\begin{equation}
    \dot{n}_{B-L} = - 3 H n_{B-L} + \Gamma_{\not{B}\textrm{-decay}} n_\phi.
\end{equation}
The baryon number density is related to $n_{B-L}$ by the electroweak sphalerons~\cite{Harvey:1990qw}, 
\begin{equation}
    n_B = \frac{28}{79} n_{B-L}.
\end{equation}
A useful rough estimate of the baryon asymmetry is 
\begin{equation}
\label{eq:Bestimate}
n_{B-L}\simeq  n_\phi\frac{\Gamma_{\not{B}\textrm{-decay}}}{3H},
\end{equation}
where we have assumed that a steady-state approximation holds. 
\begin{figure}
\includegraphics[width=0.9\textwidth]{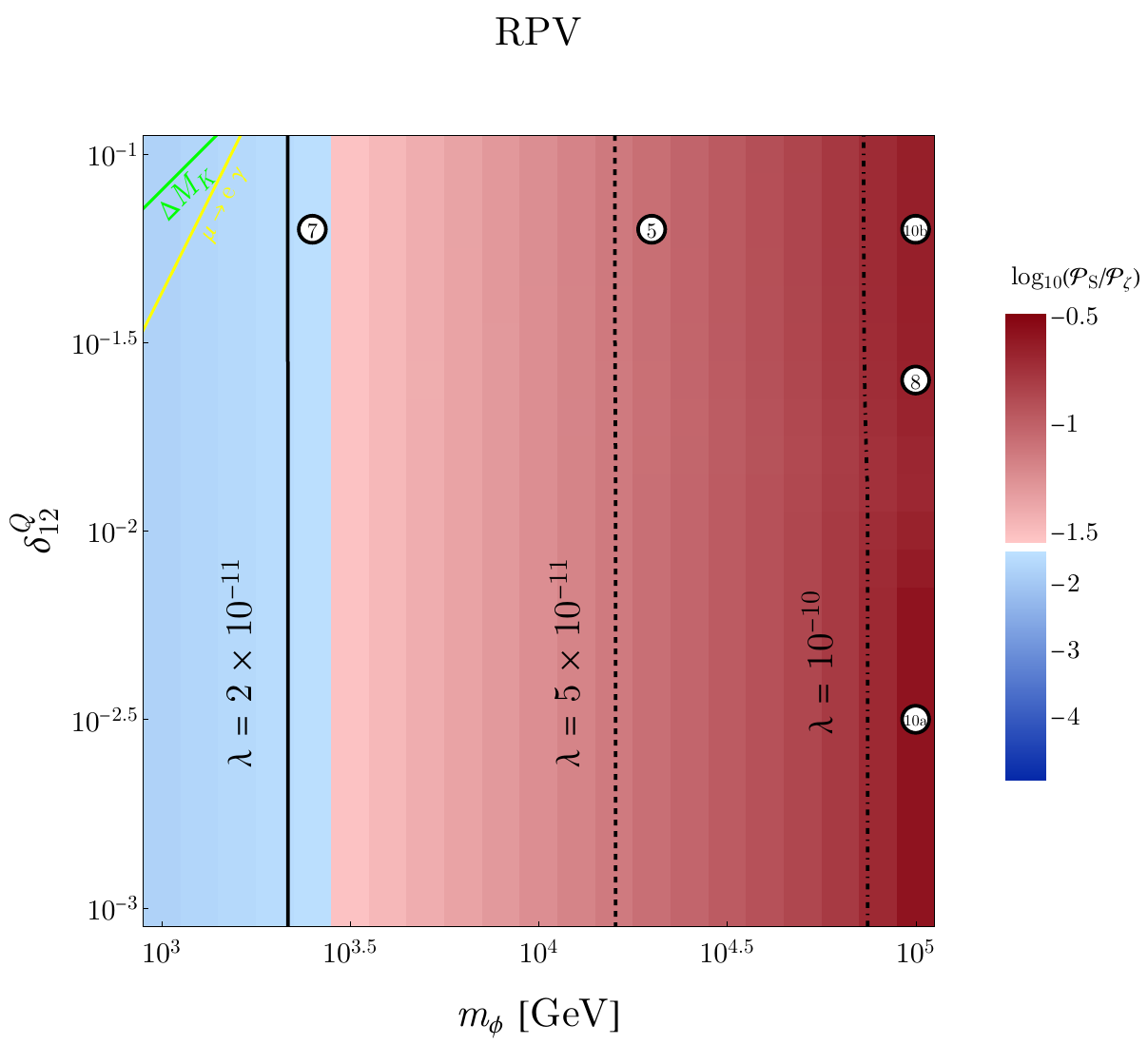}
    \caption{Baryon isocurvature perturbations $\log_{10}{({\mathcal P}_{S_B}/{\mathcal P}_{\zeta}})$ in the $m_{\phi}$--$\delta_{12}^Q$ plane. Points that are consistent with the bound from Planck, Eq.~(\ref{eq:PlanckISO}), are shades of blue, while those in conflict are shades of red. The entire blue-shaded region can be probed by the Simons Observatory~\cite{SimonsObservatory:2025wwn}. Contours of the RPV coupling necessary to reproduce the observed baryon asymmetry are shown as vertical black lines. In the upper left, lines are shown that correspond to a limit on ${\rm Re}(\delta_{12})$ from $\Delta M_{K}$~\cite{ParticleDataGroup:2026mpi} (green) and from $\mu \rightarrow e \gamma$~\cite{MEGII:2025gzr} (yellow, under the assumption  $\delta^L=\delta^Q$). Each circled number marks a specific parameter point; the number inside the circle indicates the figure in the paper  showing the evolution for that point.} 
\label{fig:scanMphiDeltaRPV}
\end{figure}

Fig.~\ref{fig:scanMphiDeltaRPV} displays contours of the RPV coupling necessary to reproduce the baryon asymmetry in the $m_{\phi}$--$\delta_{12}^Q$ plane. Both $m_{\phi}$ and $\delta_{12}^Q$ play an important role in the washout dynamics. A larger $m_\phi$ enhances the PQ-breaking rate, while a larger $\delta_{12}^Q$ can increase the $Q_1-Q_2$ mixing rate when the squark mixing rate is important, changing the bottleneck process. In the parameter space of interest, the coupling varies from approximately $10^{-11}$ to  $10^{-10}$. The size of the $R$-parity-violating couplings can impact the decay rate for the lightest supersymmetric particle (LSP), or if the LSP is the gravitino, RPV couplings can impact the phenomenology of the lightest observable superpartner (LOSP). In Sec.~\ref{sec:DarkMatter} we will discuss constraints that arise on the size of $R$-parity-violating couplings arising from a consistent picture for the dark matter.  At upper left are constraints on ${\rm Re}(\delta_{12})$ from $K^{0}-\bar{K}^{0}$ mixing ~\cite{ParticleDataGroup:2026mpi} (green) and $\mu \rightarrow e \gamma$~\cite{MEGII:2025gzr} (yellow, under the assumption $\delta^L=\delta^Q$). Also shown in this plane (color scale) are values of the baryon isocurvature perturbation; the regions in red correspond to those inconsistent with current bounds from Planck~\cite{Planck:2018jri}, while those in blue are allowed and can be probed by the Simons Observatory~\cite{SimonsObservatory:2025wwn}.  We will discuss the physics of isocurvature perturbations in detail in Sec.~\ref{sec:baryoniso}. 

\begin{figure}
\includegraphics[width=1\textwidth]{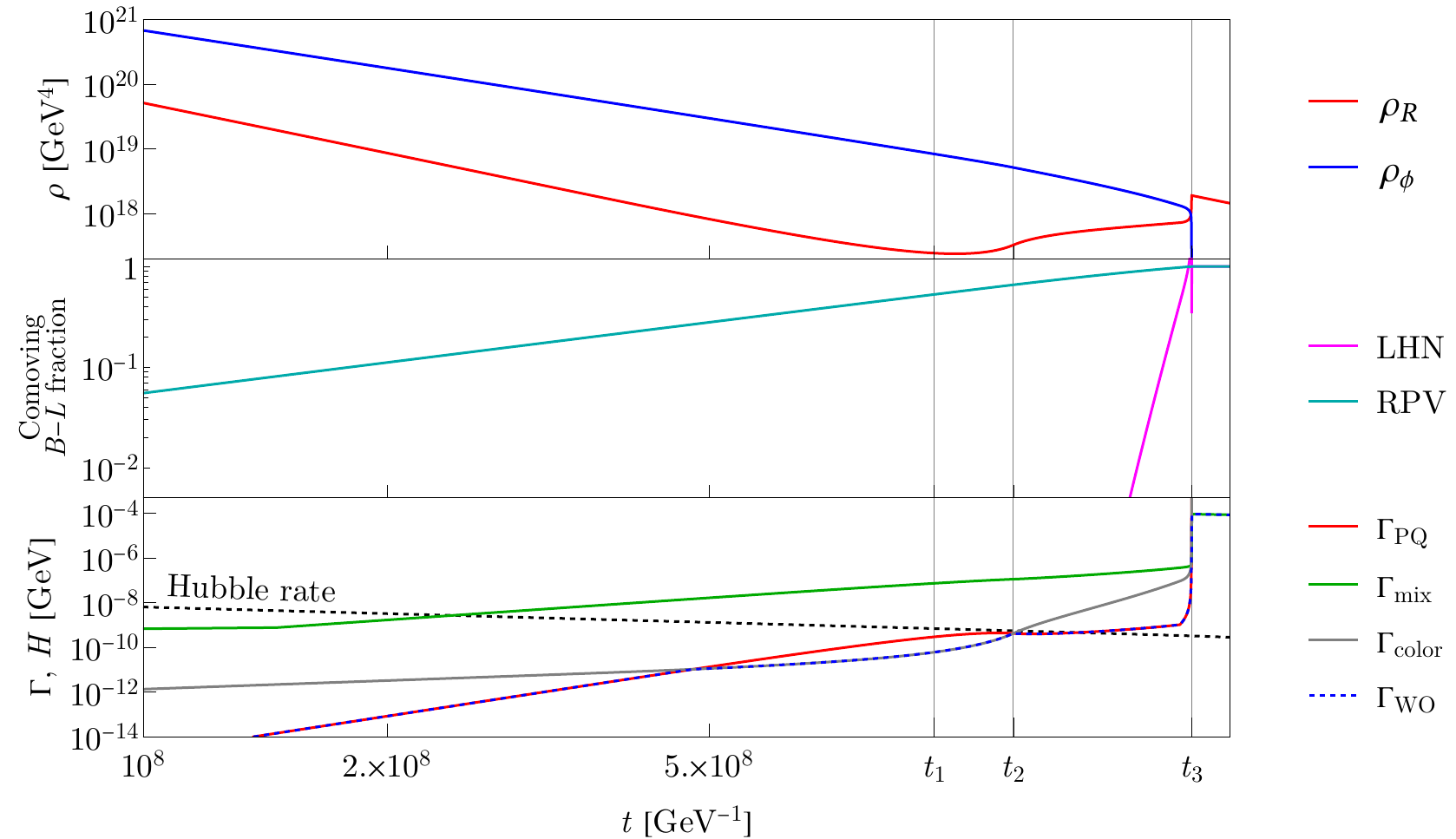}
\includegraphics[width=1\textwidth]{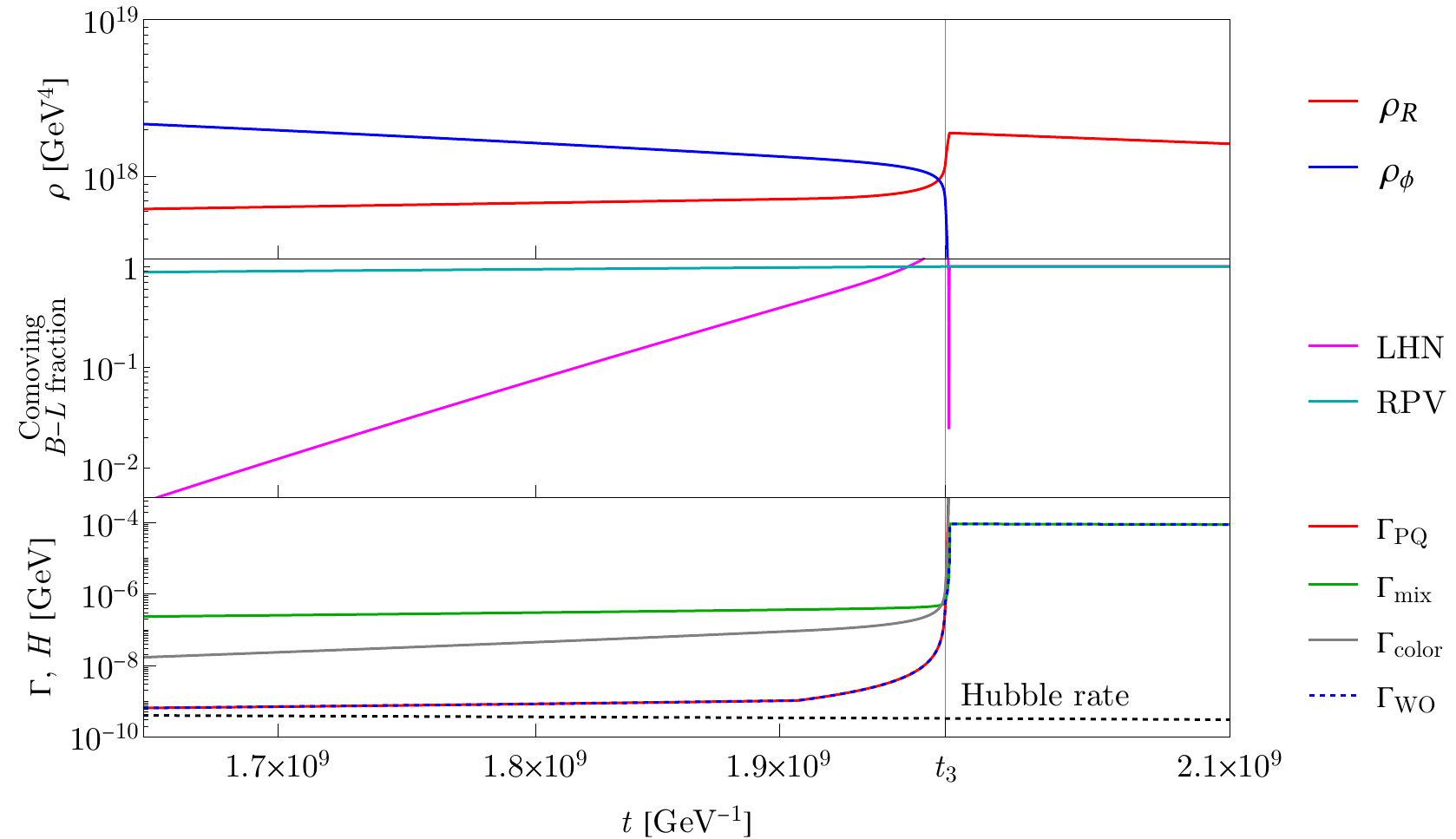}
    \caption{Evolution of the energy densities, comoving $B-L$ fraction $a^3(t)n_{B-L}(t)/a^3(t_f)n_{B-L}(t_f)$, and washout rates for $m_{\phi}=10^{3.4}$ GeV and $\delta_{12}^Q=10^{-1.2}$. The upper panel shows the overall evolution, while the lower panel zooms in on the final washout stage. A short $\Gamma_{\rm color}$ bottleneck stage is followed at $t_{2}$ by a prolonged scaling regime controlled by $\Gamma_{\cancel{\mathrm{PQ}},A\text{-term}}$.  A non-scaling evolution begins when the PQ-violating rate is controlled instead by $\Gamma_{\rm \cancel{\rm PQ},Heavy}$.  At $t_{3}$, $\Gamma_{\rm mix}$ begins to dominate.  Both LHN and RPV satisfy the isocurvature constraint for these parameters. Vertical lines mark $t_1$, defined by $\rho_{\phi}\Gamma_{\rm WO}=3H\rho_R$, and the times of the bottleneck transitions $t_2$ and $t_3$.
    }
\label{fig:BmLmphi_3p4_delta_m1p2}
\end{figure}

\begin{figure}
\includegraphics[width=1\textwidth]{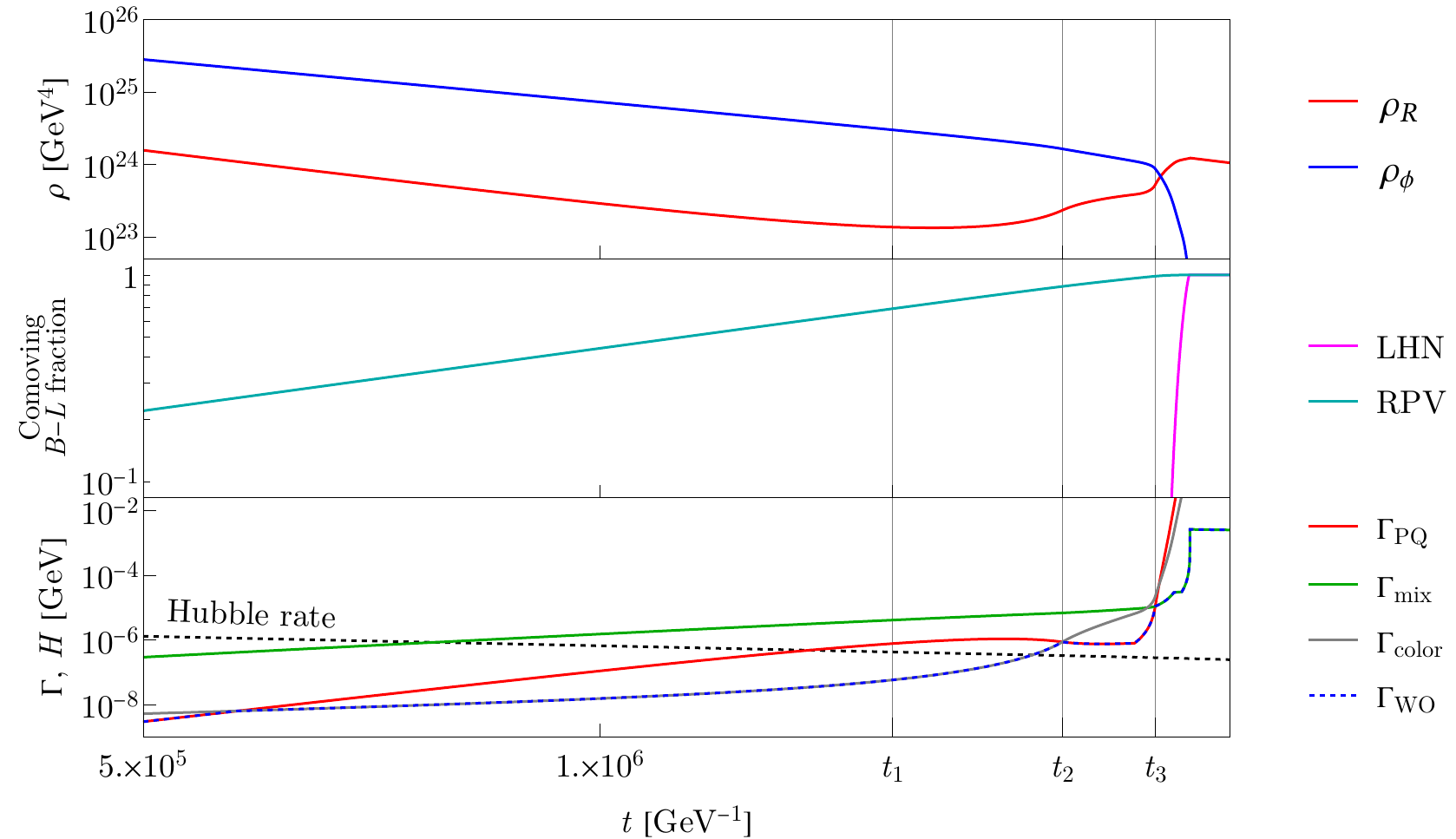}
\includegraphics[width=1\textwidth]{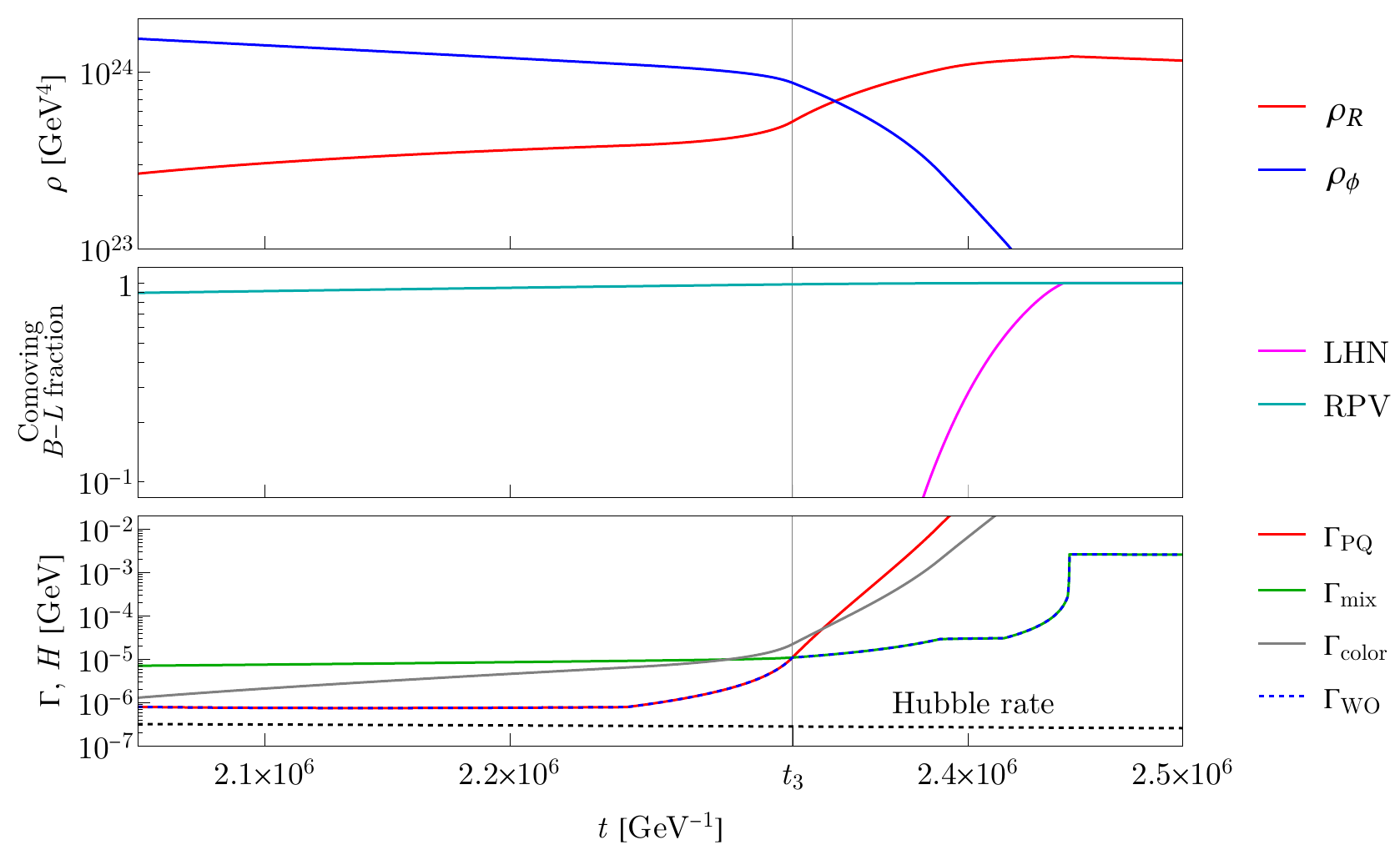}
    \caption{Evolution of the energy densities, comoving $B-L$ fraction $a^3(t)n_{B-L}(t)/a^3(t_f)n_{B-L}(t_f)$, and washout rates for $m_{\phi}=10^{5}$ GeV and $\delta_{12}^Q=10^{-1.6}$. The upper panel shows the overall evolution, while the lower panel zooms in on the final washout stage. A prolonged stage where the bottleneck rate is given by $\Gamma_{\rm color}$  is followed (at $t_{2}$) by a shorter scaling regime controlled by $\Gamma_{\cancel{\mathrm{PQ}},A\text{-term}}$, before strong non-scaling evolution associated with $\Gamma_{\rm \cancel{\mathrm{PQ}},Heavy}$ begins.  The bottleneck is controlled by $\Gamma_{\rm mix}$ beginning at $t_{3}$.  RPV leads to too-large isocurvature and is excluded for this choice of parameters. Vertical lines mark $t_1$, defined by $\rho_{\phi}\Gamma_{\rm WO}=3H\rho_R$, and the times $t_2$ and $t_3$ of the bottleneck transitions.
    }
\label{fig:BmLmphi_5p0_delta_m1p6}
\end{figure}

We can see that the value of $\lambda$ necessary to reproduce the observed baryon asymmetry increases with increasing $m_{\phi}$, but is insensitive to the value of $\delta_{12}^Q$.  To better understand this point, we show the evolution of the energy densities, comoving $B-L$ fraction $a^3(t)n_{B-L}(t)/a^3(t_f)n_{B-L}(t_f)$, and washout rates for $m_{\phi}=10^{3.4}$ GeV and $\delta_{12}^Q=10^{-1.2}$ in Fig.~\ref{fig:BmLmphi_3p4_delta_m1p2} and for $m_{\phi}=10^{5.0}$ GeV and $\delta_{12}^Q=10^{-1.6}$ in Fig.~\ref{fig:BmLmphi_5p0_delta_m1p6}.  These correspond to the circled benchmarks \hyperref[fig:scanMphiDeltaRPV]{$\circled{7}$} and
\hyperref[fig:scanMphiDeltaRPV]{$\circled{8}$} in Fig.~\ref{fig:scanMphiDeltaRPV}. 

In both figures, we see that quark mixing becomes the bottleneck process only at the very end of the washout, and so is irrelevant for the evolution of $n_\phi$ and $H$ except for a short duration. Since $B-L$ is continuously produced by the decay of $\phi$, $B-L$ is insensitive to the short epoch at the very end of the washout; this explains the insensitivity of the required $\lambda$ to $\delta_{12}^Q$.
These figures also show that 
the overall timescale associated with washout is longer for smaller $m_\phi$. This is due to two effects: first, the timescale associated with the Hubble expansion is controlled by a smaller energy density $\propto m_\phi^2$, and second, smaller $m_{\phi}$ is associated with a smaller $\Gamma_{\rm PQ}$ that delays the washout. The longer timescales $\propto H^{-1}$ enhance $B-L$ (see Eq.~\eqref{eq:Bestimate}), so a smaller $\lambda$ is required for smaller $m_{\phi}$.

\subsection{Neutrino mass}
\label{LHNBG}

Interactions or masses in neutrino mass models can violate $B-L$; this $B-L$ violation is the origin of the baryon asymmetry in leptogenesis~\cite{Fukugita:1986hr}. Here it can instead provide a possible mechanism for the transfer of charge from the flat direction to $B-L$.  We consider the superpotential:
\begin{equation}
    W = y_N L H_u N + \frac{1}{2}m_N N^2.
    \label{LHN_operator}
\end{equation}
If $m_N$ is large enough, the neutrino mass sector can be described by the higher-dimensional operator $(LH_u)^2$~\cite{Yanagida:1979as,Gell-Mann:1979vob,Minkowski:1977sc,Mohapatra:1979ia}. The chiral asymmetry of the particles in the bath (provided by the rotating $\phi$) may be transferred to $B-L$ by  scattering mediated by $(LH_u)^2$. This is analogous to the approach in \cite{Co:2020jtv, Barnes:2022ren}.  However, since $H_u$ obtains a mass in the presence of the non-zero $\phi$ field value, scattering is only effective  once the field value has decreased significantly, i.e., immediately prior to the completion of the washout. The short timescale available in this case suppresses baryon number production, and the observed baryon asymmetry can be explained only if the initial chiral asymmetry is very large. We find that $m_\phi > 10^7$ GeV is required.  We do not discuss this possibility further.

If instead $m_N$ is sufficiently small that it cannot be integrated out, the story can change significantly. Interactions mediated by $y_N$ should not be in thermal equilibrium before the electroweak phase transition. Otherwise, the $B-L$ asymmetry is washed out. The out-of-equilibrium interactions proportional to $y_{N}$ will freeze in a $B-L$ asymmetry.  

Since $H_u$ remains heavy until near the end of washout, the dominant contribution to $(B-L)$-generation occurs via the decay of this heavy field. There are three decay processes of interest: ($H_u\rightarrow l^\dagger +N^\dagger$, $\tilde H_u\rightarrow l^\dagger+ \tilde N^\dagger$, and $\tilde H_u\rightarrow \tilde l^\dagger+ N^\dagger$), along with the corresponding complex conjugate processes. The Boltzmann equation relevant for the generation of $B-L$ including the above processes is 
\begin{eqnarray}
    \dot{n}_{B-L} + 3H n_{B-L} &=& \sum_{\rm decays} \frac{2\mu_{H_u}}{T}\int d\Pi_1d\Pi_2d\Pi_3 e^{-E_1/T}|\mathcal{M}_{1\rightarrow 2+3}|^2\delta^4(p_1-p_2-p_3) \nonumber \\
    &\simeq& 2\sinh{\left(\frac{\mu_{H_u}}{T}\right)}\times 2g_{H_u}\int \frac{d^3p}{(2\pi)^3} e^{-\sqrt{p^2+m_1^2}/T}\Gamma_0(H_u\rightarrow l+N)\frac{m_1}{\sqrt{p^2+m_1^2}} \nonumber \\
    &\simeq& 2\sinh{\left(\frac{\mu_{H_u}}{T}\right)}\times 2\times \frac{m_1^2T}{\pi^2}K_1\left(\frac{m_1}{T}\right)\frac{y_N^2m_1}{16\pi},
\label{eq:LHNbaryonrate}
\end{eqnarray}
where $g_{H_u}=2$ is the number of internal degrees of freedom of the up-type Higgs doublet, $\Gamma_0(H_u\rightarrow l+N)$ is the decay rate in the $H_u$ rest frame, and $K_1$ is the modified Bessel function of the second kind of order one. In the second line, $m_1/\sqrt{p^2+m_1^2}$ is the time dilation factor, and we have used supersymmetric relationships between the decay rates of interest to combine them into a single rate. We have approximated the distribution for both fermions and bosons with a Maxwell-Boltzmann distribution.
 The source term is exponentially suppressed when $m_1 \gg T$.  This inequality typically holds until near the end of washout, so the dominant production of the $(B-L)$ asymmetry is delayed until this time. Because $m_1/T$  changes rapidly, the estimation of $n_{B-L}$ must be done numerically. In particular, a simple estimation via $n_{B-L}\sim \dot{n}_{B-L}/H $ fails; the $(B-L)$-violation rate varies rapidly over a Hubble time.
 The chemical potential for $H_{u}$ can be related to that of $\phi$ using methods similar to those described in Sec.~\ref{sec:CPI}. The precise relationship depends on the identity of the washout bottleneck process, see Appendix \ref{sec:AppComputeMu} for details.  In fact, depending on which process provides the bottleneck, the relationship between $\mu_{H_{u}}$ and $\dot\theta$ can even change sign.  This has the interesting consequence that a baryon asymmetry of one sign can be produced early in the washout era, and then a baryon asymmetry of the opposite sign can be produced later. An example of this phenomenon is seen in Fig.~\ref{fig:BmLmphi_3p4_delta_m1p2}.
 This cancellation will have implications for our discussion of baryon isocurvature in the next section.

\begin{figure}[t!]
\includegraphics[width=0.9\textwidth]{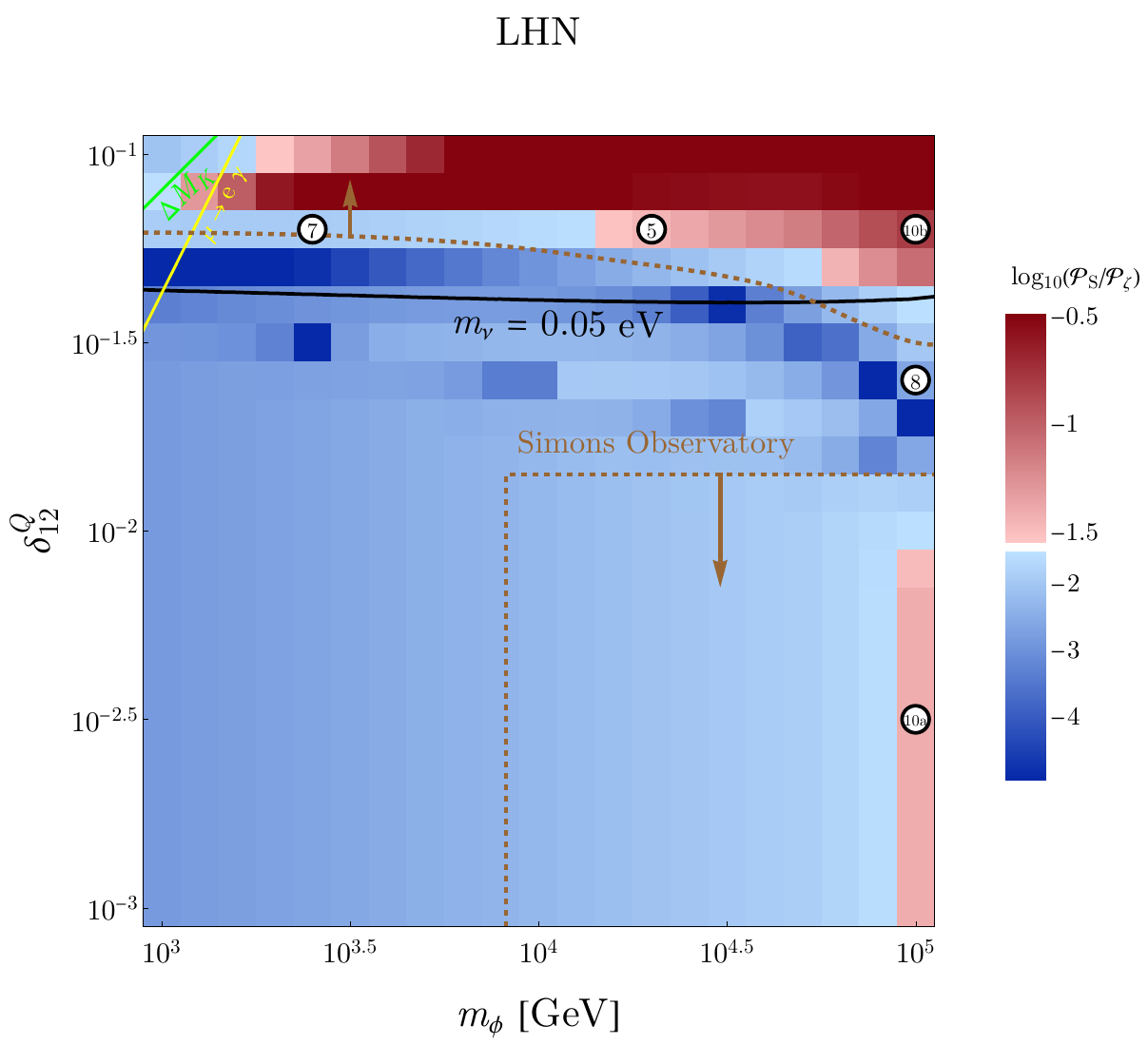}
    \caption{Baryon isocurvature perturbations $\log_{10}{({\mathcal P}_{S_B}/{\mathcal P}_{\zeta}})$ in the $m_{\phi}$--$\delta_{12}^Q$ plane for the LHN case. 
    Points that are consistent with the bound from Planck, Eq.~(\ref{eq:PlanckISO}), are shades of blue, while those in conflict are shades of red. The brown dashed lines mark the parameter space where baryon isocurvature can be probed by the Simons Observatory~\cite{SimonsObservatory:2025wwn}. Above the $m_{\nu}=0.05\;{\rm eV}$ contour, the neutrino mass can be explained via the right-handed neutrino responsible for the baryon asymmetry.  Below the $m_{\nu}=0.05\;{\rm eV}$ contour, an additional contribution to the neutrino masses is necessary. In the upper left, lines are shown that correspond to a limit on ${\rm Re}(\delta_{12})$ from $\Delta M_{K}$~\cite{ParticleDataGroup:2026mpi} (green) and from $\mu \rightarrow e \gamma$~\cite{MEGII:2025gzr} (yellow, under the assumption  $\delta^L=\delta^Q$). Each circled number marks a specific parameter point;  the number inside the circle indicates the figure showing the evolution and washout rates for that parameter point.}
    \label{fig:scanMphiDeltaNeutrino}
\end{figure}

The generated $(B-L)$ asymmetry is directly proportional to $y_{N}^2$.
By solving the Boltzmann equation, we obtain the value of $y_N$ that can reproduce the observed baryon asymmetry for each point in the parameter space.  We can then ask whether this value of $y_{N}$ is consistent with the origin of the neutrino masses via a seesaw mechanism,
which generates neutrino masses given by
\begin{equation}
\label{eq:seesaw}
    m_\nu \simeq \frac{y_N^2 v_u^2}{m_N},
\end{equation}
where $v_u \simeq 174 \sin\beta\;{\rm GeV}$.
We can obtain the maximum possible SM neutrino mass generated in this way by minimizing the right-handed neutrino mass $m_{N}$.  The minimum $m_{N}$ is constrained by Big Bang Nucleosynthesis (BBN)~\cite{Abdullahi:2022jlv} as 
\begin{eqnarray}
    m_N >  5~{\rm GeV} \left( \frac{10^{-8} }{y_N}\right)^{2/3}.
\end{eqnarray}
Accounting for oscillation data, the minimum value for the heaviest SM neutrino mass, see, e.g.,~Ref.~\cite{Esteban:2024eli}, is approximately 50 meV. In Fig.~\ref{fig:scanMphiDeltaNeutrino} we show a contour where this entire SM neutrino mass can be generated using Eq.~(\ref{eq:seesaw}) consistent with the baryon asymmetry.
For points above this contour, the observed neutrino masses can be explained by the right-handed neutrino that is also responsible for the baryon asymmetry of the Universe. 

On the other hand, for small values of $\delta_{12}^Q$, it turns out that reproducing the observed baryon asymmetry constrains $y_{N}$ to be small.  Consequently, the maximal possible neutrino mass generated by the seesaw mechanism is below $50$ meV. So, in addition to the $N$ discussed here, additional heavy right-handed neutrinos would be required to generate $(LH_u)^2$ at high scales.  This would allow an increase in the neutrino mass to reproduce the observed value, but the introduction of $(L H_{u})^2$ would not appreciably affect the generated $B-L$ \cite{Co:2020jtv, Barnes:2022ren}.

\begin{figure}
\includegraphics[width=1\textwidth]{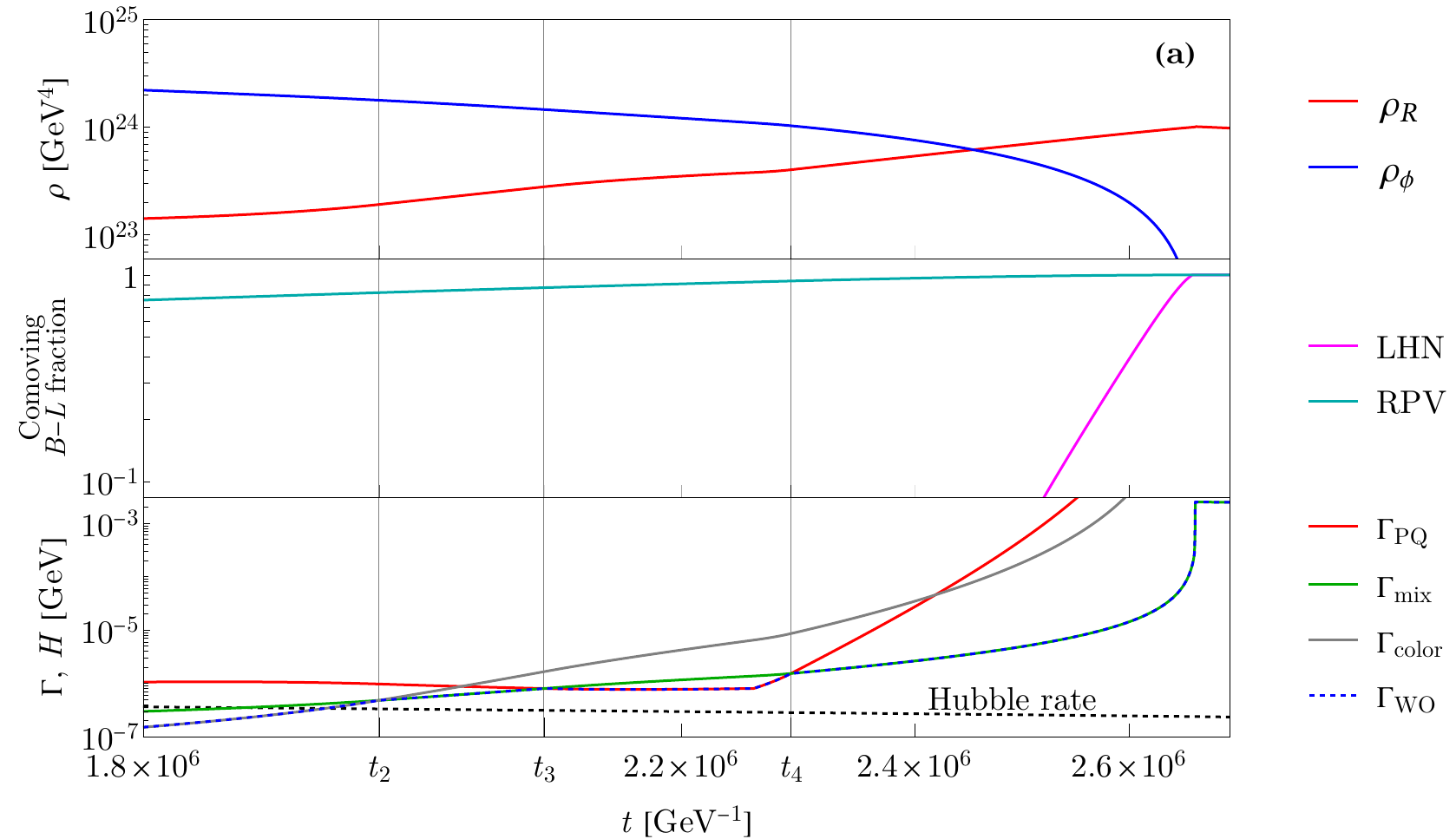}
\includegraphics[width=1\textwidth]{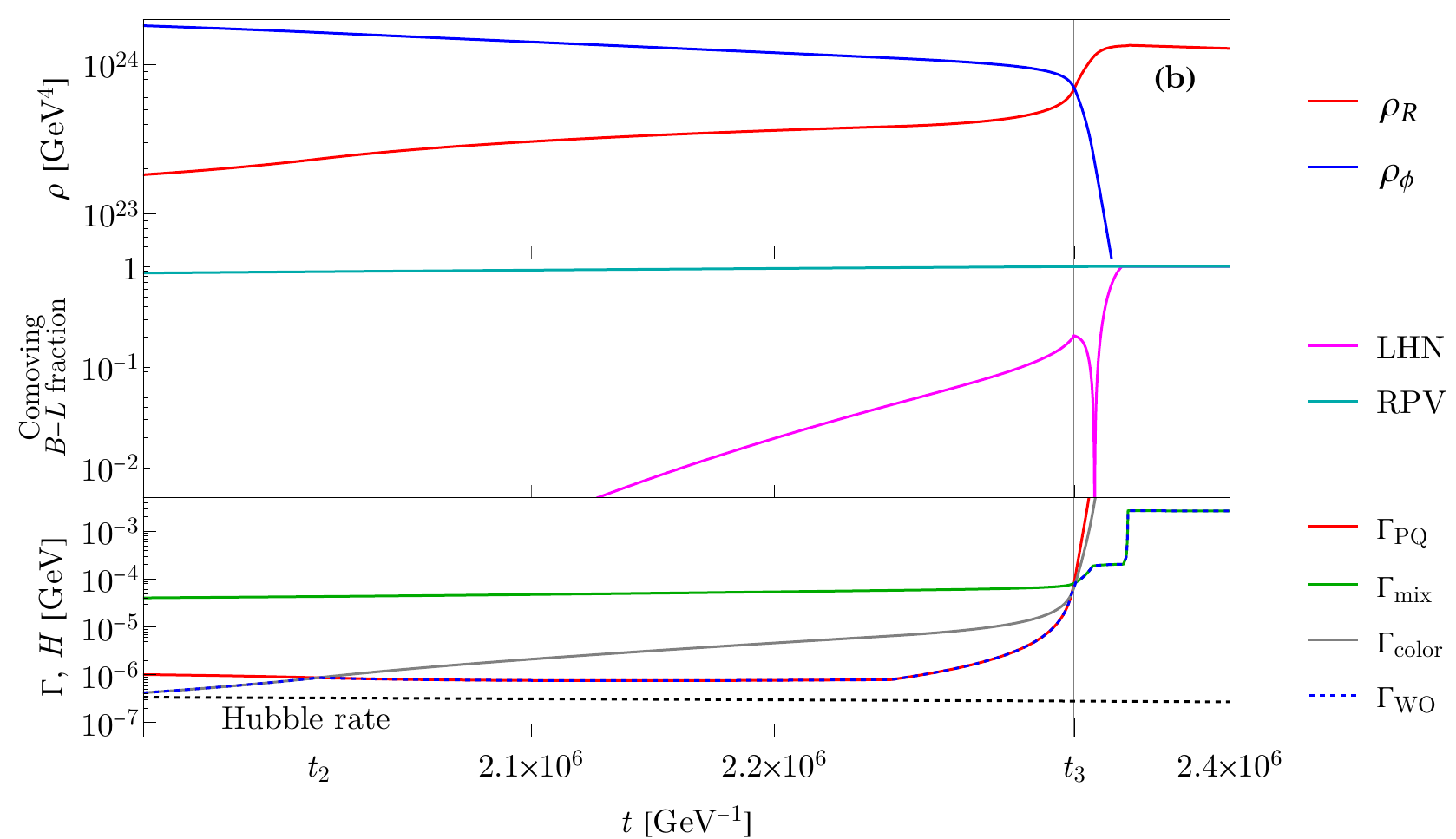}
    \caption{Late-time evolution of the energy densities, comoving $B-L$ fraction $a^3(t)n_{B-L}(t)/a^3(t_f)n_{B-L}(t_f)$, and washout rates for $m_{\phi}=10^{5}$ GeV with $\delta_{12}^Q=10^{-2.5}$ (a) and $\delta_{12}^Q=10^{-1.2}$ (b). Both panels zoom in on the final washout stage to compare the evolution of the comoving $B-L$ fraction for LHN baryogenesis. They highlight the potential for suppressing isocurvature in the LHN case by a prolonged $\Gamma_{\rm mix}$ bottleneck (a) and an accidental cancellation (b). For these choices of parameters, the suppressions are insufficient to bring isocurvature perturbations to an experimentally allowed level.}
\label{fig:BmLmphi_5p0_delta_m2p5}
\end{figure}

To see the origin of the relationship between $y_N$ and $\delta_{12}^Q$, we can examine Fig.~\ref{fig:BmLmphi_5p0_delta_m2p5}, which shows the cosmological evolution for different values of $\delta_{12}^{Q}$ but fixed $m_{\phi}$.  Evolution for $\delta_{12}^Q=10^{-2.5}$~(a) and $\delta_{12}^Q = 10^{-1.2}$~(b) for fixed $m_{\phi}=10^{5}$ GeV is shown.  As $\delta_{12}^Q$ increases,  the mixing rate increases, leaving PQ-breaking as the bottleneck process for more of the time near the end of washout.  It is during this late-time epoch that $B-L$ is produced in the LHN scenario; otherwise the $H_{u}$ abundance is exponentially suppressed. But because $\Gamma_{\rm PQ}$ eventually becomes exponentially sensitive to $\phi/T$, once $\Gamma_{\rm PQ}$ dominates, the final stages of washout can proceed rapidly. In Fig.~\ref{fig:BmLmphi_5p0_delta_m2p5}~(a), $t_4$ denotes the time when the bottleneck transitions from $\Gamma_{\rm PQ}$ to $\Gamma_{\rm mix}$.  At this point, the washout completes more gradually.  
So, increased $\delta_{12}^Q$ can shorten the period when $\phi/T$ is small enough for $B-L$ to be produced, and thus decrease the efficiency of baryon number generation. Larger values of $\delta_{12}^Q$ therefore correspond to a larger value of $y_{N}$. For sufficiently small $\delta_{12}^{Q}$, $y_{N}$ is forced to be small so as to not overproduce the baryon asymmetry, and the seesaw mechanism is no longer able to reproduce the observed neutrino mass.

In Fig.~\ref{fig:BmLmphi_5p0_delta_m2p5}~(b), $t_{3}$ marks the transition from a PQ- to a mixing-bottleneck era, at which point a baryon asymmetry of opposite sign is generated. This causes a cancellation in the baryon asymmetry, similar to but not as significant as that discussed in reference to Fig.~\ref{fig:BmLmphi_3p4_delta_m1p2} above. In Fig.~\ref{fig:BmLmphi_5p0_delta_m2p5}~(a), the analogous transition occurs at $t_{4}$, but for these parameters, $t_{4}$ occurs when $m_1 \gg T$ and the baryon production is inefficient, so cancellation is unimportant. In this case, baryon number is essentially generated only for a single sign, that corresponding to the mixing bottleneck.

\subsection{Baryon isocurvature}
\label{sec:baryoniso}

In this section, we will discuss the computation of baryon isocurvature in this model, and explain how it depends on the washout history for each mechanism of baryon production.

\subsubsection{Computation of isocurvature perturbations}

Our goal is to compute
\begin{equation}
    \frac{{\cal P}_{S_B}}{{\cal P}_\zeta} = \left(\frac{\delta(n_B/s) / (n_B/s) }{\delta N}\right)^2,
\end{equation}
where $n_B$ is the baryon number density and $N$ is the number of $e$-folds between two time slices. Experimentally, baryon isocurvature is constrained to be~\cite{Planck:2015sxf,Planck:2018jri}
\begin{equation}
\label{eq:PlanckISO}
    \frac{{\cal P}_{S_B}}{{\cal P}_\zeta} < 0.0274.
\end{equation}
As in Sec.~\ref{sec:fNL}, we compute the evolution of the energy and baryon densities from an initial spatially-flat slice to a final uniform-radiation-density slice for neighboring solutions that differ in $\delta n_\phi/n_{\phi} = 0.2\%$. 
We then identify $\zeta = \delta N$, the difference in $N(n_\phi)$ in Eq.~\eqref{eq:Nnphi} between two neighboring solutions. At the same final slice, we also evaluate baryon isocurvature perturbations $\delta(n_B/s) / (n_B/s) $.

In this calculation, we assume the curvature perturbation and the fluctuation in the entropy originate purely from the fluctuation in the charge $\delta n_{\phi}$.  We neglect contributions that might arise from the fluctuation in the radial mode energy density. A priori, there might be a concern that the fluctuations in the charge might induce significant fluctuations in the radial mode energy density via the $A$-term in Eq.~(\ref{eq:potentialZeroTemp}).  However, we find that for a large range of initial conditions, the fluctuations coming from the angular mode computed via the procedure described above indeed dominate over radial fluctuations that depend on the initial misalignment angle. Appendix \ref{app:radial fluctuations} discusses this point in more detail.  So, in what follows we will neglect these typically subdominant contributions from the radial mode.

The results of these calculations are shown in Fig.~\ref{fig:scanMphiDeltaRPV} and Fig.~\ref{fig:scanMphiDeltaNeutrino}. The allowed regions are shown in blue, and regions inconsistent with current isocurvature bounds, i.e.,  Eq.~(\ref{eq:PlanckISO}), are shown in red.
In Fig.~\ref{fig:scanMphiDeltaNeutrino}, the brown dashed lines show the parameter space that can be probed by the Simons Observatory~\cite{SimonsObservatory:2025wwn}, whose sensitivity to baryon isocurvature is estimated in~\cite{Bellomo:2022qbx}. The entire blue-shaded region in Fig.~\ref{fig:scanMphiDeltaRPV} is within reach as well.
The different isocurvature outcomes can be understood by examining the washout history with emphasis on the epoch when $B-L$ is dominantly produced. For this purpose, we will refer to Figs.~\ref{fig:BmLmphi_3p4_delta_m1p2}, \ref{fig:BmLmphi_5p0_delta_m1p6}, and 
\ref{fig:BmLmphi_5p0_delta_m2p5}. In the discussion below, we will fix $\epsilon =0.2$.  At the end of the section, we will briefly discuss the
effect of $\epsilon$ on isocurvature and washout.

\subsubsection{Scaling and suppression of isocurvature}
\label{sec:scaling}

Following the analysis of reheating in Ref.~\cite{Co:2020xaf}, we refer to evolution as ``scaling" when the radiation energy density approximately tracks
\begin{equation}
\label{eq:scaling}
    \rho_R \sim \frac{\rho_{\phi}\Gamma_{\rm WO}}{H}.
\end{equation}
The presence of a scaling regime will have implications for baryon isocurvature.
If the baryon asymmetry is dominantly produced when both the $B-L$ production rate and the Hubble scale are determined by $n_\phi$ (this could be before or after scaling begins), the constant $n_\phi$ slice coincides with the constant $n_{B-L}$ slice.
Once sufficient scaling occurs (before or after $B-L$ is dominantly produced), the slice of uniform entropy density $s$ coincides with the uniform $n_\phi$ slice. Then, combining the two, the baryon isocurvature, namely, spatial fluctuations in $n_{B-L}/s$, can be suppressed. If the $B-L$ production rate is independent of $T$ (as is the case for RPV), as long as the dominant baryon production occurs when the rotation dominates, baryon isocurvature can be suppressed in this way.  If, however, the baryon number production rate involves $T$ (as is the case for LHN),  there is an additional requirement that the dominant production must occur after scaling begins, so that the temperature, and hence, the $B-L$ production rate are determined by $n_\phi$. 

We can therefore gain insight into the amount of isocurvature produced by considering the length of the scaling regimes, and how they overlap with baryon production. Scaling evolution 
occurs only if the washout rate does not change too rapidly for the relation of Eq.~(\ref{eq:scaling}) to be maintained.
For $\Gamma_{\rm WO} \propto T^q \phi^{-k}$, if $q<4$ and $k > (2q-5)/3$, the evolution is scaling~\cite{Co:2020xaf}.
The relevant washout rates in our setup are categorized as
\begin{eqnarray}
    {\rm scaling}:&  \Gamma_{\cancel{\mathrm{PQ}},A\text{-term}}, \;  \Gamma_{\rm mix}; \label{eq:scaling_rate}\\
    {\rm non\text{-}scaling}:& \Gamma_{\rm color},  \; \Gamma_{\rm \cancel{\mathrm{PQ}},Heavy}\label{eq:nonscaling_rate} . 
\end{eqnarray}
It is the exponential dependence of $\Gamma_{\rm \cancel{\mathrm{PQ}},Heavy}$  on $T$ that leads to non-scaling.
Among the rates contributing to $\Gamma_{\rm mix}$, strictly $\Gamma_{\rm mix,CKM,down}$ (Eq.~\eqref{eqn:mixCKMdown}) and $\Gamma_{\rm mix,CKM,AD}$ (Eq.~\eqref{eqn:mixCKMAD}) with $m_2>T$ and $\Gamma_{\rm mix,CKM,gluon}$ (Eq.~\eqref{eqn:mixCKMgluon}) could, in principle, lead to non-scaling behavior. However, $m_2<T$ during washout, and $\Gamma_{\rm mix,CKM,gluon}$  can be the bottleneck rate only for a short period (see, e.g., Fig.~\ref{fig:washoutRates}), and so 
$\Gamma_{\rm mix}$ may be treated as scaling for the purpose of analyzing baryon isocurvature perturbations.

Having classified the various bottleneck eras by whether or not they are scaling, we can now discuss how specific bottleneck  regimes influence isocurvature.  As an example, as noted above, the $\Gamma_{\rm color}$-bottleneck stage, which typically takes place in the early stages of washout, is non-scaling.  This is because $\Gamma_{\rm color}$ depends strongly on temperature, and so radiation production during this stage remains sensitive to the pre-existing bath, even though the injected energy originates from the Affleck-Dine field.   A prolonged color-bottleneck stage can therefore retain sensitivity to the initial radiation, and, if present,  can generate a large baryon isocurvature perturbation in the RPV case. The LHN case is much less sensitive to early stage dynamics because its $B-L$ production is strongly suppressed during this epoch (recall baryon number production proceeds only when $\phi$ becomes small so that $H_{u}$ is light). 

\subsubsection{Dependence on the scalar mass and mixing}
\label{sec:IsoBenchmarks}

To explore isocurvature production in more detail, we can now consider our benchmark points, previously introduced in the context of the production of the baryon asymmetry.  Our plan is to study the interplay between (non-)scaling regimes and $B-L$ production for each benchmark.

First, consider $m_{\phi}=10^{3.4}$ GeV and $\delta_{12}^Q=10^{-1.2}$, as shown in Fig.~\ref{fig:BmLmphi_3p4_delta_m1p2}.  For this choice of parameters, the bottleneck washout process proceeds from $\Gamma_{\rm color} \overset{t_2}\rightarrow \Gamma_{\rm PQ} \overset{t_{3}}\rightarrow \Gamma_{\rm mix}$.  The initial color-bottleneck stage is brief and the subsequent scaling regime (where $\Gamma_{\mathrm{PQ}}$ is dominated by $\Gamma_{\cancel{\mathrm{PQ}},A\text{-term}}$) is prolonged. The brevity of the $\Gamma_{\rm color}$-bottleneck era ensures that minimal isocurvature is generated in the RPV case.  The prolonged  scaling epoch ensures subsequent evolution is  relatively insensitive to the initial radiation. Crucially, this insensitivity is attained before the final washout stage when the baryon asymmetry is produced in the LHN case. For this benchmark, the late departure from scaling (when $\Gamma_{{\mathrm PQ}}$ becomes dominated by $\Gamma_{\rm \cancel{\mathrm{PQ}},Heavy}$) does not produce a large isocurvature perturbation even in the LHN case, and both the LHN and RPV scenarios are allowed by current constraints.

We next consider the benchmark point $m_{\phi}=10^{5}$ GeV and $\delta_{12}^Q=10^{-1.6}$, whose evolution is shown in Fig.~\ref{fig:BmLmphi_5p0_delta_m1p6}. We first use this point to help understand the effect of changing $m_{\phi}$ on isocurvature. 
Increasing $m_{\phi}$ enhances the PQ-breaking rate, specifically $\Gamma_{\cancel{\mathrm{PQ}},A\text{-term}}$.  Consequently, the transition of the bottleneck from $\Gamma_{\rm color} \overset{t_{2}}
\rightarrow \Gamma_{\cancel{\mathrm{PQ}},A\text{-term}}$ can be delayed.     
(Note the relatively large separation between $t_1$ and $t_2$ in Fig.~\ref{fig:BmLmphi_5p0_delta_m1p6} when compared with Fig.~\ref{fig:BmLmphi_3p4_delta_m1p2}).  The persistence of $\Gamma_{\rm color}$ as a bottleneck process, i.e., a prolonged early non-scaling stage, enhances isocurvature perturbations in the RPV case because its baryon production overlaps this era. RPV baryon generation is therefore excluded for this point, see Fig.~\ref{fig:scanMphiDeltaRPV}.  Indeed, the length of the $\Gamma_{\rm color}$ bottleneck that occurs at early times largely determines the amount of isocurvature in the RPV case, and a clear trend of increasing isocurvature with increasing $m_{\phi}$ can be seen in Fig.~\ref{fig:scanMphiDeltaRPV}.
The same trend for the LHN case can also be seen in Fig.~\ref{fig:scanMphiDeltaNeutrino} for small $\delta_{12}^Q$, but
because the baryon asymmetry is  produced primarily near the \emph{end} of washout, the final value of the baryon isocurvature is sensitive to the late-time washout dynamics.  These dynamics include a $\Gamma_{\rm mix}$-bottleneck era, and so isocurvature in the LHN case is also sensitive to $\delta_{12}^Q$, as discussed below.  Our numerical calculation shows that the isocurvature for the benchmark point in Fig.~\ref{fig:BmLmphi_5p0_delta_m1p6} is experimentally  allowed in the LHN case.

We next discuss the effect of changing $\delta_{12}^Q$ in the LHN case.
Decreasing $\delta_{12}^Q$ for fixed $m_{\phi}$  decreases the $Q_{1}-Q_{2}$ mixing rate.  This can enable mixing to take over as the bottleneck from the exponentially suppressed (and non-scaling) $\Gamma_{\rm \cancel{\mathrm{PQ}},Heavy}$ earlier, reducing the length of this non-scaling regime. 
The shorter non-scaling regime by reducing $\delta_{12}^Q$ tends to suppress isocurvature, but  Fig.~\ref{fig:scanMphiDeltaNeutrino} displays a non-monotonic dependence of isocurvature on $\delta_{12}^Q$.  We now explain the reasons for this more complicated dependence.

We first consider a slice of parameter space along  $m_\phi= 10^{5}$ GeV. At the largest values of $\delta_{12}^Q$, isocurvature is largest, consistent with the overall trend noted above.  But at $\delta_{12}^Q\simeq10^{-2}$  there exists a critical point at which three rates, $\Gamma_{\cancel{\mathrm{PQ}},A\text{-term}}$, $\Gamma_{\rm mix}$, and $\Gamma_{\rm color}$, meet.  For $\delta_{12}^{Q}$ just above this  value, the bottleneck process ordering is $\Gamma_{\rm color} \to \Gamma_{\cancel{\mathrm{PQ}},A\text{-term}}\to \Gamma_{\rm \cancel{\mathrm{PQ}},Heavy}\to\Gamma_{\rm mix}$; see Fig.~\ref{fig:BmLmphi_5p0_delta_m1p6}.  Further reduction of  $\delta_{12}^Q$ gives an  alternate bottleneck process ordering  $\Gamma_{\rm color} \to \Gamma_{\rm mix}\to \Gamma_{\cancel{\mathrm{PQ}},A\text{-term}}\to \Gamma_{\rm \cancel{\mathrm{PQ}},Heavy}\to\Gamma_{\rm mix}$.  The presence of the early $\Gamma_{\rm mix}$ epoch reduces the duration of the $\Gamma_{\cancel{\mathrm{PQ}},A\text{-term}}$ bottleneck  compared to the direct $\Gamma_{\rm color} \rightarrow \Gamma_{\cancel{\mathrm{PQ}},A\text{-term}}$ history. And even though $\Gamma_{\rm mix}$ and $\Gamma_{\cancel{\mathrm{PQ}},A\text{-term}}$ both exhibit approximate scaling behavior, washout resulting from $\Gamma_{\cancel{\mathrm{PQ}},A\text{-term}}$ is more gradual, and so the history with an intervening $\Gamma_{\rm mix}$ results in a slight increase in the isocurvature. For even lower $\delta_{12}^Q\lesssim 10^{-2.2}$, shown in Fig.~\ref{fig:BmLmphi_5p0_delta_m2p5}~(a), the mixing rate is determined by the process that involves the CKM mixing angle, and therefore the isocurvature becomes independent of $\delta_{12}^Q$. Note that the triple point generically does not occur for lower values of $m_{\phi}$ because $\Gamma_{\cancel{\mathrm{PQ}},A\text{-term}}$ is strongly dependent on $m_{\phi}$.  Smaller values of $m_{\phi}$ therefore ensure that $\Gamma_{\rm mix}$ cannot overtake $\Gamma_{\cancel{\mathrm{PQ}},A\text{-term}}$  as the bottleneck process, even for smaller mixing.

There are also points that appear to have an anomalously small isocurvature
(the darker blue cells in Fig.~\ref{fig:scanMphiDeltaNeutrino}). These points exhibit an accidental cancellation between the fluctuation in the baryon number, $\delta n_B/n_B$, and the fluctuation in the entropy density, $\delta s/s$.
When a uniform temperature slice is taken as the initial slice, larger $n_\phi$ leads to both larger $n_B$ and $s$. 
Thus, we might expect some cancellation in $\delta Y = \delta n_{B}/n_{B} - \delta s/s$.
There can also be a cancellation within $\delta n_{B}/n_{B}$ itself from the two epochs of baryon number generation, to be described below. Our numerical calculation shows that the former occurs for $\delta_{12}^Q\gtrsim 10^{-2}$ and the latter occurs for $\delta_{12}^Q\gtrsim 10^{-1.5}$. The latter case can be understood as follows.
The sign of the Higgs chemical potential $\mu_{H_{u}}$ changes as the bottleneck process switches from PQ-breaking to quark mixing. For large $\delta_{12}^Q$, the PQ-breaking rate persists as the bottleneck until near the very end of the washout.  So, an appreciable baryon asymmetry is generated during this PQ-breaking  bottleneck period. However, the subsequent sign change in $\mu_{H_{u}}$ following the onset of the quark-mixing-bottleneck era reverses the sign of baryon production.  This can completely cancel the asymmetry generated earlier and subsequently produce an asymmetry of the opposite sign. These two partially canceling contributions act in concert to produce the final baryon asymmetry.

Finally, we note that in Fig.~\ref{fig:scanMphiDeltaNeutrino}, for small $m_\phi\lesssim 10^4\;{\rm GeV}$ and large $\delta_{12}^Q\gtrsim 10^{-1.2}$, there are large values of the baryon isocurvature.
  For these values of $m_{\phi}$ and $\delta_{12}^{Q}$, the cancellation between the baryon number generated from the early and later times (due to the change in sign in the relation between $\mu_{H_u}$ and $\dot\theta$) is especially significant; see Fig.~\ref{fig:BmLmphi_3p4_delta_m1p2}. 
But, crucially, such a cancellation in the total baryon number $n_B$ does not ensure a comparable cancellation of the fluctuations of it, $\delta n_B$, so that $\delta n_B/n_B$ is enhanced, as confirmed by our numerical result.
This behavior is highly sensitive to $\delta_{12}^Q$; even a small change from $\delta_{12}^Q=10^{-1.3}$ to $10^{-1.4}$ shortens the PQ-breaking epoch enough to substantially suppress the baryon asymmetry generated during the PQ-bottleneck era. This is because of the exponential sensitivity of the production rate, Eq.~\eqref{eq:LHNbaryonrate}, to $m_1/T$. For a $\delta_{12}^{Q}$ even slightly smaller than $10^{-1.3}$, the cancellation becomes ineffective, and baryon isocurvature is not enhanced.

We can also understand why isocurvature is essentially independent of $\delta_{12}^{Q}$ in the RPV case, see Fig.~\ref{fig:scanMphiDeltaRPV}. The mixing rate controlled by $\delta_{12}^{Q}$ is primarily a bottleneck at late times, after the $B-L$ asymmetry has been established in the RPV case.  One might think that for small enough values of $\delta_{12}^{Q}$, $\Gamma_{\rm mix}$ could become a bottleneck at an earlier time when the $B-L$ asymmetry was still being established, but CKM-induced mixing provides an effective floor for this rate.
As discussed above, only for the very largest values of $m_\phi \gtrsim 10^5$ GeV shown, can $\Gamma_{\rm mix}$ be small enough to provide the alternate bottleneck ordering $\Gamma_{\rm color} \to \Gamma_{\rm mix}\to \Gamma_{\cancel{\mathrm{PQ}},A\text{-term}}$ at early times, so isocurvature increases slightly as $\delta_{12}^Q$ decreases below $10^{-2}$.  Then it stays constant because of the CKM floor at $\delta_{12}^Q  \sim 10^{-2.2}$.    

\subsubsection{Dependence on $\mu$, $A$, and $\epsilon$}
\label{sec:mudep}

\begin{figure}
\includegraphics[width=0.495\textwidth]{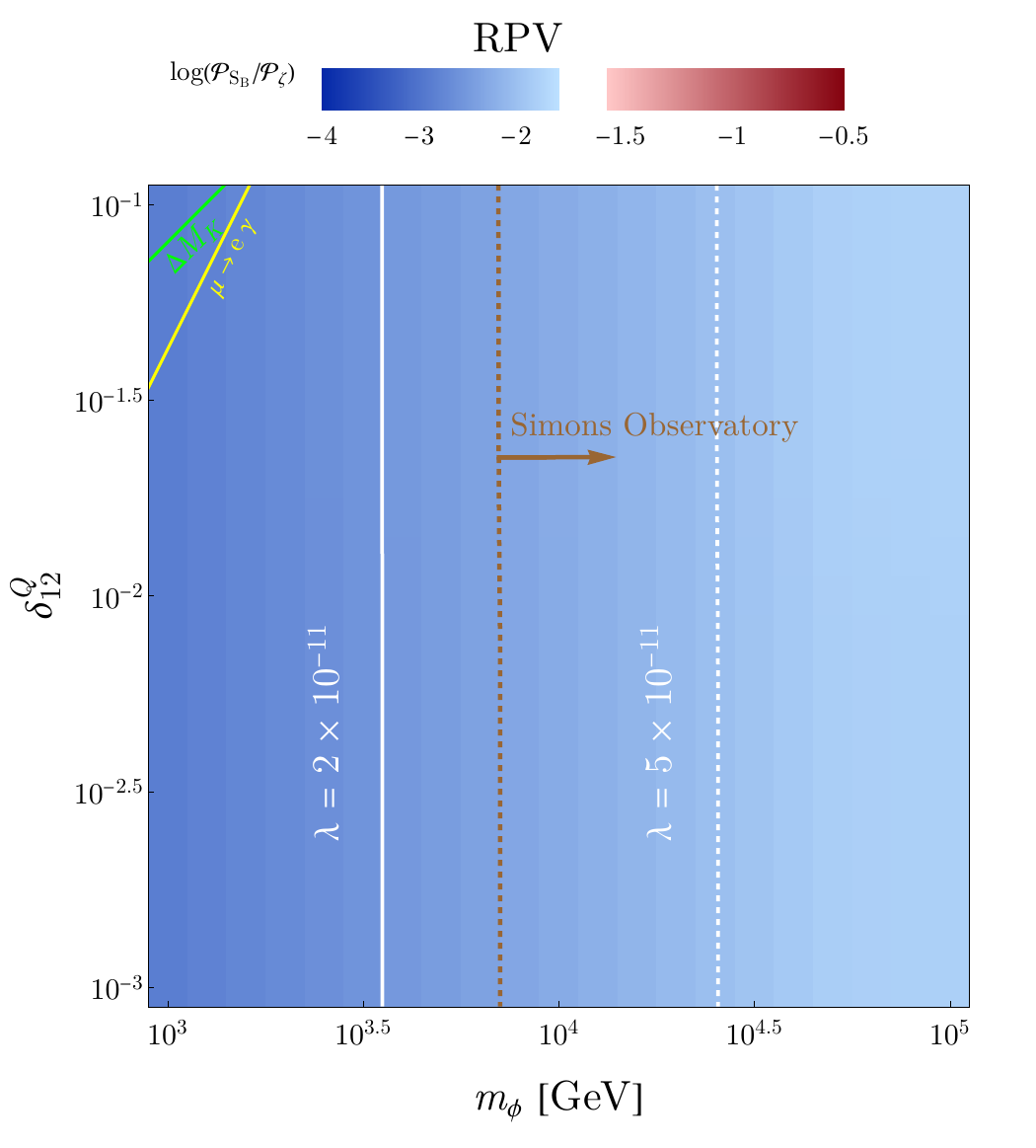}
\includegraphics[width=0.495\textwidth]{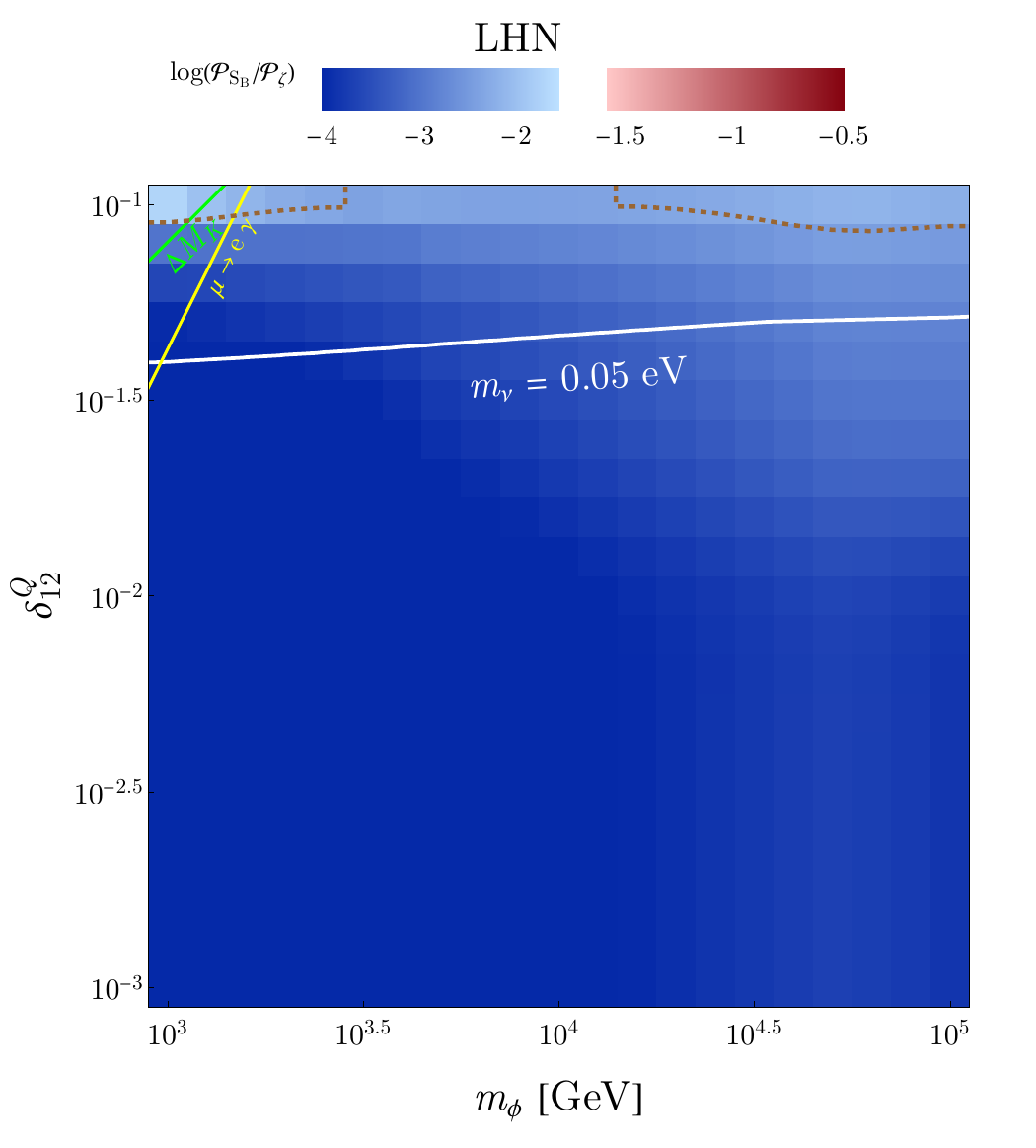}
    \caption{Baryon isocurvature perturbations, $\log_{10}{({\mathcal P}_{S_B}/{\mathcal P}_{\zeta}})$ in the $m_{\phi}$--$\delta_{12}^Q$ plane for a small $A$-term (10$A$=$\mu$=$m_{0}$) for the RPV (left) and the LHN case (right). 
    All points are consistent with the bound from Planck, Eq.~(\ref{eq:PlanckISO}), and so are shown in shades of blue;  points in conflict would have been shown in shades of red. The brown dashed lines mark the parameter space whose baryon isocurvature can be probed by the Simons Observatory~\cite{SimonsObservatory:2025wwn}. 
   In the left panel, contours of the RPV coupling necessary to reproduce the observed baryon asymmetry are shown as vertical white lines. In the right panel, above the $m_{\nu}=0.05\;{\rm eV}$ contour, the neutrino mass can be explained via the right-handed neutrino responsible for the baryon asymmetry.  Below the $m_{\nu}=0.05\;{\rm eV}$ contour, an additional contribution to the neutrino masses is necessary. In each panel at the upper left, lines are shown that correspond to limits on ${\rm Re}(\delta_{12})$ from $\Delta M_{K}$~\cite{ParticleDataGroup:2026mpi} (green) and $\mu \rightarrow e \gamma$~\cite{MEGII:2025gzr} (yellow, under the assumption that $\delta^L= \delta^Q$).} 
\label{fig:smallA}
\end{figure}

In Figs.~\ref{fig:scanMphiDeltaRPV} and \ref{fig:scanMphiDeltaNeutrino}, we assumed $\mu = A = B = m_0$ for simplicity. Because the various washout rates are sensitive to different combinations of these parameters, the size of the baryon isocurvature is sensitive to this choice.  To demonstrate the sensitivity, in Fig.~\ref{fig:smallA}, we take $\mu=10A=B=m_0$, and show the isocurvature for RPV (left panel) and LHN (right panel). The smaller $A$-term directly suppresses the related PQ-breaking rate, Eq.~\eqref{eqn:FVAterm}, while leaving the other PQ-breaking rates unchanged. This has the effect of delaying the onset of washout and  extending the initial stage of the scaling regime (where the $A$-term rate is the bottleneck).  This  suppresses baryon isocurvature perturbations in both scenarios, RPV and LHN.  For this small $A$-term case, the entire parameter space  satisfies the current isocurvature constraint, and only part of the space (marked by the dashed brown curve) will be accessible at the Simons Observatory.
For the LHN case, because baryon number generation is exponentially suppressed at large $\phi$ and the late-time PQ breaking rate (which is independent of $A$, and effectively controls the length of the baryon generation epoch) remains the same,
the $m_\nu=0.05\;{\rm eV}$ contour remains similar to that of $\mu=A=B=m_0$.

\begin{figure}
\includegraphics[width=0.495\textwidth]{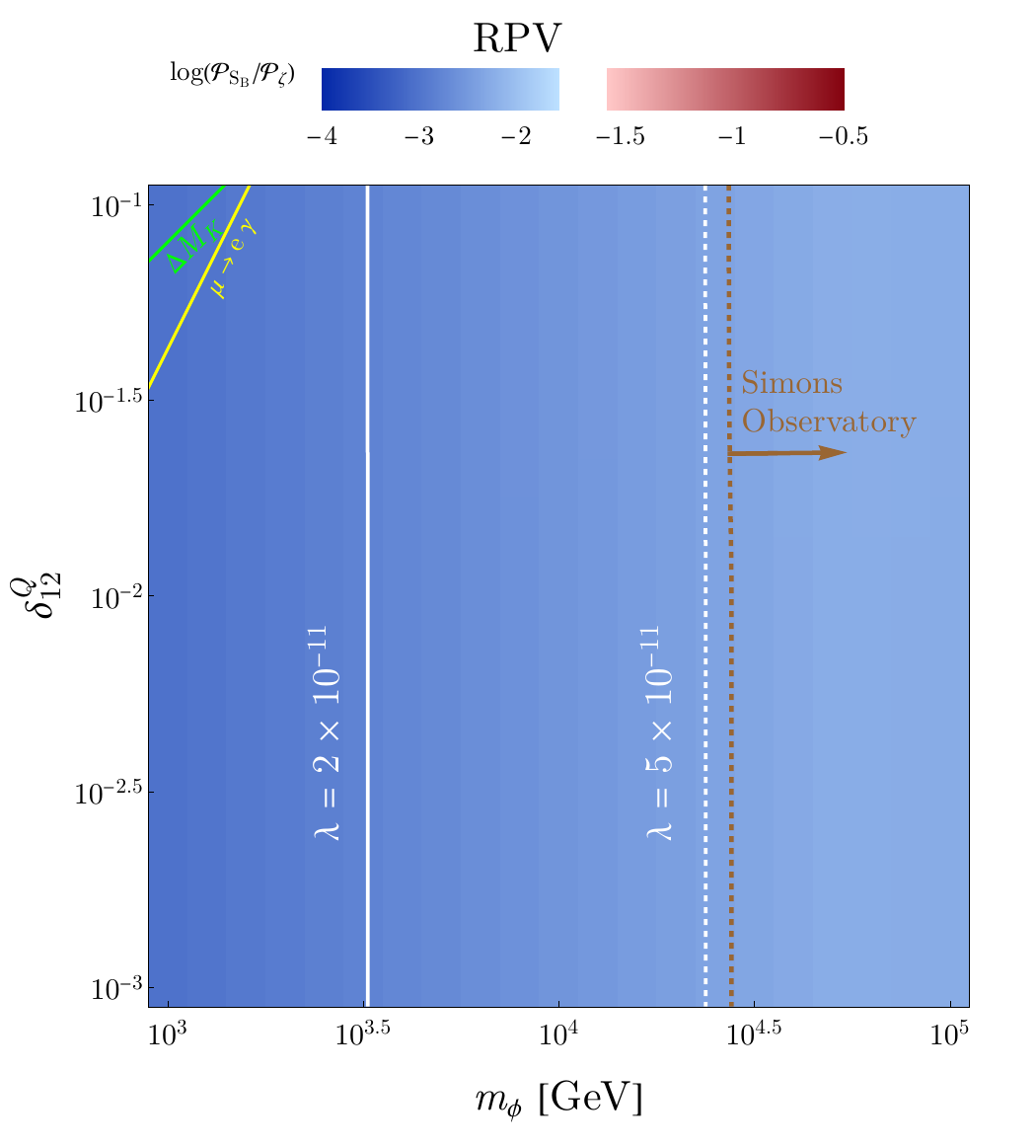}
\includegraphics[width=0.495\textwidth]{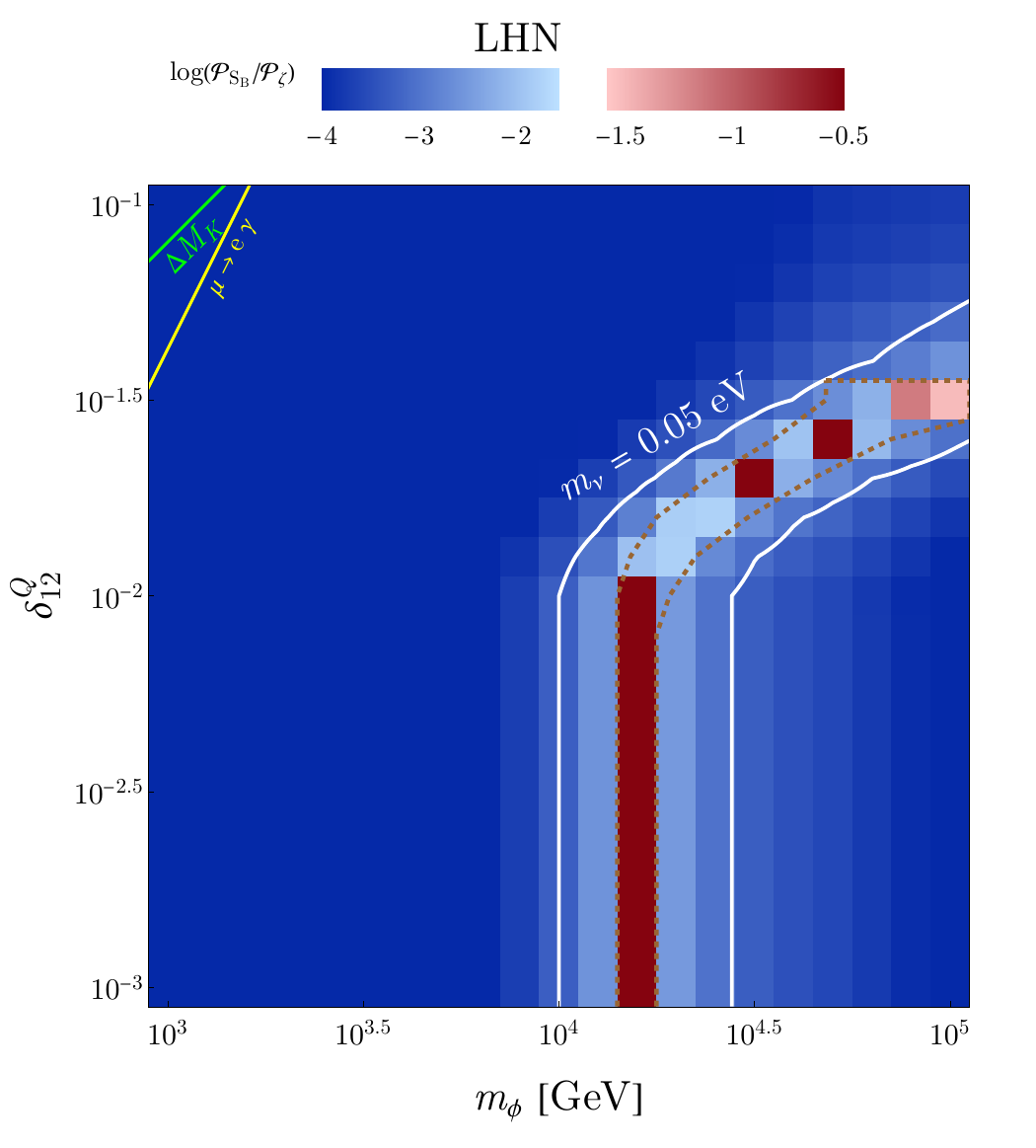}
    \caption{Baryon isocurvature perturbations  $\log_{10}{({\mathcal P}_{S_B}/{\mathcal P}_{\zeta}})$ in the $m_{\phi}$--$\delta_{12}^Q$ plane for a small $\mu$-term (10$\mu$=$A$=$m_{0}$) for the RPV (left) and LHN (right) cases. Brown dashed lines mark the parameter space where baryon isocurvature can be probed by the Simons Observatory~\cite{SimonsObservatory:2025wwn}. In the right panel,  between the $m_{\nu}=0.05\;{\rm eV}$ contours, the full neutrino mass can be explained; outside, an additional contribution to the neutrino masses is necessary. See Fig.~\ref{fig:smallA} caption for additional details.
    }
\label{fig:smallmu}
\end{figure}

Next, we consider the sensitivity to the $\mu$ parameter.  In Fig.~\ref{fig:smallmu} we take $10\mu = A = B = m_0$.  The smaller $\mu$ value suppresses $\Gamma_{\rm PQ}$ and delays the washout. Entropy begins to be produced when PQ-breaking is the bottleneck process (in this case PQ-breaking is dominated by the $A$-term, Eq.~\eqref{eqn:FVAterm}). As a result, a smaller $\mu$ lengthens the duration of the scaling regime, and therefore baryon isocurvature perturbations are  suppressed. Indeed, for RPV, the entire parameter space shown in Fig.~\ref{fig:smallmu} is  allowed by the present isocurvature constraint. The region accessible at the Simons Observatory is again marked with a brown line.  For LHN, as discussed earlier, there can be a cancellation between the baryon asymmetry produced during the era when PQ-breaking is the bottleneck process and that produced when mixing is the bottleneck process (because the relation between $\mu_{H_{u}}$ and $\mu_{\phi}$ takes opposite sign in the two epochs).   As a consequence of the interplay between the reduced PQ-breaking rate (Eq.~\eqref{eq:PQHeavy}) and the mixing rate, in the small $\mu$ case, cancellation of the baryon asymmetry occurs for a smaller $\delta_{12}^Q$ than in the $\mu = m_0$ case.  When the cancellation is extreme, baryon isocurvature perturbations become too large.
In this small $\mu$ case, we find that avoiding overproduction of the baryon asymmetry in fact requires at least some such cancellation between the contributions generated during the PQ-bottleneck and the mixing-bottleneck epochs. In Fig.~\ref{fig:smallmu}, above and to the left of the upper $m_\nu= 0.05\;{\rm eV}$ contour, PQ-breaking remains the bottleneck until the end of the washout.  No cancellation occurs, and so the baryon asymmetry is overproduced if $y_N$ is set by the observed lower bound of the neutrino mass while satisfying the BBN bound. Below the lower $m_\nu= 0.05\;{\rm eV}$ contour, the contribution from the PQ-bottleneck regime is negligible, and the too-large mixing-bottleneck era baryon asymmetry remains uncanceled. Interior to the contours, the two contributions partially cancel; this allows the observed baryon asymmetry to be reproduced consistently while explaining the neutrino mass. The contour becomes vertical at small $\delta_{12}^Q$. This indicates that mixing is determined by processes that involve CKM mixing, making $\Gamma_{\rm mix}$  independent of $\delta_{12}^Q$.

We now return to a discussion of the effect of $\epsilon$ on washout. In what follows we discuss the scenario where $T_{\rm th}$ is determined by the hybrid scenario, where thermalization is initiated by gauge interactions but completed by Yukawa interactions (above the black line in Fig.~\ref{fig:Thermalization}). For small $\epsilon$,  Eqs.~\eqref{eq:scaling_gauge}, \eqref{eq:hybridcomplete}, and \eqref{eq:Tdom2} show $T_{\rm dom2} \propto \epsilon^{1/2}$ and $\phi_{\rm dom2}\propto \epsilon$, respectively. As a result, the color-breaking rate $\Gamma_{\rm color} \propto T^{7}/\phi^{6}$ in Eq.~\eqref{eqn:colorRate} scales as $\epsilon^{-5/2}$ at $T=T_{\rm dom2}$, which is relevant at the initial stage of the washout. So, for smaller $\epsilon$, the color-breaking rate increases at the beginning of the washout, leading to a shorter period where $\Gamma_{\rm color}$ is the  bottleneck. This leads to a longer scaling regime (in which $\Gamma_{\cancel{\mathrm{PQ}},A\text{-term}}$ is the bottleneck), thereby suppressing the isocurvature. Conversely, larger values of $\epsilon$ would give enhanced isocurvature relative to our benchmark of $\epsilon=0.2$.  For example, for $\epsilon =0.5$ several benchmarks allowed for $\epsilon=0.2$ would be excluded by isocurvature constraints. 
This includes the benchmark \hyperref[fig:BmLmphi_3p4_delta_m1p2]{$\circled{7}$} for the LHN case, i.e., $m_\phi = 10^{3.4}\;{\rm GeV},\;\delta_{12}^Q=10^{-1.2}$, and $m_\phi = 10^{3.4}\;{\rm GeV}$ for all $\delta_{12}^Q$ in the RPV case (for $\mu=A=m_0$).

\section{Dark Matter}
\label{sec:DarkMatter}

In this section, we discuss DM production in our setup, paying particular attention to DM isocurvature perturbations and the bounds that arise from not disturbing  BBN.

Before discussing possible DM production mechanisms for each baryon generation case, i.e., RPV and LHN, we first comment on a possible constraint applicable to both cases arising from the possible generation of DM isocurvature perturbations. If the DM is the LSP, it can be produced from the decay of  gravitinos that originate from the thermal bath at high temperatures, prior to the curvaton dynamics discussed in this work. However, such LSPs would have isocurvature perturbations because they have a source distinct from the curvaton.  Therefore, LSPs produced in this way should be a subdominant component of DM. Assuming that the LSP is stable, this component of the LSP abundance is given by 
\begin{equation}
\label{eq:gravitino abundance}
    \frac{\rho_{\rm LSP,UV}}{s} \simeq 3 \times 10^{-6} {\rm \; eV} \left(\frac{m_{\rm LSP}}{1~{\rm TeV}}\right)\left(\frac{T_{\rm RH}}{10^{11}~{\rm GeV}}\right) \max\left( 1, \frac{m_{1/2}^2}{m_{3/2}^2}\right) \frac{T_{\rm WO}/T_{\rm dom1}}{10^{-6}},
\end{equation}
where $T_{\rm RH}$ is the reheat temperature following inflation, $T_{\rm WO}$ is the temperature at washout, and $T_{\rm dom1}$ is the temperature at which the energy density of the radial mode comes to dominate, see Sec.~\ref{sec:Outline}.
To find this expression, we modified the result in Ref.~\cite{Kawasaki:2008qe} to account for production of gravitinos solely by the scattering involving winos; in our scenario, gluinos and binos are heavy at high temperatures and so do not contribute. The expression also accounts for the dilution of gravitinos by the washout of $\phi$. $T_{\rm dom1}$ is given by Eq.~\eqref{eq:Tdom1} and $T_{\rm WO}={\mathcal O}(1-10)m_\phi$ in the viable parameter space.
Unless $m_{1/2} \gg m_{3/2}$ or $T_{\rm RH} \gg 10^{11}$ GeV, the resultant dark matter abundance that originates in this way is much smaller than the observed dark matter density $\rho_{\rm DM}/s \simeq 0.4$ eV.%
\footnote{
It may appear that the model requires a narrow range of $T_{\rm RH}$ around $10^{11}$ GeV if $m_{3/2}\ll m_{1/2}$, so that $T_{\rm RH} > T_{\rm osc}$ but the bound from Eq.~(\ref{eq:gravitino abundance}) is satisfied. However, we have found that the energy density of the radial direction typically comes to dominate prior to thermalization in any case, so our analysis is also applicable to $T_{\rm RH} < T_{\rm osc}$ as long as successful thermalization of the radial mode occurs after it comes to dominate.}
So these potentially dangerous dark-matter isocurvature perturbations are suppressed. 

In the following, we discuss DM candidates and their production mechanisms for RPV and LHN, and how the BBN bounds on supersymmetric relics can be avoided.
 
\subsection{Dark matter for baryogenesis from RPV}
\begin{itemize}
    \item{{\bf Lightest neutralino.}
    In this setup, the lightest neutralino has a too-short lifetime because of the RPV responsible for the generation of the baryon asymmetry. Hence, it cannot be the dark matter.  However, neutralino decays could still be of cosmological importance.   Neutralino decays must not disturb BBN; we discuss this constraint in detail below when we consider other DM candidates.

\item{{\bf Gravitino}.} 
    Even in the presence of RPV couplings, if sufficiently long-lived, the gravitino can be dark matter.  If the gravitino is the LSP, it will decay into three quarks with a rate 
    \begin{equation}
         \Gamma_{\tilde G\rightarrow qqq} = \frac{1}{1024 \pi^3}\frac{\lambda^2 m_{3/2}^7}{M_{\rm pl}^2m_0^4} \simeq (10^{32} ~{\rm sec})^{-1} \left(\frac{\lambda}{10^{-11}}\right)^2 \left(\frac{m_{3/2}}{{\rm TeV}}\right)^7 \left(\frac{3~{\rm TeV}}{m_0}\right)^4. 
    \end{equation}
    This lifetime is not only longer than the age of the Universe but also satisfies the gamma-ray constraints, see, e.g., Ref.~\cite{Cohen:2016uyg}, which require that only a tiny fraction of the dark matter be decaying today, so the gravitino can be long-lived enough to be the dark matter.  It remains to understand whether gravitinos can be produced in the proper abundance, and whether the decays of the other superpartners cause any cosmological difficulty.
    Gravitinos may be produced by the decay of the lightest of the MSSM particles, which we will refer to as the Lightest Observable Supersymmetric Particle (LOSP). If the LOSP decays  dominantly into gravitinos, such decays would occur after BBN begins, and they would potentially be dangerous. To avoid this BBN constraint, we consider the case where the LOSP decays dominantly into SM particles via the RPV-coupling prior to the onset of BBN. This implies that the branching into gravitinos is small; only a small fraction of the LOSP decays result in gravitinos.   Thus, the abundance of the LOSP prior to decay must be much larger than the DM abundance. This is naturally realized if the bino is the LOSP.  Its freeze-out abundance before decay is, see, e.g., Ref.~\cite{Arkani-Hamed:2006wnf},
    \begin{equation}
        \frac{\rho_{\tilde{B}}}{s} \simeq 5\times 10^3~{\rm eV} \left(\frac{4~{\rm TeV}}{m_{\tilde B}}\right)^2 \left(\frac{m_{\tilde{\bar{e}}}}{20~{\rm TeV}}\right)^4,
    \end{equation}
    where we assume that the annihilation by a right-handed selectron dominates.
    The bino can decay dominantly into SM particles with a rate
    \begin{equation}
    \label{eq:bino decay RPV}
        \Gamma_{\tilde B\rightarrow q q q} = \frac{1}{1024\pi^3}\frac{g_1^2\lambda^2 m_{\tilde B}^5}{m_{\tilde{q}}^4} \simeq (0.2~{\rm sec})^{-1}
        \left(\frac{10~{\rm TeV}}{m_{\tilde{q}}}\right)^4 \left(\frac{m_{\tilde B}}{4~{\rm TeV}}\right)^5
        \left(\frac{\lambda}{10^{-10}}\right)^2,
    \end{equation}
    and the decay of the bino into SM particles can indeed occur before the BBN begins.
    The subdominant decay rate of the bino into the gravitino and an SM particle (responsible for the generation of the gravitino dark matter) is 
    \begin{equation}
         \Gamma_{\tilde{B}\rightarrow \tilde{G} \gamma/Z}
    = \frac{1}{48\pi}\frac{m_{\tilde{B}}^5}{M_{\rm pl}^2 m_{3/2}^2}.
    \end{equation}
    The resulting abundance of gravitinos is
    \begin{equation}
    \label{eq:gravfromLOSP}
        \frac{\rho_{\tilde{G}}}{s}= \frac{\rho_{\tilde{B}}}{s} \frac{ \Gamma_{\tilde{B}\rightarrow \tilde{G} \gamma/Z}}{\Gamma_{\tilde B\rightarrow q q q}} \frac{m_{3/2}}{m_{\tilde{B}}} \simeq 0.5~{\rm eV } \left(\frac{m_{\tilde{q}}}{10~{\rm TeV}}\right)^4 \left(\frac{m_{\tilde{\bar{e}}}}{20~{\rm TeV}}\right)^4  \left(\frac{4~{\rm TeV}}{m_{\tilde B}}\right)^3 \frac{1~{\rm TeV}}{m_{3/2}} \left(\frac{10^{-10}}{\lambda }\right)^2.
    \end{equation}
    For scalar masses of ${\mathcal O(10)}$ TeV, the observed DM abundance can be explained.  The gravitino abundance directly from reheating must be subdominant, see
    discussion above Eq.~(\ref{eq:gravitino abundance}), which is satisfied as long as the reheat temperature is not too large.
    }
    \item{\bf DM from another sector.}
    It is possible that neither the LOSP nor the gravitino is the dominant component of DM. Below, we will explicitly discuss the possibility of a QCD axion~\cite{Peccei:1977hh,Peccei:1977ur,Weinberg:1977ma,Wilczek:1977pj}.

    First, however, we note that even if the lightest neutralino or the gravitino is not the dark matter, we must make sure that they do not cause any cosmological difficulty.  In particular, decays of superpartners would still be subject to the BBN constraint. This BBN constraint can be satisfied as long as RPV-induced decays are sufficiently rapid. For soft masses  ${\mathcal O(10)}$ TeV, even if a neutralino is the LOSP, it can decay before the BBN begins; see Eq.~\eqref{eq:bino decay RPV}. 
    If a neutralino LOSP lifetime is too long,
    the LOSP could instead be, e.g., a squark or slepton, in which case the two-body RPV-induced decay can easily avoid the BBN constraint. When the gravitino is not the LSP, 
     the gravitino abundance corresponding to Eq.~\eqref{eq:gravitino abundance} (with $m_{\rm LSP}$ interpreted as the gravitino mass), is sufficiently small that there is no BBN constraint. In this scenario, the soft mass scale may be ${\mathcal O(1)}$ TeV.

We now discuss the possibility of axion dark matter in the context of our scenario.
As long as the axion abundance is determined by dynamics after the radiation starts to follow the scaling law, dark matter isocurvature perturbations are suppressed. This would be the case for the standard misalignment mechanism~\cite{Preskill:1982cy,Abbott:1982af,Dine:1982ah}. 
As we will see, however, for the DFSZ model~\cite{Dine:1981rt,Zhitnitsky:1980tq} the dynamics before the washout completes affects the axion abundance from  misalignment, and so dark matter isocurvature can be an issue.
Additionally, because our setup is supersymmetric, when the QCD axion is introduced, the model may be subject to extra constraints from the axino and saxion, unless supersymmetry and the PQ symmetry are spontaneously broken simultaneously, in which case the axino can be much heavier than MSSM particles~\cite{Carpenter:2009zs,Carpenter:2009sw,Higaki:2011bz,Harigaya:2015soa,Harigaya:2017dgd}.

We first discuss the axino in a KSVZ axion model~\cite{Kim:1979if,Shifman:1979if}. If the axino mass is of the same order as the MSSM masses but is larger than the gaugino mass, the axino will decay into a gaugino and a gauge boson around a temperature
\begin{equation}
\label{eq:Tdec_KSVZ}
    T_{\rm decay} \simeq 1 ~{\rm GeV} \frac{10^{12}\; {\rm GeV}}{f_a} \left(\frac{m_{\tilde{a}}}{10~{\rm TeV}}\right)^{3/2},
\end{equation}
well before BBN. LSPs produced in the decay of the axino will eventually decay via RPV, and so will not be subject to any overclosure bounds. So, such an axino is safe from additional constraints, and the QCD axion can be dark matter in the RPV case. 

If the axino is lighter than MSSM particles, it can be cosmologically stable despite the RPV. Axinos are kept in equilibrium with the bath through scattering with gauginos and gauge bosons until the Universe cools down to the temperature of
\begin{equation}
    T_{\rm decouple} \sim 10^{11}~{\rm GeV} \left(\frac{f_a}{10^{12}~{\rm GeV}}\right)^2,
\end{equation}
which is higher than $T_{\rm dom1}$ for $f_a$ such that the misalignment mechanism can explain the observed dark matter density.
After the entropy production from the washout, the axino abundance is
\begin{equation}
    \frac{\rho_{\tilde{a}}}{s} \simeq  0.002 {\rm \, eV} \frac{m_{\tilde{a}}}{\rm MeV} \frac{T_{\rm WO}/T_{\rm dom1}}{10^{-6}}. 
\end{equation}
Because these axinos are produced before the entropy production by $\phi$, they have isocurvature perturbations, which are too large unless the axino mass is $\mathcal O({\rm MeV})$.
Such a light axino is difficult to achieve in gravity mediation.

Saxions decouple from the bath around $T_{\rm decouple}$ and are diluted by $\phi$. The resultant abundance is
\begin{equation}
    \frac{\rho_{S,{\rm th}}}{s} \sim 10^{-4}~{\rm GeV}\frac{m_S}{10\; {\rm TeV}} \frac{T_{\rm WO}/T_{\rm dom1}}{10^{-6}}.
\end{equation}
They are also produced by misalignment. Assuming that the saxion starts oscillations when $m_S\sim H$ with an initial amplitude $f_a$,
\begin{equation}
\label{eq:rhoS_mis}
     \frac{\rho_{S,{\rm mis}}}{s} \sim 10^{-10}~{\rm GeV} \left(\frac{m_S}{10 \;{\rm TeV}}\right)^{1/2} \left(\frac{f_a}{10^{12}\;{\rm GeV}}\right)^2 \frac{T_{\rm WO}/T_{\rm dom1}}{10^{-6}}.
\end{equation}
Note that the thermal production dominates over the misalignment production.
These saxions decay into a pair of axions around a temperature
\begin{equation}
    T\sim \sqrt{\frac{m_S^3}{8 \pi f_a^2}\MPl} \sim 100~{\rm GeV}  \frac{10^{12}\; {\rm GeV}}{f_a} \left(\frac{m_S}{10~{\rm TeV}}\right)^{3/2},
\end{equation}
which is before the saxions dominate the Universe and hence the resultant dark radiation abundance is sufficiently small. If the axino is lighter than the saxion, axinos are also produced from saxions around the same temperature, but the axinos decay into the LSP that decays via RPV. 

In the DFSZ model, the chiral superfield $S$ containing the axion couples directly to the Higgs fields in the superpotential via
\begin{equation}
        W \ni y S H_{u} H_{d}.
\end{equation}
Here, the Yukawa coupling $y$ is related to the $\mu$-term via $y = \sqrt{2}\mu/(3f_{a})$, where the factor of $1/3$ comes from the domain wall number.
Because the coupling arises at tree level, if the axino is heavier than the LOSP, it can decay at a higher temperature than that given by Eq.~\eqref{eq:Tdec_KSVZ} and is safe from both the BBN and overclosure bounds. When it is lighter, it can be a dark-matter candidate.
A tiny $y$  indicates that the axino will be produced via freeze-in (e.g., decays of Higgsinos) with a rate 
\begin{equation}
\label{eq:HiggsinoToAxino}
\Gamma(\tilde{H} \rightarrow h \tilde{a}) \simeq \frac{y^2}{ 8 \pi} \mu.
\end{equation}
This would result in an axino abundance 
    \begin{equation}        \label{eq:axinoAbundance}
    \frac{\rho_{\tilde{a}}}{s}= m_{\tilde{a}} 
    \times \frac{n_{\tilde{H}}}{s} \left(\frac{\Gamma}{H}\right)_{T\sim \mu}.
    \end{equation}
The observed DM abundance can be reproduced for
 \begin{equation}
  m_{\tilde{a}} = 3 {\rm \, GeV} \left(\frac{f_a}{10^{13} {\rm \, GeV}}\right)^2 \left (\frac{100{\rm \,  GeV}}{\mu}\right).
\end{equation}
In certain models of PQ-symmetry breaking, the axino mass is generated only by quantum corrections and can be ${\mathcal O}(0.1-1)$ GeV, even in gravity mediation~\cite{Moxhay:1984am}. In this case, the axino is also a viable dark-matter candidate.
Also, an axino of this mass evades constraints on warm DM. 

If the axino is sufficiently lighter than the proton, the exotic proton decay channel $p \rightarrow K^{+} \tilde{a}$ opens~\cite{Choi:1996nk}.    The axino is invisible, so a limit from 
Super-Kamiokande  on $\tau(p \rightarrow K^{+} \nu) >  5.9\times10^{33}$ yrs (90\% CL) \cite{Super-Kamiokande:2014otb} can apply to this case.%
\footnote{If the axino mass is only slightly below $m_{p} -m_{K}$,  the decay would be phase-space suppressed, and its modified kinematics could change the search efficiency. However, since Super-Kamiokande looks at Cherenkov light arising from muons produced in the decay of the kaons, the latter effect is somewhat mitigated.  In Eq.~\eqref{eq:lambda112}, we quote numbers for $m_{\tilde{a}}\ll$ GeV, bearing in mind that we would expect them to change slightly for $m_{\tilde{a}} \sim 100$~MeV.}
Using the relevant hadronic matrix element calculated on the lattice~\cite{Yoo:2021gql}, we can recast the bound as a limit on $\lambda_{112}$
    \begin{equation}
    \label{eq:lambda112}
\lambda_{112} < 
    4\times 10^{-12}
\left(
\frac{5.9\times 10^{33} {\; \rm yr} }{\tau_p}
\right)^{1/2}
\left(\frac{f_{a}}{10^{12}\;{\rm GeV}}
\right) 
\left(\frac{m_{0}}{\rm TeV}
\right)^2.
    \end{equation}
 
Comparing this bound with Fig.~\ref{fig:scanMphiDeltaRPV}, we find that it is violated for $m_0 \lesssim 3$ TeV if $\lambda = \lambda_{112}$. We can, for example, take $\lambda = \lambda_{123}$ to evade this bound.

Saxions are produced by misalignment and also by freeze-in from the Higgsino. The saxion has a smaller abundance than that in the KSVZ model and does not overproduce axions.
If the axino is heavier than the saxion, it is not produced by the decay of the saxion. If lighter, its mass should be ${\cal O}(0.1-1)$ GeV as described above. The axino abundance from the saxion produced by freeze-in is the same as Eq.~\eqref{eq:axinoAbundance}. That from misaligned saxion is Eq.~\eqref{eq:rhoS_mis} times $m_{\tilde{a}}/m_S$ and can be much smaller than the dark matter abundance.

We now explain an additional constraint on the DFSZ scenario in the present setup.  For a DFSZ axion, the washout of the rotation of the flat direction $\phi$ initiates the rotation of the axion in its field space. Because a linear combination of the PQ symmetry and the up-quark chiral symmetry is broken only by the small up-quark Yukawa coupling, the washout discussed in Sec.~\ref{sec:Washout} does not lead to the complete washout of $U(1)$ charge. Instead, when the washout rate for $\phi$ that we have estimated exceeds the Hubble expansion rate~\cite{Domcke:2022wpb}, the charge in $\phi$ is transferred to the rotation of the axion. However, the computations of cosmic perturbations and baryon asymmetry are largely unaffected. This can be understood as follows.  By the time the charge transfer to the axion occurs, the field value of $\phi$ is much smaller than the axion decay constant $f_{a}$. The energy density contained in the axion rotation after the transfer is given by its kinetic energy in field space, $ \dot{\theta}_a^2 f_a^2 \sim n_\phi^2/f_a^2 \sim m_\phi^2 \phi^4/f_a^2 \ll \rho_\phi$, where $\theta_a$ is the axion field normalized by the decay constant.  The (substantial) difference of the energy densities is converted into the radiation density to create entropy. 
The angular velocity of the axion during the transfer is at most $m_\phi (\phi^2/f_a^2) \ll m_\phi$. Because both the energy density and the angular velocity of the axion are negligible, the evolutions of $\phi$, the radiation, and the baryon asymmetry are not substantially affected by the presence of the axion.
The axion rotation can produce axion dark matter via kinetic misalignment~\cite{Co:2019jts,Co:2021rhi,Eroncel:2022vjg,Fasiello:2025ptb,Co:2025jnj,Chathirathas:2026lxz} and acoustic misalignment~\cite{Eroncel:2025qlk,Bodas:2025eca}.

The axion rotation, however, leads to  isocurvature perturbations of the axion field value.
Before the charge density in $\phi$ is washed out $(\Gamma_{\rm WO} < H)$, the charge density in the axion field is given by
\begin{equation}
    \dot{\theta}_a f_a^2 \simeq \frac{n_\phi}{N_{\rm DW}} \frac{\Gamma_{\rm WO}}{H}.
\end{equation}
Before the radiation follows a scaling law (i.e., the dominant component of the radiation comes from the $\phi$ washout), in the uniform $n_\phi$ density slice, the radiation density has spatial modulations of $\mathcal O(\sqrt{{\cal P}_\zeta})$.  These perturbations modulate $\Gamma_{\rm WO}$ and $\dot{\theta}_a$, and generate perturbations in the axion field. The axion field perturbations generated per Hubble time {\it outside the horizon} are%
\footnote{
The ${\mathcal O}(1)$ coefficient in the last expression follows from the dependence of $\Gamma_{\rm WO}$ on $T$. For $\Gamma_{\rm WO}\propto T^q$, the coefficient is $q$. For color exchange, $q=7$, and the lower bound on $f_a$ strengthens by $7^{2/2.81}\simeq 4$.  
}
\begin{equation}
    \delta \theta \simeq
    \frac{n_\phi \Gamma_{\rm WO}}{N_{\rm DW}f_a^2 H^2 } \frac{\delta\Gamma_{\rm WO}}{\Gamma_{\rm WO}} 
    \sim \frac{n_\phi \Gamma_{\rm WO}}{N_{\rm DW}f_a^2 H^2} \zeta. 
    \label{eq:axionISO}
\end{equation}
Because $\Gamma_{\rm WO}$ becomes larger at later times, $\delta \theta$ is dominantly produced at the latest time possible, i.e., up until the beginning of the scaling law, after which $\delta \theta$ is not generated. Using $\rho_\gamma \sim \rho_\phi \Gamma_{\rm WO}/H$, we obtain 
\begin{equation}
    \delta \theta \simeq \frac{\phi \MPl}{N_{\rm DW} f_a^2} \frac{\rho_\gamma}{\rho_\phi} \zeta =4   \zeta \times \frac{6}{N_{\rm DW}}\frac{\phi_2}{10^7~{\rm GeV}} \frac{\rho_{\gamma,2}/\rho_{\phi,2}}{0.01} \left(\frac{10^{11}~{\rm GeV}}{f_a}\right)^2 ,  
\end{equation}
where $\phi_2$, $\rho_{\gamma,2}$, and $\rho_{\phi,2}$ are evaluated at the beginning of the scaling law.
The axion dark matter abundance from the misalignment mechanism is
\begin{equation}
    \frac{\rho_a}{\rho_{\rm DM}} \simeq 0.1 \theta_{\rm mis}^2 \left(\frac{f_a}{10^{11}~{\rm GeV}}\right)^{1.19}
\end{equation}
The resultant dark matter isocurvature perturbation is
\begin{align}
  {\cal P}_S & =  \vev{\left(\frac{\delta \rho_a}{\rho_{\rm DM}}\right)^2}\simeq 0.02 {\cal P}_\zeta \left(\frac{10^{12}~{\rm GeV}} {f_a}\right)^{1.62} \left(\frac{\phi_2}{10^7~{\rm GeV}}\right)^2 \left( \frac{\rho_{\gamma,2}/\rho_{\phi,2}}{0.01}\right)^2 \left(\frac{6}{N_{\rm DW}}\right)^2 \theta_{\rm mis}^2 \nonumber \\
  & \simeq 0.01 {\cal P}_\zeta \left(\frac{10^{12}~{\rm GeV}} {f_a}\right)^{2.81} \left(\frac{\phi_2}{10^7~{\rm GeV}}\right)^2 \left( \frac{\rho_{\gamma,2}/\rho_{\phi,2}}{0.01}\right)^2 \left(\frac{6}{N_{\rm DW}}\right)^2,
\end{align}
where in the second line we determined the misalignment angle so that the observed dark matter density is explained. In Fig.~\ref{fig:DFSZfalowerbound}, we show the lower bound on $f_a$ as a function of $m_\phi$.%
\footnote{Depending on the sign of $\theta_{\rm mis}$, the dark matter isocurvature perturbation can have the opposite sign to baryon isocurvature perturbations to realize so-called compensated isocurvature perturbations~\cite{Holder:2009gd,Gordon:2009wx}. Relaxing the constraint on the parameter space by compensation requires fine-tuning, and we do not pursue this possibility.}
We display bounds for different choices of $A$ and $\mu$. Smaller $A$ or $\mu$ terms suppress the washout rate, which suppresses $\delta \theta$ and weakens the bound, see Eq.~(\ref{eq:axionISO}). The isocurvature bound is avoided for $f_a \gtrsim 10^{11-13}$ GeV.

\begin{figure}[!t]    
\includegraphics[width=0.65\textwidth]{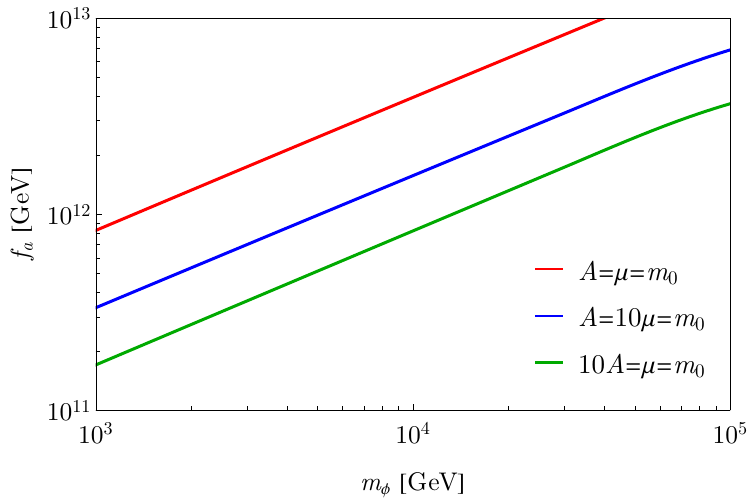}
    \caption{Lower bound on the axion decay constant $f_a$ as a function of $m_{\phi}$ in the DFSZ scenario arising from potential axion DM isocurvature. Curves are shown for different relationships between the scalar soft masses and the $A$ and $\mu$ terms, whose values impact washout. Similar constraints apply to the KSVZ model if the axion couples to the $SU(2)_L$ gauge bosons, see text for details. }
\label{fig:DFSZfalowerbound}
\end{figure}

In the KSVZ model, on the other hand, the PQ symmetry of the QCD axion has nothing to do with the PQ symmetry associated with the vanishing $\mu$ term, and the rotation of $\phi$ can be washed out without inducing axion rotation. So, the KSVZ axion is not necessarily subject to the extra isocurvature constraint.
However, if the KSVZ axion also couples to the $SU(2)_L$ gauge boson, washout of the $B+L$ charge of $\phi$ by the electroweak sphaleron process will induce rotation in the axion field, in which case the KSVZ axion is also subject to a constraint similar to   Fig.~\ref{fig:DFSZfalowerbound}.

\end{itemize}

\subsection{Dark matter for baryogenesis from LHN}
\begin{itemize}
    \item{{\bf Lightest neutralino.}
    Unlike the RPV case, in the LHN case the neutralino can be stable, and in principle, can be a dark matter candidate. As discussed above, 
    to avoid the BBN bound that comes from the UV-produced gravitinos discussed in Eq.~\eqref{eq:gravitino abundance}, the lifetime of the gravitino should be shorter than 100 sec~\cite{Kawasaki:2017bqm}, which requires $m_{3/2}>10$ TeV. 
    There exists a viable parameter space with $\mu =1$ TeV as discussed in Sec.~\ref{sec:baryoniso}, for which a Higgsino-like neutralino is a good thermal dark matter candidate~\cite{Olive:1990qm,Cirelli:2005uq}.
    Another possibility would be a wino-like neutralino with $M_2\simeq 3$ TeV~\cite{Hisano:2006nn}, but this possibility is disfavored by indirect detection experiments~\cite{Cohen:2013ama, Fan:2013faa}, unless the Milky Way core size is above 6 kpc~\cite{Safdi:2025sfs}. A bino-like neutralino with coannihilation is also a viable dark matter scenario~\cite{Baer:2005jq,Arkani-Hamed:2006wnf,Harigaya:2014dwa}.
    }
    \item{\bf Gravitino.}
The gravitino can serve as the LSP and a dark matter candidate just as it did in the RPV case.  Here, the idea would be that the RPV would only be responsible for rapid enough decay of the lightest MSSM particle but is not responsible for baryogenesis.  This could be the case if the RPV dominantly coupled to particles other than those participating in the flat direction.

\item{\bf DM from another sector.}
    In the case of the axion dark matter, RPV played a role in helping to avoid BBN (or overclosure) constraints from either the LOSP, axino, or gravitino decays.     
    That could again be the case here, with RPV couplings serving only as a mechanism to induce superpartner decays, but providing a subdominant contribution to the baryon asymmetry. 
    If such RPV couplings are not present, it is possible to evade the BBN and overclosure bounds with a suitably chosen superpartner spectrum, analogous to that discussed above for the {\bf lightest neutralino} dark matter candidate.  This spectrum can satisfy both the BBN bounds and the overclosure bound from Eq.~(\ref{eq:gravitino abundance}), but we must further require that the thermal dark matter abundance be subdominant to the observed value. Furthermore, axino decays to the dark matter will be innocuous if these decays occur prior to the dark matter freeze-out.  This is the case for the DFSZ model and for a light Higgsino in the KSVZ model that produces a subdominant component of the dark matter density.    
\end{itemize}

\section{Conclusion}
\label{sec:conclusion}
We have shown that a flat direction of the MSSM can act as a curvaton, responsible for the generation of the observed cosmological perturbations, via rotational dynamics. This scenario can readily be made consistent with the observed spectral index, and produces non-Gaussianities at an interesting level,  $f_{\rm NL} \sim {\mathcal O}(1)$, potentially observable with observations of large-scale structure~\cite{Alvarez:2014vva, SPHEREx:2014bgr}.  We have shown that the dynamics of this curvaton can also be connected to the generation of the observed matter/antimatter asymmetry.  Because we consider a flat direction that does not carry $B-L$, dynamics to transfer charge from the flat direction to $B-L$ are required.  This can be accomplished either via a small RPV coupling or via dynamics associated with the generation of neutrino masses. The radiation, baryon asymmetry, and fluctuations of the Universe all come from the rotation of the flat direction, and hence baryon isocurvature perturbations can be naturally suppressed below the current CMB constraint. Some of the parameter space predicts baryon isocurvature perturbations observable by near-future CMB observations.

It has long been known that supersymmetry, which is the unique extension of the spacetime symmetry~\cite{Haag:1974qh}, ameliorates the electroweak hierarchy problem, leads to precise gauge coupling unification, can generate the baryon asymmetry through the Affleck-Dine mechanism, and provides a dark matter candidate in the form of the LSP. In this paper, we have shown that supersymmetry can also be the origin of the primordial cosmic perturbations, with the same flat direction that generates the baryon asymmetry acting as the curvaton. Supersymmetry may thus play five distinct roles in our Universe. 

\section*{Acknowledgements}
This work was supported by the Department of Energy grants DE-SC0025611 (RC), DE-SC0009924 (KH), and DE-SC0007859 (AP), by Grant-in-Aid for Scientific Research from the Ministry of Education, Culture, Sports, Science, and Technology (MEXT), Japan (20H01895), and by the World Premier International Research Center Initiative (WPI), MEXT, Japan (Kavli IPMU) (KH). For facilitating portions of this research, RC wishes to acknowledge the Center for Theoretical Underground Physics and Related Areas (CETUP), The Institute for Underground Science at Sanford Underground Research Facility (SURF), and the South Dakota Science and Technology Authority for hospitality and financial support, as well as for providing a stimulating environment. The authors acknowledge the use of OpenAI Codex and Anthropic Claude to assist in improving the numerical stability of differential equation solutions, in final grammar checks, and in finding typographical errors. The authors take full responsibility for the accuracy and integrity of this work.

\appendix

\section{Difficulties in using the radial mode as a curvaton}
\label{app:radial curvaton}

In this paper, we  considered the case where the radiation of the Universe predominantly arises from an angular mode of a complex scalar, and the Affleck-Dine field is uncharged under $B-L$. In this Appendix, we discuss the difficulties that arise in the case where the radial mode contributes to the radiation of the Universe and the Affleck-Dine field is $B-L$ charged. Specifically, we point out that too-large  correlated and uncorrelated baryon isocurvature perturbations are generically produced, generalizing the analysis in~\cite{Hamaguchi:2003dc}.

Consider the case where the following potential terms dominate when the rotation is initiated:
\begin{equation}
    V =  C_1 |\phi|^n + C_2 \left(\phi^k + \phi^{*k}\right), \end{equation}
where $C_1>0$ and $C_2$ are real constants (in principle, dimensionful) and $n$ and $k$ are integers.  The first term preserves the $U(1)$ symmetry under which $\phi$ is charged, while the second term is $U(1)$-breaking. If the second term dominated over the first term when the rotation was initiated, the Affleck-Dine field would become trapped at a large field value. The first term should dominate the dynamics to avoid this trapping. In this limit, when the rotation is initiated, the number density of the radial mode $n_{r}$ (given by its energy density divided by the local mass of $\phi$) is
\begin{equation}
    n_r \propto r_i^{n/2+1},
\end{equation}
where we show only the dependence on the initial radial value $r_i$ and the angular value $\theta_i$ (on which the radial number density does not depend).
On the other hand, since we assume $\phi$ is charged under $B-L$, the amount of $B-L$ charge is proportional to $n_{\phi} \equiv i ( \dot{\phi} \phi^{\ast} - \dot{\phi^{\ast}} \phi)$ and is given by
\begin{equation}
    n_{B-L} \sim \frac{1}{H} \frac{\partial V}{\partial \theta} \propto r_i^{k-n/2+1} \sin(k \theta_i) ,
\end{equation}
where $H \sim \sqrt{d^2V /d r^2} \propto r_i^{n/2-1}$ at the onset of oscillations.
The ratio of the number densities is given by
\begin{equation}
 \frac{n_{B-L}}{n_{r}} \propto r_i^{k-n} \sin(k \theta_i).
\end{equation}
This depends on $r_i$ unless $n = k$; it also depends on $\theta_i$.  As we will see below, this will lead to isocurvature perturbations.

We can compute the yield of the $B-L$ asymmetry that results from the Affleck-Dine field. We find:
\begin{equation}
  Y_{B-L} =\frac{n_{B-L}}{s} = \frac{3}{4}\frac{n_{B-L}}{n_r} \frac{T_{\rm RH}}{m_\phi}.
\end{equation}
Here, $T_{\rm RH}$ is the reheat temperature induced by the radial mode of $\phi$, and $m_\phi$ is the mass of $\phi$ when this reheating occurs. Because $Y_{B-L}$ depends on $r_i$ and $\theta_i$ (through the ratio of $n_{B-L}/n_{r}$),  
fluctuations in their values create
baryon isocurvature perturbations:
\begin{equation}
\label{eqn:baryoniso}
  S_B =  \frac{\delta Y_{B-L}}{Y_{B-L}} = (k-n) \frac{\delta r_i}{r_i} + k \frac{1}{\tan(k \theta_i)} \delta \theta_i.
\end{equation}

These baryon isocurvature perturbations are constrained to be substantially less than the dominant  curvature perturbations.  To find the ratio in this model, we must also relate $\delta r_i$ to the curvature perturbations. 
The yield of the number density of  radial oscillations is
\begin{align}
\label{eqn:Yrscaling}
Y_r \sim \frac{n_r}{T^3} \propto r_i^{-n/4 + 5/2}.
\end{align}
Here we assume that the rotation starts during radiation domination and use $T^4/\MPl^2 \sim H^2 \sim m^2 \sim \partial^2V/\partial r^2$ at the beginning of the rotations.
Armed with this scaling for $Y_r$, we may compute the curvature perturbations by the $\delta N$ formalism \cite{Sasaki:1995aw,Wands:2000dp,Lyth:2004gb}. We assume the Affleck-Dine field dominates the Universe when it decays, so the non-Gaussianity of the curvature perturbations is not too large~\cite{Lyth:2002my}. This requires that the Affleck-Dine field oscillate in a quadratic potential when it decays.   In our $\delta N$ computation, we take the initial slice to be one of uniform temperature well before the Affleck-Dine field dominates the Universe and the final slice to be the slice at which the Affleck-Dine field decays. The number of $e$-foldings between the two slices can be found from
\begin{align}
\rho_{r,\rm decay} = Y_r s_i e^{-3N}m_\phi = \Gamma^2 \MPl^2,
\end{align}
where $s_{i}$ represents the entropy of the initial slice, and $\Gamma$ is the decay rate of the Affleck-Dine field.
By variation of this expression, we obtain the curvature perturbation:
\begin{align}
    \zeta \equiv \delta N =\frac{1}{3} \frac{\delta Y_r}{Y_r} = \frac{10-n}{12} \frac{\delta r_i}{r_i},
\end{align}
where we have employed the scaling from Eq.~(\ref{eqn:Yrscaling}).
The correlated baryon isocurvature perturbations (resulting from the first term in Eq.~(\ref{eqn:baryoniso})) are then
\begin{align}
\label{eqn:isoCORR}
\beta_{\rm iso,cor} = \frac{{\cal P}_{S_B,\delta r_i}}{{\cal P}_\zeta} = \frac{144 (k-n)^2}{(10-n)^2}.
\end{align}
This violates the observational bound $\beta_{\rm iso,cor} < 0.0274$~\cite{Planck:2018jri} unless $k=n$.  Ref.~\cite{Ireland:2024wwn} considered benchmark points with $n=2$ and $k=4$, which are therefore excluded; this work discussed only the uncorrelated isocurvature perturbations discussed below.

Moreover, there are uncorrelated baryon-isocurvature perturbations that would arise from fluctuations in the angular direction, i.e., the second term in Eq.~(\ref{eqn:baryoniso}).  They are given by:
\begin{align}
\label{eqn:isoUNCORR}
\beta_{\rm iso,unc} =\frac{{\cal P}_{S_B,\delta \theta_i}}{{\cal P}_\zeta} = \frac{144 k^2}{(10-n)^2 {\rm tan}^2(k \theta_i)}.
\end{align}
The observational bound $\beta_{\rm iso,unc} < 1.14$ \cite{Planck:2018jri} is not satisfied unless $\theta_i$ is tuned. For $k=n=2$, $|k\theta_i - \pi/2| < 0.34$ is required, which requires 20\% tuning in $\theta_i$.  Ref.~\cite{Ghoshal:2024wom} considered a case that effectively reduces to $k=n=2$; this could evade the isocurvature discussed in Eq.~(\ref{eqn:isoCORR}). The possibility of baryon isocurvature perturbations was overlooked in the unpublished version; the published version uses a tuning of the type analyzed here.

The case $k=n$, which can evade fatal correlated isocurvature perturbations of Eq.~(\ref{eqn:isoCORR}), cannot be realized for the well-motivated case where  $\phi$ corresponds to an MSSM flat direction.   These flat directions have $k\geq 4$ ($k=4$ for the $LH_u$ direction with $W= (LH_u)^2$), with $n=2$ (a soft mass term) and $2k-2$ (a supersymmetric higher-dimensional term). Our setup, originally proposed in~\cite{Co:2022qpr}, is the unique one that avoids too-large baryon isocurvature perturbations without tuning and can be embedded into the MSSM.

\section{Computation of the thermal potential}
\label{sec:ThermalPot}
This Appendix discusses the computation of the thermal effective potential for the $\phi$ field.  The onset of $\phi$ oscillation is determined by the condition $3H \sim m_{\phi}(T)$.  So, in principle, the thermal mass could impact this onset of  oscillation.   However, we typically find that the zero-temperature mass dominates at the time of oscillation.  The calculations in this Appendix provide support for this assertion.

The flat direction interacts directly with chiral superfields via Yukawa couplings.  When $\phi$ takes on a large value, the chiral superfields become heavy. These heavy chiral superfields could, in principle, contribute directly to the effective potential for $\phi$ at one loop.  
Chiral superfields contribute to the temperature-dependent mass of the $\phi$ field via
\begin{equation}
\label{eqn:thermalV}
    V_{T,\rm{\chi sf}} = T^4 \left(f\left(\frac{m_1}{T}\right)+ 
    f\left(\frac{m_2}{T}\right)  \right)
\end{equation}
Here,  $T^4 f(x)$ is the free energy density of the chiral superfield that can be written as 
$f(x) = 2\times (4 f_{\rm B}(x) + 2 f_{\rm F}(x))$ in terms of the functions $f_{\rm B,F}$ that determine the free energy of real scalar fields and Weyl fermions. The overall factor of 2 corresponds to the fact that, in our model, the chiral superfields with which our flat direction ($\phi \sim U^{c} U^{c} D^{c} E^{c}$) interacts are $SU(2)$ doublets.  The $4$ counts the 4 real scalar degrees of freedom and the $2$ corresponds to the two Weyl multiplets appearing in the Dirac fermion.
These functions are:
\begin{eqnarray}
        f_{\rm B} (x) &=& \int \frac{d^3p}{(2\pi)^3}\ln{\left(1 - e^{-\sqrt{p^2+x^2}}\right)} \\
        f_{\rm F} (x) &=& -2\int \frac{d^3p}{(2\pi)^3}\ln{\left(1 + e^{-\sqrt{p^2+x^2}}\right)}
\end{eqnarray}
where $p=k/T$ is the momentum normalized by temperature and $x=m/T$ is the mass normalized by temperature.

When these superfields are heavy compared to the temperature of the bath, this direct contribution to the potential is  exponentially suppressed.
In this case, there is an important contribution that comes from integrating out these heavy $SU(2)_L$-charged fields and considering the effective interaction of the flat direction with the massless $SU(2)_L$ gauge bosons.
 The result is a potential of the form \cite{Anisimov:2000wx,Gross:1980br}
 \begin{equation}
 \label{eqn:gaugeThermLog}
V_{T,\rm gauge}= c_{2} \alpha_{2}^2 T^{4}\log\left({\frac{\phi \phi^{\dagger} }{T^2}}\right),  \qquad {\rm for} \; T<m_{i}.
 \end{equation}
   The coefficient $c_{2}$ can be determined by considering the impact of the $SU(2)_L$-charged superfields on the running of the $SU(2)_L$ gauge coupling {\it \`{a} la} Higgs low-energy theorems.  The idea is to first find the free energy to lowest order in $g^2$ and then replace this $g^2$ with the field-dependent one that appears in the $\beta$-function.
   Each of the two heavy superfields contributes $1$ to the $SU(2)$ $\beta$-function. 
   Thus, make the replacement
   \begin{equation}
       g_2^{2} \rightarrow g_2^2 + 2 \times \frac{g_2^{4}}{16 \pi^2} \log \left(\frac{\phi^{\dagger} \phi}{T^2}\right),
   \end{equation}
   in the free energy. It remains to compute the free energy to lowest order in the $SU(2)$ gauge coupling.
   A review of the analogous computation for QCD appears in \cite{Gross:1980br,Kapusta:1979fh}. To adapt that result to the present case, we need to account for the replacement $SU(3) \rightarrow SU(2)$ and also consider the winos and scalars present in the bath for the supersymmetric case.  For this, we can utilize the results of Ref.~\cite{Grundberg:1995cu} which computes the free energy for $N=1$ supersymmetric QCD.
   Using their results, setting $N_{c}=2$ and $N_{f}=5$, we have the free energy at lowest order in $g_2$ given as
   \begin{equation}
   F = \frac{3 g_2^{2} T^4}{64} ( N_{c} + 3 N_{f})  = \frac{51}{64}  g_2^2  T^4.
   \end{equation}
   Here  $N_{f}=5$ counts the effective number of ``Dirac" chiral superfields charged under $SU(2)$. This is calculated as (9+3+2-4)/2=5.  Here, the 9 is from the three generations of colored quarks $Q$; 3 is for three generations of $L$; $2$ for the two Higgs doublets, and $-4$ for the $2 \times 2$ chiral superfields that become heavy when the flat direction takes on its large field value.  The final result for our thermal potential upon integrating out both heavy multiplets is given by Eq.~(\ref{eqn:gaugeThermLog}) with $c_{2} = 51/32$. At temperatures between the two heavy fermion masses $m_{2}$ and $m_{1}$, we instead have $c_{2}= \frac{15}{16}$. At these temperatures, the full thermal potential would also include a piece from Eq.~(\ref{eqn:thermalV}) that would not be exponentially suppressed for the  chiral superfield with mass $m_2$.  Using the combined thermal potential of Eqs.~(\ref{eqn:thermalV}) and (\ref{eqn:gaugeThermLog}), we have access to the temperature-dependent mass of the radial mode, and can thus determine the onset of oscillation.

\begin{figure}[t!]    
\includegraphics[width=0.7\textwidth]{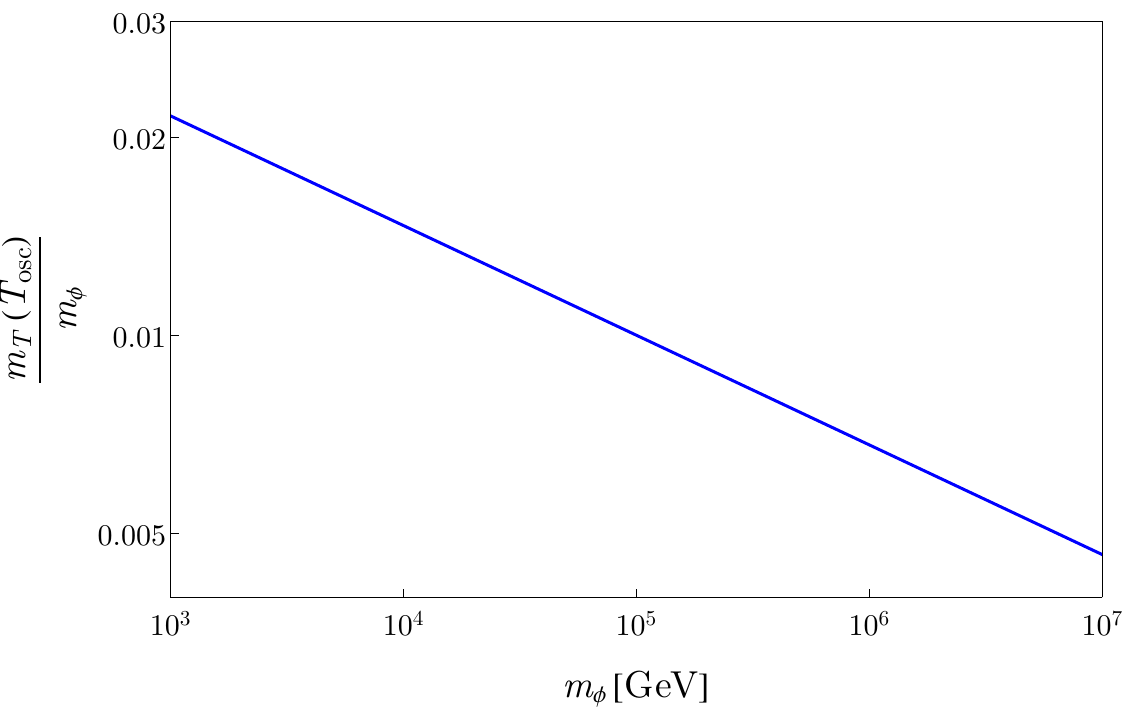}
    \caption{Ratio of thermal mass to zero-temperature mass $m_T/m_{\phi}$ vs.~$m_{\phi}$ for $M= 500\; M_{\rm pl}$. For all values shown the thermal mass is subdominant to the zero-temperature mass.}
\label{fig:thermalOverzeroTemp}
\end{figure}

In Fig.~\ref{fig:thermalOverzeroTemp}, we have displayed the ratio of the finite temperature induced mass $m_{T}$ to the zero-temperature mass $m_{\phi}$ at the onset of oscillation as a function of $m_{\phi}$ for a fixed choice of the suppression scale for the higher-dimensional operator $M=500\;M_{\rm pl}$.  For all values of $m_{\phi}$ shown, the thermal potential is subdominant.

\section{Effects of orbital motion in field space on thermalization}
\label{sec:appOrbital}
Here we discuss the orbital motion of the field after oscillation commences. This is useful for understanding the effective rates of thermalization that depend on the field value, see, e.g., 
Eq.~(\ref{eqn:lightgaugeTherm}).
We parameterize the complex scalar field $\phi$ as $\phi=\frac{1}{\sqrt{2}}re^{i\theta}$, where $r$ is the radial mode and $\theta$ is the angular mode. 
Working under the assumption of an approximately quadratic potential, the equations of motion for the radial and angular modes are
\begin{eqnarray}
&\ddot{r} + \Gamma_{r}(r) \dot{r} - r \dot{\theta}^2 + m^2 r =0 \label{eq:radialEOM}\\
&\dot{\theta} r^2 = \epsilon' m r_{0}^2. \label{eq:charge}
\end{eqnarray}
Here $m$ is the mass of the radial mode. In this Appendix, we introduce $\epsilon'$, defined by Eq.~\eqref{eq:charge}, for convenience to characterize the rotation. It is related to $\epsilon$ defined in the main text, see Sec.~\ref{subsec:int_rot}, by
\begin{equation}
    \epsilon' = \frac{\epsilon}{1+\sqrt{1-\epsilon^2}},
\end{equation}
and both $\epsilon \to 1$ and $\epsilon'\to1$ correspond to circular motion.
We include a term that is proportional to the dissipation rate for the radial mode $\Gamma_{r}(r)$ that may depend on $r$.  Note the second equation essentially represents conservation of momentum in field space.  For a field rotating with an ellipticity $\epsilon$, the major radius $r_0$ and minor radius $r_s$ are related by $r_s = \epsilon' r_0$. The total energy density stored in the field can be written as
\begin{equation}
    \rho=\frac{1}{2}m^2r^2 + \frac{1}{2}\dot{\theta}^2r^2+\frac{1}{2}\dot{r}^2 = \frac{1}{2}m^2r_0^2(1+\epsilon'^2).\label{eq:totalE}
\end{equation}
Using these equations, we can calculate the impact of elliptical motion on thermalization rates. 

We now compute the effective thermalization rate $\Gamma_{\rm th}$ that accounts for elliptical motion in terms of the dissipation rate $\Gamma_{r}$.   
We first define $\Gamma_\rho (r)$, 
the energy loss rate divided by the energy for the radial mode: 
\begin{equation}
\Gamma_\rho (r) \equiv -\frac{ \dot{\rho}}{\rho_{r}}= - \frac{\dot{\rho}}{\rho - \epsilon' m^2 r_0^2}.
\end{equation}
We have subtracted the energy density of the angular mode $\epsilon' m^2 r_0^2$ from the total energy density to obtain that of the radial mode. 
Using Eqs.~\eqref{eq:radialEOM}, \eqref{eq:charge}, and \eqref{eq:totalE}, we find
\begin{equation}
    \Gamma_\rho (r) = \frac{\dot{r}^2}{\frac{1}{2}m^2r_0^2\left(1-\epsilon'\right)^2}\Gamma_{r}(r).
\end{equation}
The effective thermalization rate $\Gamma_{\rm th}$ can be calculated by averaging this $r$-dependent thermalization rate over one period of rotation  $\tau=2 \pi/m$,
\begin{eqnarray}
    \Gamma_{\rm th} \equiv \frac{1}{\tau} \int \Gamma_\rho (r) dt 
    = \frac{m}{2\pi}\frac{1}{\frac{1}{2}m^2r_0^2\left(1-\epsilon'\right)^2}\int \Gamma_{r}(r)\dot{r}^2dt.
\end{eqnarray}
Using Eqs.~\eqref{eq:charge} and \eqref{eq:totalE} and the change of variables $dt = dr/\dot{r}$, the effective thermalization rate becomes
\begin{eqnarray}
    \Gamma_{\rm th} &=& \frac{4}{\pi  r_0^2\left(1-\epsilon'\right)^2}\int_{r_s}^{r_0} \Gamma_{r}\left(r\right)\sqrt{r_0^2(1+\epsilon'^2)-r^2 \left(1+\epsilon'^2\frac{r_0^4}{r^4} \right)}\times dr. 
\end{eqnarray}
The factor of 4 appears because the integral from $r_{s}$ to $r_0$ corresponds to one-quarter of the elliptical orbit.

We first apply this result to determine the thermalization rate from light gauge fields.  In this case, the dissipation rate is given by  Eq.~\eqref{eqn:lightgaugeTherm}, $\Gamma^{\rm light \;gauge}(r) = AT^3/r^2$, where $A=(1/8\pi^2)^2(12\pi \alpha_2)^2/\log(\alpha_2^{-1})$~\cite{Mukaida:2012qn}.  So, the effective thermalization rate becomes
\begin{eqnarray}
    \Gamma_{\rm th,eff}^{\rm light \; gauge} &=& \frac{4}{\pi r_0^2\left(1-\epsilon'\right)^2}\int_{r_s}^{r_0} A\frac{T^3}{r^2}\sqrt{r_0^2(1+\epsilon'^2)-r^2\left(1+\epsilon'^2\frac{r_0^4}{r^4}\right)}dr = A\frac{T^3}{\epsilon' r_0^2}, \label{eqn:rsquared} 
\end{eqnarray}
When $\Gamma_{\rm th,eff}^{\rm light \; gauge}$ is comparable to the Hubble expansion rate,  thermalization commences. 
However, once thermalization begins, this affects $\epsilon'$, $r_{0}$, and $T$, and hence, potentially, $\Gamma_{\rm th}$.  An important question is whether, after thermalization begins, the thermalization rate remains larger than the Hubble expansion rate so as to completely deplete the energy of the radial mode. We will return to this question shortly.

The interaction Eq.~(\ref{eqn:EffInt}) that gives rise to Eq.~(\ref{eqn:rsquared}) comes from integrating out a heavy chiral multiplet.  As long as at least one field charged under $SU(2)$ is heavy throughout the orbit, the thermalization rate will receive a contribution of the form of Eq.~(\ref{eqn:rsquared}). In this case, the thermalization rate will correspond to the sum of Eq.~(\ref{eqn:rsquared}) and relevant Yukawa contributions (discussed below).   If, however, all chiral superfields become light during the elliptical motion then the effective interaction is absent. 
To account for this possibility, we replace the lower limit of the integral that appears in Eq.~(\ref{eqn:rsquared}) with $r_c \equiv T/y$.  
The thermalization rate resulting from the interaction with gauge bosons would be Eq.~(\ref{eqn:rsquared}) but with the approximate replacement $\epsilon' r_{0}^2 \rightarrow r_{0} \times\textrm{max}(r_{c}, r_{s})$.

Next, we compute the effective thermalization rate  when thermalization proceeds via a Yukawa coupling.  Here, the relevant dissipation rates are given by:
\begin{eqnarray}
\label{eq:AppendixYukawaTherm}
    \Gamma^{y\text{-}{\rm Light}} &=& \alpha_2 y^2 T \qquad \qquad\qquad
    \left(y r\ll T\right);     \label{eqn:yuk_light}\\
    \Gamma^{y\text{-}{\rm Heavy}}    &=&  \frac{\alpha_2  y T^{2}}{r} e^{-\frac{yr}{2\sqrt{2}T}} \qquad \qquad \left(y r \gg T\right). 
\end{eqnarray}
In the second line, in computing $\Gamma = n \sigma v$, we have accounted for the non-relativistic relic abundance of the particles made heavy by the large field value, $n \sim (m T)^{3/2} e^{-m/T}$, as well as the velocity of the particles $v \sim \sqrt{T/m}$.
 Following the steps above, we can calculate the corresponding effective rates $\Gamma_{\rm th}$ that account for the elliptical motion. First, we consider the case when $r_s \ll r_c \ll r_0$. Because the thermalization rate will be exponentially suppressed for the portion of the orbit where the field value is largest (i.e., $r>r_c$), the effective thermalization rate in this case is approximately given by simply finding the contribution from the part of the orbit where the field is light:
\begin{eqnarray}
\label{eqn:rcCutoff}
    \Gamma_{\rm th}^{\rm yuk} &\approx& \frac{4}{\pi r_0^2\left(1-\epsilon'\right)^2}\int_{r_s}^{r_c} \alpha_2 y^2 T\sqrt{r_0^2(1+\epsilon'^2)-r^2\left(1+\epsilon'^2\frac{r_0^4}{r^4}\right)} \, dr \nonumber \\ 
    &\approx& \frac{4}{\pi r_0^2}\int_{r_s}^{r_c} \alpha_2 y^2 Tr_0 \,dr \nonumber \\
    &\approx& \frac{4}{\pi}\frac{\alpha_2yT^2}{r_0}.
    \label{eqn:eff_yuk_therm_2}
\end{eqnarray}
In the last line, we have used $r_{s} \ll r_{c}$ and $r_{c}=T/y$

Next, we consider the case when $r_c \ll r_s  \ll r_0$. Here, an exponential suppression applies over the entirety of the orbit, and the effective thermalization rate is given as
\begin{eqnarray}
\Gamma_{\rm th}^{\rm yuk} &\approx& \frac{4}{\pi r_0^2\left(1-\epsilon'\right)^2}\int_{r_s}^{r_0} \frac{\alpha_2  y T^{2}}{r} e^{-\frac{yr}{2\sqrt{2}T}}\sqrt{r_0^2(1+\epsilon'^2)-r^2\left(1+\epsilon'^2\frac{r_0^4}{r^4}\right)}\, dr.
\end{eqnarray}
Since the integral is dominated near $r=r_s=\epsilon' r_0$, we define $\delta\equiv r-\epsilon' r_0$ and expand  in $\delta$,
\begin{eqnarray}
\label{eqn:rsCutoff}
    \Gamma_{\rm th}^{\rm yuk} &\approx& \frac{4}{\pi r_0^2}\int_{r_s}^{r_0}\alpha_2  y T^{2} e^{-\frac{yr}{2\sqrt{2}T}}\sqrt{\frac{2}{r_0\epsilon'^3}\delta} \, dr
    \nonumber \\
    &\approx&\frac{4}{\pi r_0^2}\alpha_2  y T^{2} e^{-\frac{y\epsilon' r_0}{2\sqrt{2}T}}\sqrt{\frac{2}{r_0\epsilon'^3}}\int_{0}^{\infty}e^{-\frac{y\delta}{2\sqrt{2}T}}\sqrt{\delta}  \, d \delta \nonumber \\
    &\approx&2^{15/4}\sqrt{\frac{1}{\pi} }\frac{\epsilon'\alpha_2y^2T^{7/2}}{(y\epsilon' r_0)^{5/2}}e^{-\frac{y\epsilon' r_0}{2\sqrt{2}T}}.
    \label{eqn:eff_yuk_therm_3}
\end{eqnarray}
We connect three effective Yukawa thermalization rates for different cases via a piecewise approximation,
\begin{equation}
\Gamma_{\rm th,eff}^{\rm yuk} = 
\left\{
\begin{array}{ll}
\alpha_2 y^2 T, & r_0 < r_c, \\
\frac{4}{\pi}\frac{\alpha_2yT^2}{r_0},   & r_s < r_c < r_0, \\
2^{15/4}\sqrt{\frac{1}{\pi} }\frac{\epsilon'\alpha_2y^2T^{7/2}}{(y\epsilon' r_0)^{5/2}}e^{-\frac{y\epsilon' r_0}{2\sqrt{2}T}}, & r_c < r_s  < r_0.
\end{array}
\right.
\label{eqn:eff_yuk_therm}
\end{equation}

In the parameter space considered in this work, the radial mode energy density always dominates the total energy density of the Universe, and entropy is created upon its thermalization. The onset of entropy production can be estimated to occur at $\rho_r \Gamma_{\rm th} \simeq \rho_R H$, where $\rho_{r}$ is the energy density of the radial mode, and $\rho_{R}$ is the energy density in radiation.  After this point the radiation is dominated by that created from the radial mode. For the cases where thermalization follows Eqs.~\eqref{eqn:rsquared}, \eqref{eqn:yuk_light}, or \eqref{eqn:eff_yuk_therm_2}, thermalization proceeds gradually and does not complete immediately after its onset.
Note, the thermalization rate changes as $T$, $\epsilon'$, and $r_0$ change. In particular, an increase in $\epsilon'$ might seem to decrease the rate in Eq.~\eqref{eqn:rsquared}, potentially preventing thermalization from completing.
However, the combination $\epsilon' r_{0}^2$ corresponds to the charge density, which decreases by redshift, while $T^3$ increases~\cite{Co:2020xaf}, so $\Gamma_{\rm th,eff}^{\rm light \; gauge}$ actually increases. 
Similarly, the rates in Eqs.~\eqref{eq:AppendixYukawaTherm} and~\eqref{eqn:rcCutoff} increase with respect to the Hubble rate as thermalization proceeds. 
In summary, for cases where thermalization proceeds via Eqs.~\eqref{eqn:rsquared}, \eqref{eqn:yuk_light}, or \eqref{eqn:eff_yuk_therm_2},
after the condition $\rho_r \Gamma_{\rm th} \simeq \rho_R H$ is met, $T$ and $r_0$ change gradually and lead to $\Gamma_{\rm th}$ exceeding $H$, which marks the completion of thermalization.
In all the above cases, we can determine the thermalization temperature from $\Gamma_{\rm th} \simeq H$ and $\rho_R\simeq \rho_r$.

In contrast, for the case described in Eq.~\eqref{eqn:eff_yuk_therm_3}, the exponential dependence of the thermalization rate leads to almost instant thermalization, since a slight increase in temperature rapidly increases $\Gamma_{\rm th}$. An $\mathcal{O}(1)$ increase of $\epsilon'$ suppresses the rate, but the effect of the substantial increase in temperature wins. In this case, we can approximate the onset and completion of thermalization as occurring simultaneously, which we have verified numerically. We can then determine the time of the onset of thermalization from $\rho_r \Gamma_{\rm th} \simeq \rho_R H$ with $\rho_R$ determined by the redshift from $T_{\rm dom1}$. We can determine the (reheat) temperature after the completion of thermalization by approximating that all the energy in the radial mode at the onset of thermalization instantly converts to radiation, $\rho_{R} \simeq \rho_{r}$.

If initially $\epsilon' \ll 1$, the increase in temperature during thermalization may not outweigh the exponential suppression that results from the increase in $\epsilon'$. 
Depending on which effect dominates, thermalization may proceed more gradually.  Whether thermalization proceeds rapidly in the small $\epsilon^{\prime}$  regime can be determined by checking if $\Gamma_{\rm th}$ in Eq.~\eqref{eqn:eff_yuk_therm_3} is of order the Hubble expansion rate when $\epsilon^{\prime}$ increases to $1$. In this check, $T$ and $r_0$ should be evaluated at the would-be values  $T_{\rm th}$ and $r_{\rm th}$ after the completion of thermalization, $\pi^2 g_* T_{\rm th}^4/30 \simeq m^2 r_{0,i}^2$ and $r_{\rm th}^2 = \epsilon^{\prime}_i r_{0,i}^2$, where the subscripts $i$ denote their value just before the completion of thermalization.
If this condition is not satisfied, thermalization will proceed gradually. For our choice of $M=500\;M_{\rm pl},$ we find that thermalization is gradual for $\epsilon'\lesssim10^{-4}$.

As mentioned in Sec.~\ref{sec:InitAndTherm}, there is a hybrid possibility in which the thermalization is initiated by gauge interactions but completed by Yukawa interactions. Once the thermalization via the gauge interaction becomes efficient, 
\begin{equation}
   \rho_r \Gamma_{\rm th,eff}^{\rm light \; gauge} \simeq \rho_R H,
\label{eq:scaling_gauge}
\end{equation}
the temperature of the Universe will start to increase and follow the scaling law determined by Eq.~\eqref{eq:scaling_gauge}. 
Because the Yukawa rate depends exponentially on temperature, even a modest increase in temperature can enhance the Yukawa rate dramatically, and  the Yukawa interaction can overtake the gauge interaction. In this case, we can test for completion by finding when the gauge rate is comparable to the Yukawa rate.  
This condition for thermalization is 
\begin{equation}
    \Gamma_{\rm th,eff}^{\rm light \; gauge} = \Gamma_{\rm th,eff}^{\rm yuk}, 
\label{eq:hybridcomplete}
\end{equation}
where $T$ and $r_0$ are related by the scaling law \eqref{eq:scaling_gauge}.
Since the thermalization rapidly completes by the exponentially suppressed rate, we can determine the thermalization temperature by converting all the energy in the radial mode to radiation at this instant.

\section{Fluctuations in the energy of the radial mode}
\label{app:radial fluctuations}
This Appendix discusses the origin and effect of fluctuations in the energy density of the radial mode. We show that in most of the parameter space, these fluctuations affect neither curvature perturbations nor isocurvature perturbations.  This justifies our analysis in the main text that neglects potential contributions of this type. 

We first comment on the potential origins of  radial fluctuations.  An obvious origin is primordial radial fluctuations that would occur if the radial direction were light during inflation. Whether these persist depends on the sign and size of the Hubble-induced mass for the radial direction. But even if these primordial fluctuations of the radial field value of $\phi$ become negligible owing to the Hubble-induced mass of $\phi$,  there is a second possible mechanism for their generation.  In particular, fluctuations in the angular mode can induce fluctuations in the energy of the radial mode through the $A$-term in Eq.~\eqref{eq:potentialZeroTemp}. If large, they should be taken into account.  For $\epsilon \ll 1$, the $A$-term is negligible compared to the quadratic term of $\phi$, and the induced fluctuation in the radial mode is much smaller than that of the angular mode, and so is clearly negligible. For $\epsilon = {\mathcal O} (1)$, however, the $A$-term may in principle generate non-negligible radial fluctuations.  If significant, they could contribute, e.g., to baryon isocurvature perturbations.  However, we cannot analytically solve the equation of motion in this large $A$ limit, so to determine whether radial fluctuations are indeed significant in this limit, we perform a numerical analysis following~\cite{Co:2022qpr}.

The equation of motion of the field $\phi$ is
\begin{align}
    \frac{{\rm d}^2\phi}{{\rm d}t^2} + 3 H \frac{{\rm d}\phi}{{\rm d}t} + \frac{\partial V}{\partial \phi^*} = 0,
\end{align}
with a potential given by
\begin{equation}
\label{eq:potential}
    V(\phi) = \frac{|\phi|^{2(n-1)}}{M^{2(n-3)}} + m_{\phi}^2 |\phi|^2- c_HH^2 |\phi|^2 + \left(\frac{A}{M^{n-3}} \phi^n + {\rm h.c.}\right).
\end{equation}
A change of variables allows a rewriting of the differential equation in terms of dimensionless quantities.   We take: 
\begin{equation}
    t = \frac{1}{m_\phi}z,~~
    \phi = \left[\frac{m_\phi M^{n-3}}{(n-1)^{1/2}}\right]^\frac{1}{n-2} p.
\end{equation}
Then, using the potential in Eq.~\eqref{eq:potential}, the resulting equation of motion is given by
\begin{align}
\label{eq:newvars}
    p''+ \frac{2}{(1+w)z} p'+ p |p|^{2n-4} +  \frac{n}{(n-1)^{1/2}} \frac{A}{m_\phi} p^{*(n-1)} + p - c_H\frac{4}{9(1+w)^2 z^2} p = 0,
\end{align}
 where the primes represent derivatives with respect to the dimensionless $z$. Here, $w = 1/3$ and $0$ for radiation domination and matter domination, respectively. When $z \ll 1$, the fourth and fifth terms are negligible and $p$ follows an attractor solution (if $n>4$ for matter domination and $n>6$ for radiation domination)~\cite{Dine:1995kz,Harigaya:2015hha}:
\begin{align}
\label{eq:attractor}
    |p(z)| = \left(\left(\frac{4 c_H}{9(1+w)^2} + \frac{2}{(n-2)(1+w)} - \frac{n-1}{(n-2)^2}\right) \frac{1}{z^2}\right)^\frac{1}{2n-4}.
\end{align}
One can show that Eq.~(\ref{eq:attractor}) is indeed an attractor by the change of variables $p =  z^{-1/(n-2)} \times \psi$ and $z \propto \exp(3(1+w)N/2)$, where $N$ is the number of e-foldings. Then the potential terms for $\psi$ as well as its minimum are $N$-independent, and the sign of the friction term of the equation of motion of $\psi$ is positive if $n > 4/(1-w)$.

We numerically solve Eq.~\eqref{eq:newvars} starting from $z= z_0 \ll 1$ with an initial condition that is consistent with this attractor solution:
\begin{align}
    p(z_0) = &  \left(\left(\frac{4 c_H}{9(1+w)^2} + \frac{2}{(n-2)(1+w)} - \frac{n-1}{(n-2)^2}\right) \frac{1}{z_0^2}\right)^\frac{1}{2n-4} \times \exp(i \theta_i),~~0 \leq \theta_i \leq \frac{2\pi}{n}, \nonumber \\
    p'(z_0) =& - \frac{1}{(n-2)z_0} \times p(z_0).
\end{align}
Armed with the numerical solution, we compute a dimensionless charge density $\hat{n}_\phi$, a dimensionless energy density of the radial mode $\hat{\rho}_r$, and $\epsilon$ (the quantity that parameterizes the ellipticity of the motion):
\begin{align}
    \hat{n}_\phi = i (p^*p'- p p^{*'}),~~ 
    \hat{\rho}_r =  |p|^2 + |p'|^2 - |\hat{n}_\phi|,~~
    \epsilon = & \frac{\hat{n}_\phi}{|p|^2 + |p'|^2}.
\end{align}
Each quantity can be considered to be a function of the initial value of the angular mode $\theta_i$, determined at a fixed time $z_i \gg 1$ such that the explicit $U(1)$-breaking is negligible. This condition holds for $z_i \gtrsim 10$. As long as the Universe is dominated by the inflaton or the radiation created from it at $z= z_i$, we may identify $z_i$ as a flat time slice.

\begin{figure}[t!]
\includegraphics[width=0.9\textwidth]{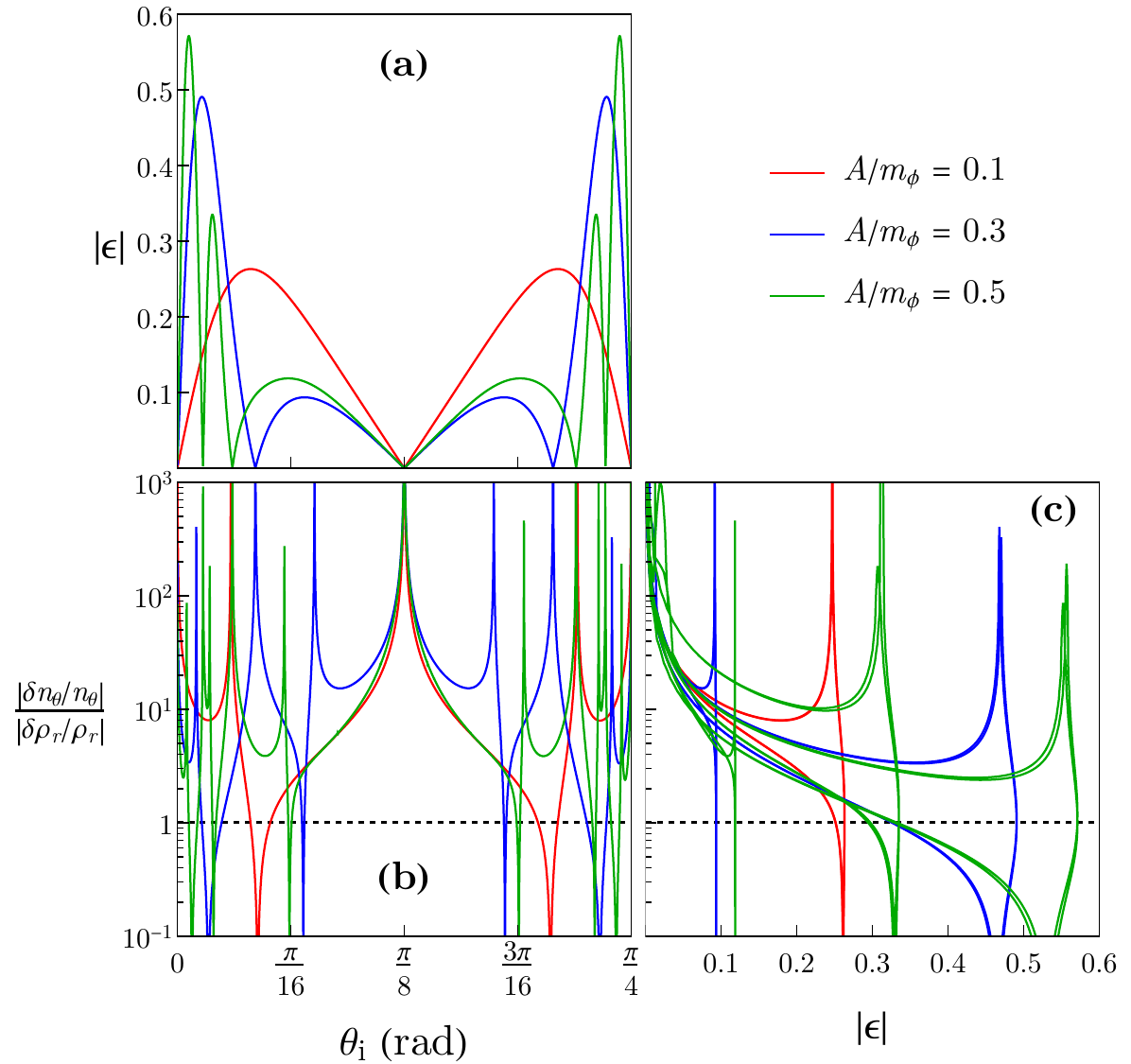}
    \caption{(a) Ellipticity $|\epsilon|$ as a function of the initial angle $\theta_i$. (b) The fluctuation ratio as a function of $\theta_i$. (c) The fluctuation ratio as a function of $|\epsilon|$. Red, blue, and green curves correspond to $A/m_{\phi}=0.1,\;0.3,\;0.5$, respectively. The dotted horizontal lines indicate the fluctuation ratio of unity.}
\label{fig:radialfluctuation}
\end{figure}

Perturbations of $\hat{n}_\phi$ and $\hat{\rho}_r$ are induced by perturbations in $\theta_i$. After thermalization of the rotation, $\rho_r$ is converted into radiation density, so the radiation could inherit these perturbations.  Our interest is whether these perturbations are significant.  As we will see, the size of the perturbations will depend on the initial value $\theta_i$.  Our goal here is to determine whether a large range of initial $\theta_{i}$ can lead to negligible radial fluctuations. Assuming that the radial mode dominates the Universe before thermalization,
\begin{equation}
    \frac{n_\phi}{s} = \frac{3}{4}\frac{n_\phi}{\rho_r}T_{\rm th}
\end{equation}
before the washout of the angular mode begins.
Because $T_{\rm th}$ depends only on the coupling of $\phi$ and does not depend on the initial energy of the radial mode,
\begin{equation}
    \frac{\delta (n_\phi/s)}{n_\phi/s} = \frac{\delta \hat{n}_\phi}{\hat{n}_\phi}- \frac{\delta \hat{\rho}_r}{\hat{\rho}_r}.
\end{equation}
Because of the scaling of the radiation energy density in Eq.~\eqref{eq:scaling}, the radiation energy density of the Universe is eventually determined by $n_\phi$ (i.e., we assume a $T_{\rm dom 2}$ exists), so the curvature perturbations are not affected by $\delta \hat{\rho}_r/\hat{\rho}_r$ unless $|\delta \hat{n}_\phi/\hat{n}_\phi|/|\delta \hat{\rho}_r/\hat{\rho}_r| \ll1$. (Technically, the uniform density slice coincides with the uniform $n_\phi$ slice to a good approximation.) On the other hand, the baryon isocurvature perturbations are sourced by $\delta (n_\phi/s)/ (n_\phi/s)$ before the washout begins and so are directly affected by a non-zero $\delta \hat{\rho}_r/\hat{\rho}_r$. If $|\delta \hat{n}_\phi/\hat{n}_\phi|/|\delta \hat{\rho}_r/\hat{\rho}_r| <1$, the baryon isocurvature perturbations are enhanced by more than an ${\mathcal O}(1)$ factor in comparison with the computation that neglects $\delta \rho_r$. 

We compute the perturbations of $\hat{n}_{\phi}$ and $\hat{\rho}_r$ by changing $\theta_i$ by a small amount and computing the resulting $\hat{n}_{\phi}$ and $\hat \rho_{r}$ for each starting condition.
In Fig.~\ref{fig:radialfluctuation}, we show $|\epsilon|$ as a function of $\theta_i$ in panel (a), $|\delta n_\phi/n_\phi|/|\delta {\rho}_r/{\rho}_r|$  as a function of $\theta_i$ in panel (b), and $|\delta n_\phi/n_\phi|/|\delta {\rho}_r/{\rho}_r|$  as a function of $|\epsilon|$ in panel (c), for $A/m_\phi= 0.1$, $0.3$, and $0.5$. 
One can see that in a wide range of  parameter space, $|\delta n_\phi/n_\phi|/|\delta \rho_r/\rho_r| >1$ while $|\epsilon| > {\mathcal O}(0.1)$.  This justifies our treatment in the main text that focuses on the angular mode.

\section{From $\dot{\theta}$ to chemical potentials}
\label{sec:AppComputeMu}

In this Appendix, we elaborate on the relationship between the angular velocity of the Affleck-Dine field $\dot{\theta}$ and the chemical potentials of the other superfields of the MSSM. A similar computation has been performed for a rotating axion field that couples to the thermal bath~\cite{Co:2020xlh,Domcke:2020kcp,Co:2021qgl,Barnes:2022ren}. Here we formulate the computation for a rotating MSSM flat direction that couples to the MSSM thermal bath with MSSM interactions. This computation is of primary interest when the generation of the baryon asymmetry is related to neutrino masses. As discussed in Sec.~\ref{LHNBG}, in that case the baryon asymmetry  is proportional to $\mu_{H_{u}}$. So, we are interested in finding   this chemical potential in terms of $\dot{\theta}$.  This requires solving a system of equations of two types: equilibrium conditions and conservation equations.  If a reaction $(A + B \rightarrow C +D)$  is in equilibrium, a corresponding equation relating chemical potentials $\mu_{A} + \mu_B = \mu_C + \mu_D$ obtains.  Conservation equations  impose that (suitably weighted) sums of chemical potentials are proportional to the value of the  conserved charge.
We take the chemical potential of the AD field to be given by its angular velocity~\cite{Co:2019wyp} 
\begin{equation}
    \mu_{\bar u_2^B} = \mu_{\bar u_3^R} = \mu_{\bar d_2^G} = \mu_{\bar e_2} = \dot{\theta}.
\end{equation}

We now determine the set of equations relevant for determining the relationship between $\mu_{H_{u}}$ and $\dot{\theta}$ during baryogenesis. First, we note that the baryon asymmetry is generated prior to the completion of washout.  Therefore, we may assume that both the gauge fields with mass $m_g$ (i.e., those associated with $SU(3)_C$ and $U(1)_Y$) and the chiral superfields with mass $m_{1}$ are heavy, and thus have a Boltzmann-suppressed abundance.  However, fields with mass $m_2$ are not Boltzmann-suppressed in this epoch.  That is, we have $m_g \sim  m_1 \gg T \gg m_2$, as in Sec.~\ref{WO:EFT}. The (super)fields with masses of $m_g$ and $m_1$ will not participate in the conservation equations; the Boltzmann suppression of their number density ensures that they do not carry an appreciable charge.  However, these fields may still be present in the detailed balance equations. 

The precise relationship between the chemical potentials depends on the identity of the bottleneck process. We will consider four cases of interest, distinguished by i) which of two processes ($Q_1-Q_2$ mixing or the PQ-breaking) acts as the bottleneck and ii)  whether the first-generation down-type Yukawa interaction is in equilibrium. We note that the results of this section remain unchanged regardless of whether the electron Yukawa interaction is in equilibrium. We can then apply the relevant solution (i.e., the relationship between $\mu_{H_{u}}$ and $\dot{\theta}$ in a given epoch) to the problem of baryon asymmetry generation, depending on which of these four cases applies.
Note that when determining whether the first-generation down-type and electron Yukawa interactions are in equilibrium, unlike the discussions in Sec.~\ref{sec:Washout},  the relevant rates do not suffer from the $(T/\phi)^2$ suppression.  This is because we are not interested in washing out the large charge contained in $\phi$, but rather simply asking about the relationships between the chemical potentials of the bath particles.

We assume that the $Q_2-Q_3$ mixing rate is more rapid than the washout rate, so it may be treated as though it is in equilibrium. This assumption does not affect the washout story but it modifies the chemical equilibrium conditions in the thermal bath. This, in turn, changes the relation between the chemical potentials of the bath particles and the angular velocity, and in particular the relation between $\mu_{H_u}$ and $\dot\theta$. This relation is needed to relate the baryon asymmetry to $m_{0}$. 
The assumption of rapid $Q_{2}-Q_{3}$ mixing is justified as follows. If $Q_1-Q_2$ mixing is controlled by the CKM-induced rate in Eq.~\eqref{eqn:mixCKMgluon}, then $Q_2-Q_3$ mixing must already be in equilibrium because $Q_{1}-Q_{2}$ mixing relies on the simultaneous presence of $Q_1-Q_3$ mixing and $Q_2-Q_3$ mixing. If instead $Q_1-Q_2$ mixing is controlled by the CKM-induced rate in Eq.~\eqref{eqn:mixCKMdown} or \eqref{eqn:mixCKMAD}, the $Q_2-Q_3$ mixing rate exceeds the $Q_1-Q_2$ mixing rate because $y_b\theta_{23}^{\rm CKM} > y_s\theta_{12}^{\rm CKM}$.  Finally, we assume $\delta_{23}^Q>\delta_{12}^Q$ so that $Q_2-Q_3$ mixing may be treated as if it is in equilibrium even in the case when $Q_1-Q_2$ mixing is dominated by squark mixing.

Now, we can enumerate the transport equations when $Q_1-Q_2$ mixing is the bottleneck process (treating $Q_2-Q_3$ mixing and PQ-breaking as  equilibrium processes).  First, we have conditions arising from strong and electroweak sphalerons:
\begin{eqnarray}
\textrm{strong sphaleron}\qquad && \sum_i\sum_j(2\mu_{q_i^j}+\mu_{\bar u_i^j}+\mu_{\bar d_i^j})=0, \label{eq:SSmu}\\
\textrm{weak sphaleron}\qquad && \sum_i \sum_j\mu_{q_i^j}+\sum_i \mu_{l_i} +\mu_{H_u}
+\mu_{H_d}=0.
\end{eqnarray}
From PQ-breaking, mixing processes, Yukawa interactions, and color exchange, we have
{\allowdisplaybreaks 
\begin{eqnarray}
\textrm{PQ symmetry} \qquad && \mu_{H_u}+\mu_{H_d}=0, \label{eq:PQApp}\\
\textrm{lepton mixing} \qquad && \mu_{l_1}=\mu_{l_2}=\mu_{l_3},\\
\textrm{$Q_2-Q_3$ mixing} \qquad && \mu_{q_2^j}=\mu_{q_3^j},\\
\textrm{Top Yukawa} \qquad && \mu_{\bar u_3^j} + \mu_{q_3^j} + \mu_{H_u} =0,\\
\textrm{Charm Yukawa} \qquad && \mu_{\bar u_2^j} + \mu_{q_2^j} + \mu_{H_u} =0,\\
\textrm{Bottom Yukawa} \qquad && \mu_{\bar d_3^j} + \mu_{q_3^j} + \mu_{H_d} =0,\\
\textrm{Strange Yukawa} \qquad && \mu_{\bar d_2^j} + \mu_{q_2^j} + \mu_{H_d} =0,\\
\textrm{Tau Yukawa} \qquad && \mu_{\bar e_3} + \mu_{l_3} + \mu_{H_d} =0, \\
\textrm{Muon Yukawa} \qquad && \mu_{\bar e_2} + \mu_{l_2} + \mu_{H_d} =0, \\
\textrm{Color exchange $C_1\bar C_2$} \qquad && \mu_{q_1^{C_1}}-\mu_{q_1^{C_2}} = \mu_{q_2^{C_1}}-\mu_{q_2^{C_2}}= \mu_{q_3^{C_1}}-\mu_{q_3^{C_2}} \label{colorEx} \\
&& = - (\mu_{u_1^{C_1}}-\mu_{u_1^{C_2}}) = - (\mu_{u_2^{C_1}}-\mu_{u_2^{C_2}}) = - (\mu_{u_3^{C_1}}-\mu_{u_3^{C_2}}) \nonumber \\
&& = - (\mu_{d_1^{C_1}}-\mu_{d_1^{C_2}}) = - (\mu_{d_2^{C_1}}-\mu_{d_2^{C_2}}) = - (\mu_{d_3^{C_1}}-\mu_{d_3^{C_2}}). \nonumber
\end{eqnarray}}
In the above equations, subscripts on fields denote the generation and the superscripts denote the color. With this notation, we can consider $\{C_1, \bar {C_2}\}$ in Eq.~(\ref{colorEx}) as a shorthand for the three color combinations $R\bar G$, $R\bar B$, and $G\bar B$.  The exchange of these different gluons means this expression should be applied separately to each combination. 

In addition, there are five symmetries under which the constituents of the Affleck-Dine field are charged: hypercharge ($Y$), two generators of $SU(3)_C$: ($T_3^c,\;T_8$), as well as two non-anomalous combinations of baryon and lepton number: $\;B-L$ and $B_2-1/2(B_1+B_3)$. From these symmetries, it is possible to construct a single independent linear combination under which the Affleck-Dine field is neutral:
\begin{eqnarray}
    \textrm{Symmetry 1} &:& 3Y-2T_8-3(B-L).
\end{eqnarray}
The corresponding conserved quantities lead to an independent conservation equation,
\begin{eqnarray}
\label{eq:conservation1}
    &&\sum_i 3g_i\mu_iY_i - 2g_i\mu_iT_{8,i}-3g_i\mu_i(B-L)_i=0
\end{eqnarray}
where $\mu_i$ and $g_i$ are the chemical potential and multiplicity of the $i^{\rm th}$ field, respectively. 

Finally, the condition associated with the first-generation down-type Yukawa interaction depends on whether this interaction is in equilibrium. When it is in equilibrium, the corresponding chemical potentials satisfy
\begin{equation}
\label{eq:yesYuk1}
    \mu_{\bar{d}_1^j} + \mu_{q_1^j} + \mu_{H_d} =0
\end{equation}
When the first-generation down-type Yukawa is instead out of equilibrium, this relation is replaced by the additional conservation equation
\begin{equation}
\label{eq:noYuk1}
    \sum_j(\mu_{\bar u_1^j}-\mu_{\bar d_1^j})=0.
\end{equation}
Solving these equations (i.e., Eqs.~(\ref{eq:SSmu})--(\ref{colorEx}), Eq.~(\ref{eq:conservation1}), and either (\ref{eq:yesYuk1}) or (\ref{eq:noYuk1}) depending on whether first-generation down-type Yukawa is in equilibrium) leads to 
\begin{eqnarray}
\mu_{H_u} &=& (3/11)\dot{\theta}  \qquad \text{(1-2 mixing bottleneck, $d$-Yukawa in equilibrium),}\\
\mu_{H_u} &=& (6/19) \dot\theta \qquad  \text{(1-2 mixing bottleneck, $d$-Yukawa out of equilibrium)}.
\end{eqnarray}

We now solve for the relationship between $\mu_{H_{u}}$ and $\dot{\theta}$
in the remaining two cases,
i.e., when PQ-breaking provides the bottleneck instead of $Q_{1}-Q_{2}$ mixing.  In these cases, a different set of equilibrium conditions applies. Equilibrium conditions must be appended to the previous set of transport equations to indicate $Q_{1}-Q_{2}$ mixing is effective:
\begin{align}
    \mu_{q_1^R} = \mu_{q_2^R}, \qquad
    \mu_{q_1^G} = \mu_{q_2^G}, \qquad
    \mu_{q_1^B} = \mu_{q_2^B}.
\end{align}
And because PQ-breaking is the bottleneck process, we remove the condition Eq.~(\ref{eq:PQApp}).
Moreover, $B_2-\frac{1}{2}(B_1+B_3)$ is no longer a conserved quantity. Instead, we must replace it with the (non-anomalous) $\rm PQ' \equiv PQ -\frac{2}{3} L$ symmetry. As a reminder, we choose the non-zero PQ charges of our fields such that $\textrm{PQ}[H_u]=\textrm{PQ}[H_d]=1$ and  $\textrm{PQ}[U^c]=\textrm{PQ}[D^c]=\textrm{PQ}[E^c]=-1$. However, this symmetry does not lead to a new independent conservation equation. This is because the $U^cU^cD^cE^c$ flat direction is charged under $\rm PQ'$.
As a result, the same (Affleck-Dine)-neutral linear combinations of conserved quantities as above are obtained. With this set of conservation equations and equilibrium conditions, we find 
\begin{eqnarray}
\mu_{H_u} &=& (-16/11)\dot{\theta}  \;  \text{(PQ bottleneck, $d$-Yukawa in equilibrium),}\\
\mu_{H_u} &=& -(20/19) \dot\theta \;  \text{(PQ bottleneck, $d$-Yukawa out of equilibrium)}.
\end{eqnarray}

\nocite{REVTEX41Control,apsrev41Control}
\bibliographystyle{apsrev4-1}
\bibliography{refs}

\end{document}